\documentclass[compsoc,conference,a4paper,10pt,times]{IEEEtran}
\IEEEoverridecommandlockouts

\usepackage{tikzpagenodes} %
\usepackage{eso-pic}

\usepackage{amsmath}
\usepackage{amssymb}
\usepackage{amsthm}
\usepackage{mathabx}
\usepackage{enumitem}
\usepackage{hyperref}
\usepackage[capitalise,noabbrev,nameinlink]{cleveref} %
\usepackage{xcolor}
\definecolor{citeolive}{HTML}{747199}
\definecolor{linkred}{HTML}{B22222}
\definecolor{urlblue}{HTML}{3b7b94}

\usepackage{comment}
\usepackage{multirow}
\usepackage{makecell}

\hypersetup{
  colorlinks=true,
  citecolor=citeolive,
  linkcolor=linkred,
  urlcolor=urlblue
}

\newcommand{\smallskipc}{\vspace{3pt}}
\usepackage{circledsteps} %
\pgfkeys{/csteps/inner color=black}
\pgfkeys{/csteps/fill color=white}

\usepackage[all]{nowidow} %

\makeatletter
\renewcommand\paragraph{%
  \smallskipc %
  \@startsection{paragraph}{4}{\parindent}%
    {0.25ex \@plus1ex \@minus.2ex}%
    {-0.2em}
    {\normalfont\itshape}%
}
\makeatother

\usepackage{booktabs}
\usepackage{threeparttable}
\usepackage{tikz}
\newcommand*\emptycirc[1][0.5ex]{\tikz\draw (0,0) circle (#1);}
\newcommand*\halfcirc[1][0.5ex]{%
  \begin{tikzpicture}
  \draw[fill] (0,0)-- (90:#1) arc (90:270:#1) -- cycle ;
  \draw (0,0) circle (#1);
  \end{tikzpicture}}

\newcommand*\fullcirc[1][0.5ex]{\tikz\fill (0,0) circle (#1);}
\newcommand*\rot{\rotatebox{90}}

\usepackage[underline=false]{pgf-umlsd}
\usetikzlibrary{calc}
\usetikzlibrary{automata, positioning}
\usepackage[
n,
advantage,
operators,
sets,
adversary,
landau,
probability,
notions,
logic,
ff,
mm,
primitives,
events,
complexity,
asymptotics,
keys,
oracles
]{cryptocode}
\newcommand{\wline}[1]{#1}%
\usepackage{adjustbox}

\newtheorem{lemma}{Lemma}
\newtheorem{theorem}{Theorem}

\newcommand{\hdsize}[1]{\small{#1}}
\newcommand{\cdsize}{\footnotesize{}}

\usepackage{orcidlink}

\AtBeginDocument{}
\begin{document}
\clubpenalty = 10000
\widowpenalty = 10000
\displaywidowpenalty = 10000

\title{UPPIT: Unlinkable Single Sign-On \\with Pairwise Pseudonyms and Threshold Support}

\author{
  \IEEEauthorblockN{
    Kevin Röbert\IEEEauthorrefmark{1}\textsuperscript{\ddag}\,\orcidlink{0009-0006-5377-6541},
    Janik Noel Schug\IEEEauthorrefmark{1}\textsuperscript{\ddag}\,\orcidlink{0009-0003-4424-711X},
    August See\IEEEauthorrefmark{2}\,\orcidlink{0009-0003-9588-7096},\\
    Hannes Federrath\IEEEauthorrefmark{1}\,\orcidlink{0009-0000-4595-3604} and
    Mathias Fischer\IEEEauthorrefmark{1}\,\orcidlink{0000-0002-6254-8288}
  }
  \IEEEauthorblockA{
    \IEEEauthorrefmark{1}University of Hamburg, Hamburg, Germany\\
    \{kevin.roebert, janik.schug, hannes.federrath, mathias.fischer\}@uni-hamburg.de
  }
  \IEEEauthorblockA{
    \IEEEauthorrefmark{2}Amazon Web Services, Berlin, Germany\\
    research@augustsee.de
  }
  \thanks{\textsuperscript{\ddag}These authors contributed equally to the paper.}
}

\maketitle

\begin{abstract}
Single Sign-On (SSO) delegates user authentication to an identity provider (IdP), enabling users to access multiple relying parties (RPs) through a single IdP account. However, for the separation of sensitive contexts, users may require multiple unlinkable accounts at the same RP. A stable identifier allows the RP to link these accounts, whereas fresh account identifiers prevent it from enforcing a per-user account bound. Existing privacy-preserving SSO schemes neither resolve this tension nor support privacy-preserving account deletion or key migration.
We present \emph{UPPIT}, a protocol that provides bounded account unlinkability. Each RP defines a threshold, which specifies the maximum number of simultaneously active accounts per user. Layered pairwise pseudonyms provide the IdP with a stable, RP-hiding handle for counting, while the RP receives account-specific and session-specific pseudonyms. UPPIT supports registration, sign-on, deletion, and key migration. An extension based on partially blind signatures enables anonymous account creation.
We achieve threshold soundness against malicious users, account unlinkability and session binding against malicious RPs, and partial unobservability against a malicious IdP. Specifically, the IdP learns the threshold, and repeated use of the same hidden RP but cannot identify that RP.
We support these security and privacy claims with proof sketches, machine-checked formalizations of security and privacy properties in EasyCrypt and Tamarin, and full proofs in the appendix. We further implement and evaluate our protocol, demonstrating low computational and communication overhead.
\end{abstract}


\section{Introduction}
Single Sign-On (SSO) allows relying parties (RPs) to delegate authentication and, where applicable, attribute verification to an identity provider (IdP), enabling users to access multiple RPs through a single IdP account. In addition to reducing password reuse and login friction~\cite{Expedia}, SSO allows an IdP to provide an RP with derived attribute assertions, such as whether a user satisfies an age requirement, without disclosing the underlying date of birth attribute. However, this data minimization does not prevent user linkability within an RP. Conventional SSO provides each RP with a persistent subject identifier, allowing the RP to recognize returning users.
\emph{Pairwise Pseudonymous Identifiers} (PPIs), as defined by NIST \cite{nist80063c4}, reduce cross-RP linkability by assigning each user a distinct identifier for each RP. Because each PPI remains stable within the respective RP, the RP can still link otherwise separate accounts registered at the same IdP.

These privacy risks become particularly important when even the use of a service is sensitive. Consider a person seeking mental-health support from counseling platforms that rely on an external IdP for login and age attestation. Such a user may want to keep their real-world identity hidden from the platforms, prevent the IdP from learning which platform they access (\textit{unobservability}), and prevent different platforms from determining that their authentication sessions belong to the same user (\textit{unlinkability}).
Cross-service privacy, however, is not sufficient. Users may also require unlinkability between multiple accounts within a single service. Alice, for example, has a long-standing account whose posts and interactions reveal substantial information about her. When seeking advice about a sensitive health issue, she may want to use a separate pseudonymous account that the platform cannot associate with her established profile, a practice commonly observed for sensitive disclosures~\cite{ammari2019self}. A one-time anonymous submission is not sufficient: it neither supports continued interaction under a consistent pseudonym nor provides the account continuity on which moderation mechanisms rely~\cite{tabassum2024investigating,guo2025throwaway}. Yet, if Alice authenticates both accounts through conventional SSO, the stable same-RP identifier allows the platform to link the sensitive account to her main account.

A straightforward solution is to issue a fresh, independent identifier per account. Although this approach conceals the relationship between Alice's accounts, it also prevents the use of a single IdP account for Single Sign-On and the RP from enforcing a per-user account limit. A user could create arbitrarily many accounts to evade sanctions or amplify its activity. We therefore seek bounded account unlinkability: an RP selects a threshold \(\tau\), each user can create up to \(\tau\) mutually unlinkable active accounts, and additional registrations are rejected without revealing which existing accounts belong to the same user.

Enforcing this bound requires persistent state across otherwise unlinkable registrations. To map registrations by the same user at the same RP to one counter, the IdP needs a stable identifier for the user-RP relationship. If this identifier changes, counting would be impossible; if it identifies the RP or is exposed to the RP, it violates unobservability or account unlinkability. The challenge is therefore to make repeated registrations linkable by the IdP through an RP-hiding identifier while keeping the accounts unlinkable at the RP. Deletion and key migration must update or preserve this hidden state without resetting the account bound.

Existing privacy-preserving SSO approaches provide only subsets of the required properties. Prior work has addressed RP unobservability \cite{dey2010pseudoid,camenisch2002design,fett2015spresso}, bounded account creation \cite{isaakidis2016unlimitid,halpin2017nextleap}, and account unlinkability \cite{paquin2011u,sakimura2023openid,signInWithApple,EUDI_ARF_3_0_0,kroschewski2025oppid}, but not their combination. To our knowledge, no prior approach jointly provides RP unobservability, an RP-defined bound on mutually unlinkable accounts at the same RP, and privacy-preserving lifecycle operations such as account deletion and key migration.

The main contribution of this paper is UPPIT, a privacy-preserving SSO protocol that realizes bounded account unlinkability through layered pairwise pseudonyms. The IdP receives a stable but RP-hiding identifier per user-RP relationship, allowing it to enforce a per-RP account threshold, while the RP receives distinct account-specific and session-specific pseudonyms. UPPIT thereby makes registrations countable at the IdP while keeping accounts unlinkable at the RP. It additionally supports privacy-preserving account deletion and key migration. The IdP necessarily learns that repeated registrations concern the same hidden RP, as well as the threshold. Consequently, UPPIT provides partial unobservability subject to this explicitly modeled leakage.
We support these security and privacy claims with proof sketches, machine-checked formalizations of security and privacy properties in EasyCrypt~\cite{easycrypt_software} and Tamarin~\cite{tamarin_software}, and full proofs in the appendix. We have implemented UPPIT and provide it as open-source\footnote{\url{https://github.com/UHH-ISS/UPPIT-SSO}}. Our evaluation results indicate that the computational and communication overheads of our approach is marginal and does not hinder practical deployment.

The remainder of this paper is structured as follows:
\cref{sec:rw} outlines requirements, our adversary model, and reviews related work.
\cref{sec:system} presents our SSO protocol.
\cref{sec:proof} provides security and privacy proof sketches.
\cref{sec:eval} evaluates the performance of our protocol against related work, while \cref{sec:limits} discusses its limitations.
\cref{sec:conclusion} concludes the paper.
The appendix provides the full proof, including a detailed formal model.

\section{Requirements and Related Work} %
\label{sec:rw}
The following section outlines the requirements for a privacy-preserving Single Sign-On system and specifies the corresponding adversary model. It then classifies and evaluates related work according to these criteria.

\subsection{Requirements}
\label{sec:req}
We consider the following requirements for privacy-preserving SSO:

\begin{description}[itemsep=0em, parsep=0pt, labelindent=0pt, leftmargin=2em]
    \item \textit{Cross-RP Unlinkability:} Colluding RPs cannot link accounts belonging to the same user across RPs.

    \item \textit{Same-RP Unlinkability:} An RP cannot determine whether two distinct accounts at that RP belong to the same user or to different users.

    \item\textit{Partial Unobservability:} During Single Sign-On, the RP's identity should remain hidden from the IdP. The IdP may learn the disclosed threshold $\tau$, the policy context $\mathit{ctx}$ (e.g., an age requirement), and whether repeated interactions of the same user concern the same hidden RP. Subject to this leakage, the IdP should be unable to identify the accessed RP.

    \item\textit{Threshold Support:} The RP's capability to enforce a threshold $\tau$, limiting the number of accounts a user can create.

    \item\textit{Deletion Support:} Deleting an account at the RP should preserve unlinkability and unobservability.

    \item\textit{Key Migration Support:} The protocol supports secure migration of key material, e.g., in cases of key rotation, compromised keys, or updated recommendations for key sizes, while preserving unlinkability and unobservability.
\end{description}

\subsection{Adversary Model}
\label{sec:fundamentals}
We consider probabilistic polynomial-time adversaries that may control the network and corrupt protocol participants. A network adversary may intercept, drop, delay, replay, reorder, and modify messages, but cannot break the underlying cryptographic primitives. Dropping or delaying messages may cause the affected protocol instance to abort, but the adversary cannot cause an honest party to accept a message more than once or outside its intended protocol instance or step. Since messages may be dropped, we do not guarantee availability.

\begin{description}[itemsep=0.2em, parsep=0pt, labelindent=1em, leftmargin=0em]
    \item\textit{Malicious Users:}
    Malicious users may choose arbitrary keys and protocol messages, replay protocol executions, or attempt to manipulate registration, deletion, and migration. Threshold soundness and session binding guarantee that a user cannot exceed the RP-defined bound or authenticate without a valid account when the IdP and the target RP are honest.

    \item\textit{Malicious RPs:}
    Malicious RPs may arbitrarily deviate from the protocol and collude with other RPs to link accounts or authentication sessions. Account unlinkability and session binding are guaranteed for an honest user and an honest IdP, even against colluding RPs.

    \item\textit{Malicious IdP:}
    We consider a \emph{malicious IdP} that knows the user but should not learn which honest RP the user accesses. The IdP may deviate from the protocol in an attempt to identify that RP. Partial unobservability assumes that the user and the protected RP are honest and do not collude with the IdP. The IdP necessarily learns the threshold $\tau$, the context $\mathit{ctx}$, the account counter, and whether repeated interactions concern the same hidden RP. Subject to this leakage, it cannot identify the RP among honest RPs.
    A malicious IdP may nevertheless deny service, provide false attribute attestations, or ignore the account threshold. These actions violate availability or correctness rather than privacy and cannot be prevented by an SSO protocol.

    \item \textit{Exclusions and Scope:}
    We make no privacy claim if the IdP colludes with the RP whose identity or accounts are protected. They can correlate requests through timing or selective processing. For example, the IdP can process only a targeted user's requests and allow the colluding RP to observe whether corresponding requests arrive. Network- and application-level side channels, including IP addresses, cookies, timing, and voluntarily disclosed identifying information, are outside the protocol-level guarantees.
    Threshold soundness bounds account creation and limits Sybil attacks, by limiting the number of simultaneously active accounts at a given RP to the RP-defined threshold $\tau$.
\end{description}

\subsection{Related Work}
Having defined the system requirements and adversarial capabilities, we now assess how existing privacy-preserving SSO approaches satisfy these criteria.
Single Sign-On (SSO) protocols are crucial for streamlined user authentication across online services, referred to as relying parties (RPs) in SSO. Traditional solutions, such as OpenID Connect (OIDC) \cite{sakimura2023openid} and OAuth \cite{rfc6749}, offer secure authentication flows. However, their reliance on centralized Identity Providers (IdPs) raises privacy concerns, as these IdPs can track user logins across RPs.
In contrast, the more recent WebAuthn \cite{webauthn3} standard, which is part of FIDO2 \cite{fido2} and also referred to as Passkeys, enhances privacy through a decentralized architecture but lacks Single Sign-On functionality and requires users to manage their own keys.
Protocols such as OIDC enable RPs to delegate user login to IdPs, creating a centralized model that, while convenient, allows potential tracking by IdPs. Privacy-oriented systems like Apple’s ``Sign in with Apple'' (SIWA) \cite{signInWithApple} and Mozilla’s BrowserID \cite{fett2015analyzing} have introduced mechanisms to reduce tracking, yet remain limited in terms of anonymity and unlinkability across RPs and have significant privacy flaws as shown by Fett et al. \cite{fett2015analyzing}.
Several privacy-preserving SSO solutions have been developed in response to these privacy challenges. SPRESSO \cite{fett2015spresso} offers pseudonymous interactions between users and RPs, though it lacks unlinkability.
PRIMA \cite{asghar2018prima} builds upon Oblivion~\cite{simeonovski2015oblivion} to support controlled attribute disclosure while decoupling the RP from the IdP. However, it does not guarantee unlinkability, meaning that RPs can link users.
Anonymous credential systems such as IBM’s Idemix \cite{camenisch2002design} and Hyperledger's Idemix \cite{hyperledger2020idemixgen}, as well as Microsoft’s U-Prove \cite{paquin2011u}, enable users to authenticate without disclosing their identities. These systems ensure unlinkability and unobservability. However, they face scalability challenges due to the high computational overhead of the employed cryptographic methods (e.g., zero-knowledge proofs).
ARPSSO, based on anonymous credentials, supports RP-hiding within the OIDC code flow. Its randomized RP credentials hide the RP from the IdP. A user identity mix-up mechanism derives a stable, RP-specific user identifier~\cite{he2024arpsso}.
Similarly, Privacy-ABCs like ABC4Trust \cite{sabouri2015abc4trust} merge features of both Idemix and U-Prove, improving unlinkability, yet suffer from heavy cryptographic operations.
Newer systems have also focused on enhancing practical efficiency. For example, IRMA \cite{alpar2017irma} and Privacy-ABCs \cite{rannenberg2015attribute} offer performance improvements but require users to manage configurations or use dedicated hardware and software, such as an additional authentication app. While these requirements may affect usability, they can also improve security by introducing a second factor.
Advanced privacy-preserving solutions such as UnlimitID \cite{isaakidis2016unlimitid}, the Restricted Identification (RI) feature of the German eIDAS 1.0 implementation \cite{BSI_TR03110_2016}, EL PASSO \cite{zhang2021passo}, and UPPRESSO \cite{guo2021uppresso} focus on balancing privacy and efficiency. Under the revised eIDAS 2.0 framework, the EUDI Wallet specifies user-managed, RP-specific pseudonyms, using WebAuthn as its current technical basis~\cite{EUDI_ARF_3_0_0}. It formulates requirements for unlinkable scope-rate-limited pseudonyms. However, WebAuthn does not realize rate limitation and no corresponding protocol is yet specified. Deletion is handled through a separate request mechanism that does not provide a privacy-preserving erasure~\cite{eudi_data_deletion_2025}.
MISO introduces a trusted execution environment-based mixer between RPs and existing IdPs~\cite{xu2023miso}. The mixer hides the RP-specific user identifiers to prevent cross-RP linkage. The paper discusses TLS key rotation, but does not specify migration of the PRF key used to derive user identifiers.
UnlimitID supports threshold-based mechanisms, yet its limitation, where the RP is unable to define these thresholds, renders it less optimal compared to approaches with RP-defined thresholds. NextLeap \cite{halpin2017nextleap} builds upon UnlimitID by decentralizing identities via a blockchain and eliminating RP registration, which may potentially compromise security.
OPPID \cite{kroschewski2025oppid} is an advanced privacy-preserving Single Sign-On protocol that achieves full unlinkability and unobservability and employs related pseudonym constructions. However, its design does not support multiple accounts, account deletion and key migration.

Several studies have addressed subsets of our requirements for a privacy-preserving SSO system, as shown in \cref{tab:rw}. In contrast, our system integrates all of these requirements into a unified and comprehensive approach. While we retain core criteria such as unobservability, similar to OPPID \cite{kroschewski2025oppid}, our design additionally supports RP-defined thresholds, account deletion, key migration, and fully anonymous accounts.
In summary, although many systems ensure unlinkability, only a few, such as UnlimitID, support thresholds, and none provide privacy-preserving account deletion or key migration.

\begin{table}[!h]
\caption{Privacy-Preserving Authentication Systems.}
\label{tab:rw}
\centering
\begin{threeparttable}
\setlength{\tabcolsep}{6pt}     

\begin{tabular}{l*{9}{c}}

\toprule

\textbf{System} &
\textbf{Year} &
\multicolumn{3}{l}{\textbf{Privacy}} &
\multicolumn{3}{l}{\textbf{Misc.}}\\

&
&

\rot{{Cross-RP Unlinkability} } &
\rot{{Same-RP Unlinkability} } &
\rot{{Unobservability} } &

\rot{{Threshold Support} } &
\rot{{Deletion Support}} &
\rot{{Key Migration}}\\ 

\midrule

Idemix~\cite{camenisch2002design} &
2002 &
 \fullcirc &
 \emptycirc &
 \fullcirc &
 \emptycirc & 
 \emptycirc &
 \emptycirc 
\\

eIDAS~RI \cite{BSI_TR03110_2016} & 
2008 &
 \halfcirc & %
 \emptycirc &
 \halfcirc & %
 \emptycirc & %
 \emptycirc &
 \emptycirc 
\\

U-Prove \cite{paquin2011u} & %
2011 &
 \fullcirc &
 \emptycirc &
 \fullcirc &
 \emptycirc &
 \emptycirc &
 \emptycirc 
\\

PseudoID \cite{dey2010pseudoid} & %
2010 &
  \fullcirc &
  \emptycirc &
  \fullcirc &
  \emptycirc &
  \emptycirc &
  \emptycirc 
\\

BrowserID \cite{fett2015analyzing} & %
2011 &
 \halfcirc & %
 \emptycirc &
 \emptycirc & %
 \emptycirc &
 \emptycirc &
 \emptycirc\tnote{2} 
\\

OIDC (w. PPIs)~\cite{sakimura2023openid} &
2014 & 
 \fullcirc &
 \emptycirc &
 \emptycirc &
 \emptycirc &
 \emptycirc\tnote{2} &
 \fullcirc 
\\

ABC4Trust \cite{sabouri2015abc4trust} &
2015 & %
 \fullcirc &
 \emptycirc &
 \fullcirc &
 \emptycirc &
 \emptycirc &
 \emptycirc 
\\

SPRESSO \cite{fett2015spresso} &
2015 &
 \emptycirc & %
 \emptycirc &
 \fullcirc &
 \emptycirc &
 \emptycirc &
 \emptycirc 
\\

UnlimitID \cite{isaakidis2016unlimitid} & %
2016 &
 \fullcirc & %
 \fullcirc &
 \halfcirc & 
 \halfcirc & %
 \emptycirc &
 \emptycirc 
\\

WebAuthn \cite{webauthn3} & %
2016 &
 \fullcirc & 
 \fullcirc &
 N/A\tnote{1} &
 \emptycirc &
 \emptycirc &
 \emptycirc\tnote{2} 
\\

NextLeap \cite{halpin2017nextleap} & %
2017 &
 \fullcirc & %
 \fullcirc &
 \halfcirc &
 \halfcirc & %
 \emptycirc &
 \emptycirc 
\\

IRMA \cite{alpar2017irma} & %
2017 &
 \fullcirc &
 \emptycirc &
 \fullcirc &
 \emptycirc &
 \emptycirc &
 \emptycirc 
\\

PRIMA \cite{asghar2018prima} & %
2018 &
 \emptycirc &
 \emptycirc &
 \fullcirc &
 \emptycirc &
 \emptycirc &
 \emptycirc 
\\

SIWA \cite{signInWithApple} & %
2019 &
 \fullcirc & 
 \emptycirc &
 \emptycirc & %
 \emptycirc &
 \emptycirc &
 \emptycirc\tnote{2} 
\\

PPOIDC \cite{hammann2020privacy} &
2020 &
 \fullcirc & 
 \emptycirc &
 \fullcirc &
 \emptycirc &
 \emptycirc &
 \emptycirc 
\\

EL PASSO \cite{zhang2021passo} &
2021 &
 \fullcirc & %
 \emptycirc &
 \fullcirc &
 \emptycirc &
 \emptycirc &
 \emptycirc 
\\

UPPRESSO \cite{guo2021uppresso} &
2021 &
 \fullcirc & %
 \emptycirc &
 \fullcirc &
 \emptycirc & 
 \emptycirc &
 \emptycirc 
\\

AIF-ZKP \cite{kroschewski2023save} &
2023 &
 \emptycirc & 
 \emptycirc &
 \fullcirc &
 \emptycirc &
 \emptycirc &
 \emptycirc 
\\

MISO \cite{xu2023miso} &
2023 &
 \fullcirc & 
 \emptycirc &
 \fullcirc &
 \emptycirc &
 \emptycirc &
 \halfcirc 
\\

BISON \cite{heher2024bison} &
2024 &
 \fullcirc & 
 \emptycirc &
 \fullcirc &
 \emptycirc &
 \emptycirc &
 \emptycirc 
\\

EUID Wallet~\cite{EUDI_ARF_3_0_0} & %
2024 &
 \fullcirc & %
 \fullcirc &
 N/A\tnote{1} & %
 \emptycirc & 
 \emptycirc &
 \emptycirc 
\\

ARPSSO \cite{he2024arpsso} &
2024 &
 \fullcirc & 
 \emptycirc &
 \fullcirc &
 \emptycirc &
 \emptycirc &
 \emptycirc 
\\

OPPID \cite{kroschewski2025oppid} &
2025 &
 \fullcirc & 
 \emptycirc &
 \fullcirc &
 \emptycirc &
 \emptycirc &
 \emptycirc 
\\

\textit{Our System} &
 &
 \fullcirc &
 \fullcirc &
 \halfcirc &
 \fullcirc &
 \fullcirc &
 \fullcirc 
\\

\bottomrule
\multicolumn{8}{r@{}}{ 
\emptycirc \ not fulfilled  \quad \fullcirc \ fulfilled \quad \halfcirc \ partially}
\end{tabular}
\begin{tablenotes}
    \vspace{-2mm}
        {\fontsize{8pt}{10pt}\selectfont
        \item[1] No SSO support; operates without an IdP.}
        {\fontsize{8pt}{10pt}\selectfont
        \item[2] Not part of the protocol, but possible.}
\end{tablenotes}
\end{threeparttable}
\end{table}%

\section{Unlinkable and Anonymous Single Sign-On with Threshold Support}
\label{sec:system}
The following section first provides a basic overview of our protocol, followed by a detailed explanation of the standard UPPIT protocol and, finally, an extension for anonymous SSO.

\subsection{Overview of UPPIT} %
\label{sec:system_basic}
This section introduces the design principle of  \textbf{U}nlinkable \textbf{P}airwise \textbf{P}seudonymous \textbf{I}dentities with \textbf{T}hresholds (UPPIT) and explains how the protocol applies it throughout the SSO lifecycle.

Our goal is to provide unlinkable Single Sign-On while allowing an identity provider (IdP) to enforce an RP-defined bound on the number of accounts a user may maintain. More precisely, a relying party (RP) selects a threshold $\tau_r$ that limits the number of simultaneously active accounts per user at that RP. This results in a controlled-linkability problem. The RP must recognize repeated sign-ons to one account but must not obtain a common identifier linking the user's accounts. At the same time, the IdP must recognize repeated registrations by the same user at the same RP to enforce $\tau_r$, while it should not learn the concrete RP. In UPPIT, the user's identity is known to the IdP.

UPPIT realizes this controlled linkability through \emph{Pairwise Pseudonymous Identifiers} (PPIs), as defined by NIST~\cite{nist80063c4}. Building on this concept, UPPIT constructs related pseudonyms at the user-RP, account, and session scopes and maintains the associated threshold state across registration, sign-on, account deletion, and key migration.
The protocol uses related pairwise pseudonyms to enforce RP-defined thresholds, distinguish multiple unlinkable accounts, bind authentication sessions, support account deletion, and migrate user or RP key material.

The central mechanism combines the RP's certified pseudonymous identity with the user's secret through Diffie-Hellman-like computations. On that basis, we derive the following pseudonyms:

\begin{itemize}
\item The \textbf{identity pseudonym} \(prid\) is the pseudonymous identifier of an RP, and \(puid\) that of a user.
\item The \textbf{relationship pseudonym} \(ppid\) is a pairwise pseudonymous identifier for the user-RP relationship and gives it a stable handle.
\item The \textbf{account pseudonym} \(ppaid\) is the pairwise pseudonymous identifier of one registered account within that relationship.
\item The \textbf{session pseudonym} \(ppsid\) is a pairwise pseudonymous identifier that binds an authorization to a fresh session.
\end{itemize}

Before issuing an authorization token, the IdP rerandomizes the related pseudonyms using a common fresh exponent and signs the resulting tuple. The RP can verify their algebraic consistency but does not receive the stable \(ppid\) observed by the IdP. Thus, the IdP obtains a stable handle required to count registrations for a specific but hidden user-RP relationship, whereas the RP obtains account and session continuity without receiving a common identifier for the user's distinct accounts. A detailed description of UPPIT is given in \cref{sec:system_detail}.

UPPIT therefore provides \emph{partial unobservability}. The IdP learns the user's identity, the disclosed threshold $\tau_r$, the context $\mathit{ctx}_r$, the current counter, and whether repeated interactions concern the same hidden RP or account. However, the IdP cannot identify the RP. This controlled leakage enables the IdP to enforce the RP-specific account bound.

Consider Alice, who already maintains account \(A\) at an RP with \(\tau_r=2\). When she registers account \(B\), the IdP receives the same \(ppid\) but a new \(ppaid_B\) and increases the corresponding counter from one to two. The RP authorizes the registration of \(B\) without learning that it belongs to the same user as \(A\), while a third account registration is rejected. A subsequent sign-on to \(B\) introduces a fresh \(ppsid\) but leaves the counter unchanged. After the RP verifiably confirms the deletion of \(B\), the IdP removes \(ppaid_B\) and decreases the counter from two to one. Key migration replaces the affected pseudonyms while preserving the account state and threshold bound.

An extension of our protocol (see~\cref{sec:anonymous_account}) replaces this initial enrollment process with anonymous enrollment using a one-time partially blind signature. This allows the user to create an anonymous IdP account that is unlinkable to the identity verified during enrollment, under the blindness assumption of the partially blind signature scheme. After this additional step, registration, sign-on, deletion, and migration proceed as in UPPIT.

\subsection{UPPIT-SSO: Unlinkable Single Sign-On} %
\label{sec:system_detail}
In this section, we explain the technical details for our unlinkable SSO system.

\paragraph{Notation} %
Let $r$ with id $rid \in \mathcal{R}$ denote an RP, $u$ with id $uid \in \mathcal{U}$ a user, and $i$ the IdP.
We write $\sigma_x(m)$ for a signature on $m$ by $x$,
$[m]_x\coloneqq(m,\sigma_x(m))$ the message $m$ with corresponding signature $\sigma_x(m)$, and $zk(y)$ for a proof of knowledge
of the discrete logarithm of $y$. A prime marks the post-update version of a protocol value (e.g., $cert_r'$ after joining).
For $x\in\mathbb G$, we write $\overline{x}=x^\vartheta$ for the ephemerally masked value of $x$.
\cref{notationtable} in the appendix provides an overview of the notation.

\paragraph{Assumptions} %
We assume that users do not provide personally identifiable information, such as an address, name, or email address, in their messages when interacting with an RP or the IdP. Therefore, privacy risks associated with user re-identification based on these identifiers fall outside the scope of this work.

Each party has an authentication credential that binds its protocol identity to transport-layer key material. The certificates of the IdP and the RPs are publicly verifiable, while the IdP must accept a user's credential. User-IdP and RP-IdP channels provide reliability, confidentiality, integrity, and mutual authentication, for example, through mutually authenticated TLS (mTLS). User-RP channels provide reliability, confidentiality, and authentication of the RP, as in ordinary TLS~\cite{rfc8446}. We do not explicitly address availability. Missing, malformed, or out-of-order messages cause the protocol to abort. Failed certificate, signature, or zero-knowledge-proof verifications likewise cause the protocol to abort. All messages are bound to a fresh protocol instance and accepted at most once, for example, by using nonces or sequence numbers. We leave these routine checks implicit in the subsequent protocol description.

We perform all group operations in a cyclic group $\mathbb{G}$ of prime order $p$ with generator $g$, in which the Decisional Diffie-Hellman assumption holds~\cite{katz-introduction-2007}. Throughout our protocol, honest behavior produces exponents with value zero and group elements with value 1 only with negligible probability. Hence, we may assume that each party aborts upon encountering such exponents or group elements.

\begin{figure}[!h]
\centerline{
\includegraphics[keepaspectratio=true,width=0.95\linewidth]{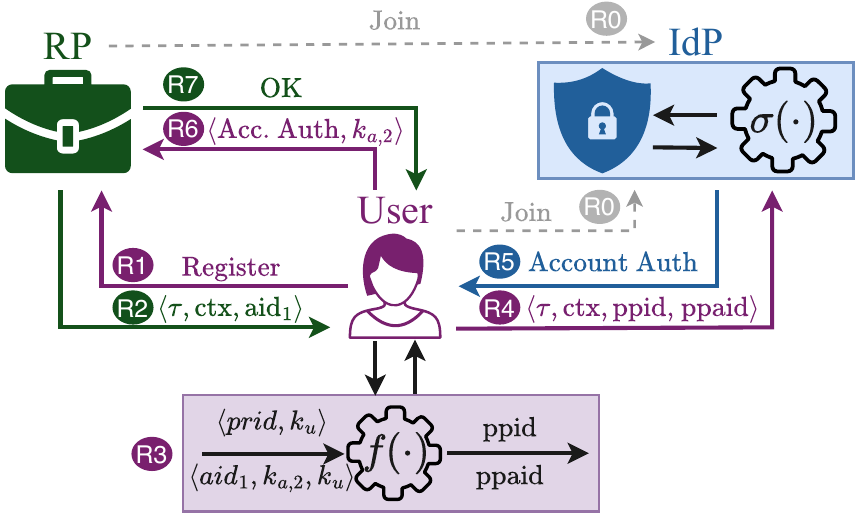}
}
\caption{
Registration at RP: The RP selects a threshold $\tau$ and account ID $aid_1$. The user then computes an account pseudonym $ppaid$ by masking $aid_1$, generates an RP-user pseudonym $ppid$, and requests authentication at the IdP.
}
\label{fig:registration_core}
\end{figure}

\paragraph{Joining UPPIT SSO}
In the initialization algorithms $\text{JInit}_{\text{RP}}$ and $\text{JInit}_{\text{User}}$, the RP and the user generate random secret keys $k_r \sample \mathbb{Z}_p^*$ and $k_u \sample \mathbb{Z}_p^*$, respectively. The joining process of the UPPIT SSO (see \Circled{R0} in \cref{fig:registration_core}) selects these keys uniformly at random and creates the corresponding pseudonyms $prid:=g^{k_r},\quad puid:=g^{k_u}\in \mathbb{G}.$ Additionally, the service receives an extended certificate, \(\text{cert}_r'\), which augments its original certificate \(\text{cert}_r\) by binding its identifier \(rid\) to its pseudonym \(prid\). The RP subsequently publishes \(\text{cert}_r'\) and uses it for further messaging.
Both then send their pseudonyms to the IdP. Additionally, the RP sends a zero-knowledge proof $zk(prid)$ that it knows the discrete logarithm $k_r$ of $prid$. It also sends the maximum number $\tau_r$ of accounts per user and its required context information $ctx_r$, for example, the requirement that the user be of legal age, to the IdP.
Upon receiving $prid$, the IdP learns the ID $rid$. The IdP asserts that no pseudonym has yet been stored for this RP with ID $rid$. It then checks the uniqueness of $prid$ within the member set $\mathcal{M}_{\text{RP}}$, which contains pairs $(rid, prid)$, and updates it in the update algorithm $\text{JUpd}_{\text{IdpfRP}}$. This prevents malicious RPs from launching denial-of-service attacks against honest RPs. A malicious RP could join with the same $prid$ as another RP and make the user register enough accounts at the malicious RP. The user could then no longer register accounts at the other RP.
After the uniqueness check and the verification of $zk(prid)$, the IdP binds $rid$ to $prid, zk(prid), \tau_r$, and $ctx_r$ by signing them all together in the response algorithm $\text{JRes}_{\text{IdP}}$.
The IdP sends the resulting signature $\sigma_i(rid,prid, zk(prid), \tau_r, ctx_r)$ back to the RP. The RP constructs a new certificate
\begin{align*}
\text{cert}_r':= (cert_r, &prid, zk(prid), \tau_r, ctx_r, \\
&\sigma_i(rid,prid,zk(prid), \tau_r,ctx_r))
\end{align*}
in the update algorithm $\text{JUpd}_{\text{RP}}$. To verify $cert_r'$, users verify $cert_r$, the signature $\sigma_i(rid,prid, zk(prid), \tau_r, ctx_r)$, and the zero-knowledge proof $zk(prid)$.

Upon receiving $puid$ from the user, the IdP learns $uid$. To prevent users from cheating, the IdP performs additional checks in the update algorithm $\text{JUpd}_{\text{IdPfUser}}$. It checks that $puid \neq 1$, that $uid$ occurs in the member set $\mathcal{M}_{\text{User}}$, and that $puid$ is unique. This member set contains pairs $(uid, puid)$. Within the same algorithm, the IdP updates $\mathcal{M}_{\text{User}}$ and the member set $\mathcal{M}_{\text{UserPP}}$. The latter contains pairs $(puid, \mathcal{M}_{\text{UserPP}}(puid))$, where $\mathcal{M}_{\text{UserPP}}(puid)$ is a member set needed for registration and authentication. Finally, the user receives a message indicating that the update was successful.

\paragraph{Account Registration}
\label{para:reg}

\cref{fig:registration_core} illustrates how a user registers a
new account while the IdP enforces the RP-defined bound on
simultaneously active accounts. We assume that the user and
the RP have previously completed the joining process
\Circled{R0}. The user initiates registration
\Circled{R1}. The RP then creates a tentative account
identifier $aid_1$ and sends $aid_1$, $\tau_r$, and $ctx_r$ to
the user \Circled{R2}. The user reviews this policy. If the user accepts it, the user derives the relationship pseudonym $ppid$
and the account pseudonym $ppaid$ \Circled{R3} and submits
them to the IdP together with $\tau_r$ and $ctx_r$
\Circled{R4}.
The IdP verifies the requested context, the uniqueness of
$ppaid$, and the aggregate number of active accounts associated
with the hidden RP relationship. If the registration is
permitted, it stores $ppaid$, increments the corresponding
counter, rerandomizes the related pseudonyms using a common
fresh exponent, and returns a signed registration token
\Circled{R5}. The user forwards the account identifier $aid_1$, a random key $k_{a,2}$, and this token to the RP
\Circled{R6}. The RP verifies the IdP's signature, the selected
policy, and the algebraic consistency of the pseudonyms. It then commits the tentative account and confirms registration
\Circled{R7}.

In the following, we describe these steps in detail.

\Circled{R1}: The initialization algorithm $\text{Init}_{\text{User}}$, invoked by the user, returns no output because the user's first message to the RP contains no actual information.
After the user contacts the RP, the RP chooses a random key $k_{a,1} \sample \mathbb{Z}_p^*$ and computes the account ID $aid_1:=prid^{k_{a,1}}\in \mathbb{G}$. In the update algorithm $\text{RtmpUpd}_{\text{RP}}$, it updates the temporary member set $\mathcal{M}_{\text{tmpAcc}}$, which consists of pairs $(aid_1, k_{a,1})$.

\Circled{R2}: Upon receiving the authentication request, the user knows the maximum number $\tau$ of accounts that a user may have at this service, the context information about the user $ctx$, for example, the requirement of being of legal age, and $prid$ from the RP's $cert'_r$. The user then invokes the request algorithm $\text{RReq}_{\text{User}}$. The user verifies $zk(prid)$ as part of verifying the RP's certificate $cert_r'$ and verifies $zk(aid_1)$. The user then chooses $k_{a,2} \sample \mathbb{Z}_p^*$.
Without $zk(prid)$, a malicious RP could set $prid := prid_0 \cdot g^{\alpha}$, where $prid_0$ is the pseudonym of an honest RP. By collaborating with the IdP, the malicious RP could then identify the $ppid_0$ of this honest RP and honest users at the IdP. This would subsequently break even partial unobservability.

\Circled{R3}: The user then computes
$$ppid:=prid^{k_u}, ppaid:=aid_1^{k_{a,2} \cdot k_u}\in \mathbb{G}.$$
In this way, the user determines the account identifier $aid:= prid^{k_{a,1}\cdot k_{a,2}}$ and blinds information about the RP, except for $\tau$ and $ctx$, from the IdP. If the RP is malicious, the user must modify $aid_1$ and use $aid$. Otherwise, the RP could use an already registered $aid$ to infer whether the same user is trying to register another account.

\Circled{R4}: The user then sends the quadruple $(\tau, ctx, ppid, ppaid)$ to the IdP.
The IdP invokes the update algorithm $\text{RUpd}_{\text{IdP}}$ and verifies that $\mathcal{M}_{\text{UserCtx}}$ contains context information $ctx_i$, or the authenticated user ID $uid$. The IdP then asserts that $\mathcal{M}_{\text{User}}$ contains $(uid,puid)$ and that $\mathcal{M}_{\text{UserPP}}$ contains $(puid, \mathcal{M}_{\text{UserPP}}(puid))$. If this user has not yet registered an account for this RP, $\mathcal{M}_{\text{UserPP}}(puid)$ does not contain a quintuple $(ppid, \text{ctr}(ppid), \tau(ppid), \mathcal{M}_{\text{UserAcc}}(ppid),$ $\mathcal{M}_{\text{UserCon}}(ppid))$.

In any case, $\mathcal{M}_{\text{UserCon}}(ppid) \neq \emptyset$ holds if and only if the RP has migrated to new key material and the user has started but has not yet completed migration handling for all of the user's accounts with this RP. In this case, the set consists exactly of all pairwise pseudonyms $ppid' \neq ppid$ that are associated with the same user and this RP and for which migration handling has started but has not been completed.

If the above quintuple is not contained in $\mathcal{M}_{\text{UserPP}}(puid)$, the IdP now updates the member set $\mathcal{M}_{\text{UserPP}}$ to include the quintuple $(ppid, 1, \tau, \{ppaid\}, \emptyset)$.
If this user has already registered an account for this RP, $\mathcal{M}_{\text{UserPP}}(puid)$ contains a quintuple $(ppid, \text{ctr}(ppid), \tau(ppid), \mathcal{M}_{\text{UserAcc}}(ppid),$ $\mathcal{M}_{\text{UserCon}}(ppid))$. In this case, the IdP asserts that the user has fewer than $\tau$ accounts for this RP, that is, $$\sum_{ppid' \in \mathcal{M}_{\text{UserCon} }(ppid)\cup \{ppid\}}\text{ctr}(ppid')<\tau.$$
It also asserts that no other account of this user with this RP has the same $ppaid$, that is, $ppaid \not \in \mathcal{M}_{\text{UserAcc}}$. The IdP then increases the counter by one, stores the threshold $\tau$ for possible later migration handling, and adds $ppaid$ to this member set.
For its message to the user, the IdP invokes the response algorithm $\text{RRes}_{\text{IdP}}$. This algorithm chooses a random ephemeral secret $\vartheta \in \mathbb{Z}_p^*$ and computes
$$\overline{puid}:=puid^{\vartheta},\overline{ppid}:=ppid^{\vartheta},\overline{ppaid}:=ppaid^{\vartheta}\in \mathbb{G}$$
to mask these pseudonyms for the RP.

\Circled{R5}: The algorithm outputs the signed quintuple $[\tau, ctx, \overline{puid}, \overline{ppid}, \overline{ppaid}]_i$ for account authentication, which the IdP sends to the user.

\Circled{R6}: In the response algorithm $\text{RRes}_{\text{User}}$, the user attaches $aid_1$ and $k_{a,2}$ to the signed quintuple received from the IdP and sends it to the RP.
Upon receiving the user's message, the RP invokes the update algorithm $\text{RUpd}_{\text{RP}}$. It verifies the IdP's signature and asserts that the received $\tau$ and $ctx$ coincide with the RP's choices. After computing $$k_a:= k_{a,1} \cdot k_{a,2}, aid:=aid_1^{k_{a,2}},$$ the RP also asserts that the equations $$\overline{ppid}=\overline{puid}^{k_r}, \overline{ppaid}=\overline{ppid}^{k_a}$$ hold. Here, $\text{RtmpUpd}_{\text{RP}}$ stores $k_{a,1}$ in the temporary member set $\mathcal{M}'_{\text{tmpAcc}}$ together with $aid_1$. After these assertions, the RP removes the pair $(aid_1, k_{a,1})$ from $\mathcal{M}'_{\text{tmpAcc}} $. It also stores the triple $(aid,k_a,\perp)$ in the member set $\mathcal{M}'_{\text{Acc}} $ for successfully registered accounts. Here, $\perp$ is a placeholder that causes the protocol to abort if this value is used for computations.

\Circled{R7}: The RP terminates the protocol and informs the user that registration was successful.

To prevent denial-of-service attacks that start and abort registrations, the RP can periodically remove all information in $\mathcal{M}'_{\text{tmpAcc}} $.

\begin{figure}[!h]
\centerline{
\includegraphics[keepaspectratio=true,width=0.95\linewidth]{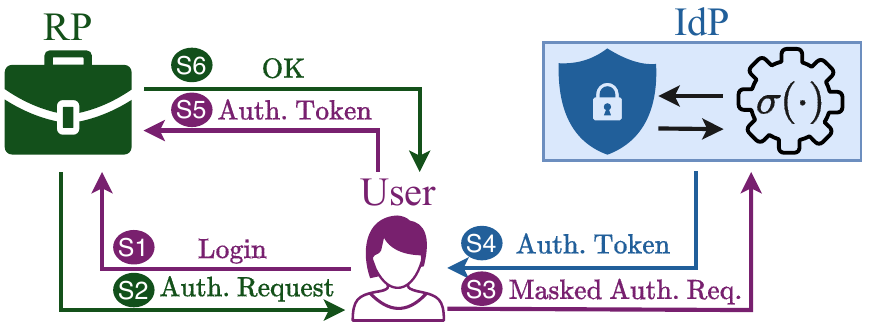}
}
\caption{
Single Sign-On: The RP generates an auth. request, obfuscated by the user and authenticated by the IdP.
}
\label{fig:login}
\end{figure}

\paragraph{Single Sign-On}\label{subsec:login}
\cref{fig:login} illustrates authentication with a previously registered account. The user sends its account identifier $aid$ to login \Circled{S1}. The RP retrieves the corresponding account state, generates a fresh session identifier $sid$, and returns an authentication request \Circled{S2}. The user derives the relationship, account, and session pseudonyms $ppid$, $ppaid$, and $ppsid$ and submits them to the IdP \Circled{S3}.

The IdP verifies that the relationship and account pseudonyms
occur in the user's registration state. It then chooses one ephemeral random exponent $\vartheta$ and rerandomizes every pseudonym in the tuple with this exponent before returning the signed authentication token in \Circled{S4}. The user attaches $aid$ and forwards the token to the RP \Circled{S5}. The RP verifies the signature, the algebraic relations between the pseudonyms, and their binding to the fresh session before confirming authentication \Circled{S6}. Sign-on does not modify the account counter. The IdP recognizes repeated interactions with the same hidden relationship and account. However, subject to the declared leakage, it does not learn the RP's identity.

\Circled{S1}: Specifically, the user first invokes the initialization algorithm $\text{SInit}_{\text{User}}$, which outputs the account ID $aid$ for the account to authenticate. The user subsequently sends $aid$ to the RP.
In the update protocol $\text{SUpd}_{\text{RP}}$, the RP checks the member set $\mathcal{M}_\text{Acc}$ and asserts that an account with ID $aid$ has been registered. Upon finding a triple $(aid, k_a, \cdot)$, the RP generates an ephemeral random secret $\xi \sample \mathbb{Z}_p^*$. It then updates the member set $\mathcal{M}_\text{Acc}$ by replacing this triple with $(aid, k_a, \xi)$.

\Circled{S2}: The RP then invokes the request algorithm $\text{SReq}_{\text{RP}}$ and computes the session ID $sid:=aid^{\xi}\in \mathbb{G}$ for replay protection. It subsequently sends this ID to the user together with the zero-knowledge proof $zk(sid)$.
In the request algorithm $\text{SReq}_{\text{User}}$, the user verifies $zk(sid)$. The user then performs nearly the same computations as for registration, with the addition of blinding $sid$:
$$ppid:=prid^{k_u}, ppaid:=aid^{k_u}, ppsid:=sid^{k_u}\in \mathbb{G}.$$

\Circled{S3}: The user then sends the triple $(ppid, ppaid, ppsid)$ to the IdP. The IdP invokes the response algorithm $\text{SRes}_{\text{IdP}}$ for the authenticated user $uid$.
First, the IdP asserts that the member set $\mathcal{M}_{\text{User}}$ contains a pair $(uid, puid)$. The IdP then asserts membership for $puid, ppid,$ and $ppaid$ by checking $\mathcal{M}_{\text{UserPP}}$, $\mathcal{M}_{\text{UserPP}}(puid)$, and $\mathcal{M}_{\text{UserAcc}}(ppid)$, respectively.
Finally, the IdP chooses an ephemeral secret $\vartheta \sample \mathbb{Z}_p^*$ for masking and computes
\begin{align*}
    \overline{puid}:=puid^{\vartheta}, \overline{ppid}&:=ppid^{\vartheta}, \overline{ppaid}:=ppaid^{\vartheta},\\
\overline{ppsid}&:=ppsid^{\vartheta}\in \mathbb{G}.
\end{align*}

\Circled{S4}: The output of $\text{SRes}_{\text{IdP}}$ is the signed quadruple $[\overline{puid},\overline{ppid},\overline{ppaid},$
$\overline{ppsid}]_i$, which the IdP sends back to the user.

\Circled{S5}: In the response algorithm $\text{RRes}_{\text{User}}$, the user attaches $aid$ to this signed quadruple. The user sends this output to the RP.
In the verification algorithm $\text{SVf}_{\text{RP}}$, the RP decides whether authentication is successful. Authentication succeeds only if the RP can verify the IdP's signature, a triple $(aid, k_a, \xi) \in \mathcal{M}_{\text{Acc}}$ exists, and the equations
$$\overline{ppid}=\overline{puid}^{k_r},\overline{ppaid}=\overline{ppid}^{k_a},\overline{ppsid}=\overline{ppaid}^{\xi}$$
hold. The RP then replaces the now obsolete ephemeral secret $\xi$ in $\mathcal{M}_{\text{Acc}}$ with the placeholder $\perp$. This secret was needed for the session ID $sid$, and replacing it ensures session binding.

\Circled{S6}: Finally, the RP notifies the user that authentication was successful.

\begin{figure}[!h]
\centerline{
\includegraphics[keepaspectratio=true,width=0.90\linewidth]{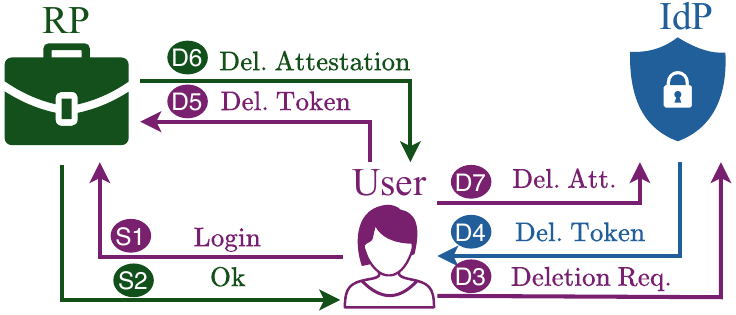}
}
\caption{
Account deletion. The protocol reuses the SSO request phase. The IdP issues a session-bound deletion token, and the RP confirms account removal before the IdP releases the corresponding account slot.
}
\label{fig:deletion}
\end{figure}

\paragraph{Account Deletion}
\label{para:deletion}
\cref{fig:deletion} illustrates how the RP removes an account and how the IdP subsequently releases the corresponding account slot. The central challenge is to prevent a malicious user from decreasing the IdP's counter without actually deleting the account at the RP.

The protocol first reuses the session-bound SSO request phase \Circled{S1}, \Circled{S2}. The user then submits the resulting relationship, account, and session pseudonyms to the IdP \Circled{D3}. After verifying the registered state, the IdP creates a signed deletion token, records a pending deletion, and derives a one-time confirmation key from the rerandomized relationship values \Circled{D4}. The user forwards the token to the RP \Circled{D5}. Only after successfully verifying the token does the RP remove the account and produce a deletion authenticator under the independently derived confirmation key \Circled{D6}. The user relays this authenticator to the IdP \Circled{D7}. The IdP decrements the counter and removes $ppaid$ only after verifying the RP's authenticator. It then confirms completion \Circled{D8}.

Specifically, the deletion protocol reuses the SSO request phase up to and including $\text{SReq}_{\text{User}}$, in which the user verifies the RP-generated session proof $zk(sid)$ and derives the relationship, account, and session pseudonyms $(ppid, ppaid, ppsid)$.
The user and the RP execute $\text{SInit}_{\text{User}}$, $\text{SUpd}_{\text{RP}}$, $\text{SReq}_{\text{RP}}$, and $\text{SReq}_{\text{User}}$. Consequently, the RP holds the session state $(aid,k_a,\xi)$, and the user has computed $(ppid,ppaid,ppsid)$.

\Circled{D3}: The user sends this triple to the IdP.
The IdP invokes $\text{DUpd}_{\text{IdP}}$ and performs the same membership checks and common rerandomization as $\text{SRes}_{\text{IdP}}$. In addition, it samples $\theta\sample\mathbb{Z}_p^*$ and computes
\[
    \widetilde{puid}:=puid^\theta,
    \qquad
    \widetilde{ppid}:=ppid^\theta,
    \qquad
    k_{ri}:=\mathrm{H}(\widetilde{ppid}).
\]
It then constructs the signed quintuple
\[
    m:=
    \bigl[
        \overline{puid},
        \overline{ppid},
        \overline{ppaid},
        \overline{ppsid},
        \widetilde{puid}
    \bigr]_i
\]
and records the pending deletion state
\[
    (ppaid,ppsid,m,k_{ri})
\]
under $ppid$.

\Circled{D4}: The response algorithm $\text{DRes}_{\text{IdP}}$ returns $m$ to the user.

\Circled{D5}: The user attaches $aid$ and forwards the result to the RP. The RP invokes $\text{DUpd}_{\text{RP}}$ and applies the same signature, account-state, and algebraic-consistency checks as during SSO. If these checks succeed, it removes
\[
    (aid,k_a,\xi)
\]
from $\mathcal{M}_{\text{Acc}}$. The RP derives the same deletion-confirmation key as the IdP because
\[
    k_{ri}
    =
    \mathrm{H}\bigl(\widetilde{puid}^{\,k_r}\bigr)
    =
    \mathrm{H}(\widetilde{ppid}).
\]
It then computes
\[
    h:=\mathrm{H}(m)
\]
and generates the authenticator $[h]_{ri}$ under $k_{ri}$.

\Circled{D6}: The RP sends $[h]_{ri}$ to the user.

\Circled{D7}: The user attaches $(ppid,ppaid,ppsid)$ and forwards
\[
    (ppid,ppaid,ppsid,[h]_{ri})
\]
to the IdP.
The algorithm $\text{DUpd2}_{\text{IdP}}$ retrieves the pending deletion state $(ppaid,ppsid,m,k_{ri})$ from $\mathcal{M}_{\text{UserAcc}}(ppid)$. It verifies RP's deletion confirmation $[h]_{ri}$ by checking its signature under $k_{ri}$ and that
\[
    h=\mathrm{H}(m).
\]
If both checks succeed, the IdP removes $(ppaid,ppsid,m,k_{ri})$ from $\mathcal{M}_{\text{UserAcc}}(ppid)$ and decrements $\text{ctr}(ppid)$. If the counter reaches zero, the IdP also removes $ppid$ and its associated state.

\Circled{D8}: Finally, the IdP confirms successful deletion to the user.

\paragraph{Key Migration}
UPPIT supports the migration of user and RP key material, e.g., after key compromise or in response to updated cryptographic recommendations. Migration must replace the affected pseudonyms without releasing account slots, exceeding the RP-defined threshold, or revealing relationships between otherwise unlinkable accounts to the RP. We distinguish user-key migration, which replaces $k_u$, from RP-key migration, which replaces $k_r$ and migrates existing accounts individually.

\begin{figure}[!h]
\centerline{
\includegraphics[keepaspectratio=true,width=0.70\linewidth]{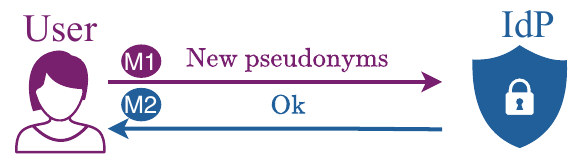}
}
\caption{
User key migration. The user submits the old and new pairwise pseudonyms to the IdP, which updates its internal database accordingly.
}
\label{fig:key_migration_user}
\end{figure}

\emph{User-key migration.}
As illustrated in \cref{fig:key_migration_user}, user-key migration replaces the user's pseudonym and the relationship- and account-specific pseudonyms derived from the old key. The user selects the accounts that should remain usable, generates a fresh user pseudonym, and submits the corresponding old and new relationship and account pseudonyms to the IdP \Circled{M1}. The IdP verifies that the old pseudonyms occur in the user's state and that the new pseudonyms are fresh. It then transfers the selected account and connection states, reconstructs the counters from the migrated accounts, removes the old user state, and confirms completion \Circled{M2}.

Accounts not selected for migration may remain stored at their RPs. However, they can no longer be authenticated after the old IdP state has been removed. The IdP necessarily learns the correspondence between the submitted old and new pseudonyms.

Specifically, the user invokes $\text{JInit}_{\text{User}}$ to sample a new secret key
$
k_u^\star \sample \mathbb{Z}_p^*
$
and compute the corresponding user pseudonym
\[
puid^\star := g^{k_u^\star}.
\]
Replacing only $puid$ would invalidate the relationship- and account-specific pseudonyms derived from $k_u$. Therefore, for every selected account with identifier $aid_{acc}$ at an RP with pseudonym $prid_{acc}$, $\text{MReq}_{\text{User}}$ computes
\[
ppid_{acc} := prid_{acc}^{k_u},
\qquad
ppaid_{acc} := aid_{acc}^{k_u},
\]
and their counterparts under the new user key,
\[
ppid_{acc}^\star := prid_{acc}^{k_u^\star},
\qquad
ppaid_{acc}^\star := aid_{acc}^{k_u^\star}.
\]
The user submits $puid^\star$ together with these old and new pseudonyms to the IdP.

The IdP invokes $\text{MUpd}_{\text{IdP}}$ and verifies that $(uid,puid)$ and the corresponding state in $\mathcal{M}_{\text{UserPP}}(puid)$ exist. As during joining, it verifies that $puid^\star$ is unused and that $puid^\star \neq 1$. It also checks that the submitted pairs $(ppid_{acc},ppaid_{acc})$ and $(ppid_{acc}^\star,ppaid_{acc}^\star)$ are pairwise distinct and that every submitted old relationship and account pseudonym occurs in the stored user state.

For each migrated account, the IdP stores
$$
(ppaid_{acc}^\star,\perp,\perp,\perp)
$$
in $\mathcal{M}_{\text{UserAcc}}(ppid_{acc}^\star)$. If no state for $ppid_{acc}^\star$ exists, the IdP creates it with counter one, the corresponding threshold, the migrated account entry, and the translated connection state. In particular, if $ppid_{acc'}$ is connected to $ppid_{acc}$ via $\mathcal{M}_{\text{UserCon}}$ because both represent different key versions of the same RP, the corresponding new pseudonyms $ppid_{acc'}^\star$ and $ppid_{acc}^\star$ are also connected.

After constructing the new state, the IdP removes the old state associated with $puid$ and replaces the binding $(uid,puid)$ with the new user pseudonym $puid^\star$. Consequently, the counters in the new state reflect the accounts selected for migration. Accounts not selected for migration remain stored at their RPs but can no longer be authenticated using the removed IdP state. This ensures that excluded accounts do not remain usable while no longer contributing to the account bound.

\begin{figure}[!h]
\centerline{
\includegraphics[keepaspectratio=true,width=0.90\linewidth]{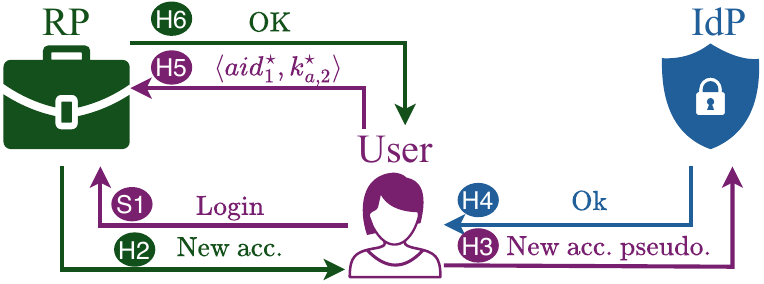}
}
\caption{
RP key migration. The RP issues a new account to the user on the first login after the key migration. Then the user sends the new account pseudonym to the IdP.
}
\label{fig:key_migration_rp}
\end{figure}

\emph{RP-key migration.}
As illustrated in \cref{fig:key_migration_rp}, RP-key migration first certifies the RP's new pseudonym $prid^\star$. Since the RP cannot determine which relationship pseudonyms the IdP must update, each existing account is subsequently migrated in a separate protocol execution.

The user first authenticates the existing account using SSO under the old RP key or an RP-local authentication mechanism \Circled{S1}. The RP generates a new preliminary cryptographic account identifier $aid_1^\star$ and returns it to the user \Circled{H2}. The user computes a new account identifier $aid^{\star}$ from $aid_1^\star$, derives the corresponding old and new relationship and account pseudonyms, and submits them to the IdP \Circled{H3}. The IdP transfers the account entry between the connected old and new relationship states, updates their counters, and confirms completion \Circled{H4}. Meanwhile, the user sends the RP the construction information with respect to\ $aid^\star$ \Circled{H5}. The RP replaces the stored preliminary account identifier with $aid^\star$ and confirms completion \Circled{H6}. The aggregate number of active accounts remains subject to the same threshold, while the RP does not learn which of its other accounts belong to the same user.

RP-key migration preserves the registration policy, in particular, the threshold $\tau$ and context $ctx$. Once the new RP pseudonym has been certified, the RP enters a \emph{grace} period. While in this state, the RP neither initiates nor completes new account registrations or deletions under the old RP key. The RP aborts any such request without modifying temporary or persistent account state. During this period, existing accounts may continue to authenticate and execute the migration handling protocol with the old RP key.
After migration handling for an account is complete, the RP no longer accepts information tied to the old key. Instead, the RP enables the execution of all protocols for this account with information tied to the new key.
Specifically, the RP invokes $\text{JInit}_{\text{RP}}$ to sample
$
k_r^\star \sample \mathbb{Z}_p^*
$
and compute
$$
prid^\star := g^{k_r^\star}
$$
together with $zk(prid^\star)$. The RP submits $prid^\star$ and its proof to the IdP. Using $\text{NUpd}_{\text{IdP}}$, the IdP verifies the proof, checks that the RP has previously completed the joining process, and ensures that $prid^\star$ is unused. It then replaces $(rid,prid)$ with $(rid,prid^\star)$ in $\mathcal{M}_{\text{RP}}$. The response protocol $\text{NRes}_{\text{IdP}}$ returns the new signature
\[
\sigma_i
\bigl(
rid,
prid^\star,
zk(prid^\star),
\tau_r^\star,
\mathit{ctx}_r^\star
\bigr)
\]
to the RP. The RP executes $\text{NUpd}_{\text{RP}}$ and constructs a new certificate $cert_r'^\star$ from this signature.

Changing $prid$ alone does not update the user- and account-specific pseudonyms derived from it. Moreover, the RP cannot determine which pairwise pseudonyms the IdP must replace. Each account is therefore migrated separately by its user.

The user first authenticates the existing account either through SSO using the RP's old key material or through a password established with the RP. The user then invokes $\text{HInit}_{\text{User}}$ and sends the account identifier $aid$ to the RP.

The RP executes $\text{HUpd\&Res}_{\text{RP}}$ and verifies that $aid$ identifies an existing account. It samples
$
k_{a,1}^\star \sample \mathbb{Z}_p^*
$
and computes the new account identifier
\[
aid_1^\star := (prid^\star)^{k_{a,1}^\star}.
\]
The RP moves the information associated with $aid$ from $\mathcal{M}_{\text{Acc}}$ to a set associated with the grace period, stores
\[
(aid_1^\star,k_{a,1}^\star,\perp),
\]
and returns $aid_1^\star$ together with $zk(aid_1^\star)$ to the user.

The user then invokes $\text{HReq}_{\text{User}}$. The user verifies $zk(prid^\star)$ as part of verifying the RP's new signature $cert_r'^\star$ and verifies $zk(aid_1^\star)$. The user also samples $k_{a,2}^\star \sample \mathbb{Z}_p^*$ and computes $aid^{\star}:= (aid_1^{\star})^{k_{a,2}^\star}$.
Finally, the user computes
\[
ppid := prid^{k_u},
\qquad
ppid^\star := (prid^\star)^{k_u},
\]
as well as
\[
ppaid := aid^{k_u},
\qquad
ppaid^\star := (aid^\star)^{k_u}.
\]
The user submits these old and new pseudonyms to the IdP. Additionally, the user sends $(aid_1^{\star},{k_{a,2}^\star})$ to the RP in $\text{HRes}_{\text{User}}$.

The IdP invokes $\text{HUpd}_{\text{IdP}}$ and verifies that the user state and the entries for $ppid$ and $ppaid$ exist. If no state for $ppid^\star$ exists, the IdP stores
\[
\begin{aligned}
\Bigl(
  &ppid^\star,
  1,%
  \tau(ppid),
  \{(ppaid^\star,\perp,\perp,\perp)\}, \\
  &\mathcal{M}_{\text{UserCon}}(ppid)\cup\{ppid\}
\Bigr)
\end{aligned}
\]
and adds $ppid^\star$ to $\mathcal{M}_{\text{UserCon}}(ppid)$. If state for $ppid^\star$ already exists, the IdP verifies that its counter remains below the stored threshold and adds
$$
(ppaid^\star,\perp,\perp,\perp)
$$
to $\mathcal{M}_{\text{UserAcc}}(ppid^\star)$.

Finally, the IdP removes $ppaid$ from $\mathcal{M}_{\text{UserAcc}}(ppid)$ and decrements $\text{ctr}(ppid)$. If the counter reaches zero, the IdP removes the remaining state associated with $ppid$. The IdP notifies the user of the completion.

Meanwhile, the RP invokes $\text{HUpd}_{\text{RP}}$, computes $k_{a}^\star := k_{a,1}^\star \cdot k_{a,2}^\star, aid^{\star} := (aid_1^{\star})^{k_{a,2}^\star}$, and replaces $
(aid_1^\star,k_{a,1}^\star,\perp)
$ with $
(aid^\star,k_{a}^\star,\perp).
$
Finally, the RP notifies the user upon completion. Once the user knows that registration was successful, the user may forget $aid_1^\star$ and $k_{a,2}^\star$. Instead, the user needs to store $aid^\star$.

During both forms of migration, the IdP learns the correspondence between the respective old and new pseudonyms. This allows it to update the hidden threshold state but does not disclose the RP's identity. User and RP migration therefore replace outdated key material while preserving account unlinkability, partial unobservability, and the threshold state.

\begin{figure}[!h]
\centerline{
    \includegraphics[keepaspectratio=true,width=.70\linewidth]{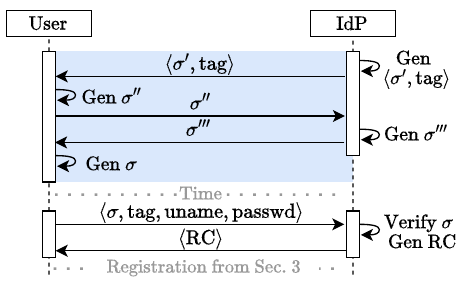}
}
\caption{
    The extended registration process of a user for full anonymity towards the IdP. The blue area is a simplified depiction of a two-round blind-signature issuance.
}
\label{fig:anonymous_acc}
\end{figure}

\subsection{APPIT-SSO: Anonymous Single Sign-On}
\label{sec:anonymous_account}
This section presents an extension of UPPIT aiming to hide the connection between identity verification and the subsequently created IdP account. We call this extension: ``\textbf{A}nonymous \textbf{P}airwise \textbf{P}seudonymous \textbf{I}dentities with \textbf{T}hresholds'' (\textbf{APPIT-SSO}). While the previously presented protocol (UPPIT-SSO) guarantees unlinkability between users and their respective RPs, the IdP may still collect and link user metadata, such as timestamps that reveal usage patterns.
Registration still requires verifying the user, but the resulting account must not be linkable to the identity established during enrollment.

We instantiate this separation with a partially blind signature scheme~\cite{abe1996date,abe2000provably}.
First, the IdP generates material ($\sigma'$) needed to create a partially blind signature associated with a \textit{tag}. This tag is some common information between the IdP and the user, e.g., user attributes like ``adult'' or ``citizenship''. Ensuring that the tag does not disclose the user's identity is crucial.
Next, $\sigma'$ and the \textit{tag} are sent to the user, who generates the second part of the blind signature, $\sigma''$, and sends it to the IdP. The IdP then compute $\sigma'''$ and send it back to the user, who computes the final signature $\sigma$.
The user now has a valid signature of their attributes encoded in the \textit{tag} and unlinkable to their identity.

To create an IdP account, the user presents $\sigma$, the tag, and fresh credentials $\langle \text{uname},\text{passwd} \rangle$. The IdP accepts each valid signature only once and records it as used, preventing repeated account creation through signature replay. The signature authenticates the public tag without revealing the identity from which issuance originated.
Specific partially blind signature constructions, including that of \cite{abe2000provably}, remain interchangeable if they satisfy the required security properties.

If a key is lost or compromised, the IdP can issue a revocation certificate. After successful revocation and replacement of the affected account, the user may obtain a new signature for fresh anonymous enrollment. Users should also delay this enrollment, to reduce timing links between issuance and subsequent account creation.

Once enrolled, registration, sign-on, deletion, and key migration follow the procedures as in UPPIT.

\section{Security and Privacy Analysis} %
\label{sec:proof}

In this section, we analyze the security and privacy of our system. We show that our UPPIT protocol satisfies the properties defined in \cref{sec:req}. Full proofs appear in the appendix \cref{sec:FullProofs} and formal verifications supporting the proof are implemented in EasyCrypt and Tamarin\footnote{\url{https://github.com/UHH-ISS/UPPIT-SSO}}. In each proof, we assume that an adversary may control the messages sent by malicious parties. These parties are malicious RPs, users, or a malicious IdP. The adversary may also receive messages that honest parties send to malicious parties on input controlled by the adversary. We model the latter by providing the adversary with oracles. As an example, consider the SSO setting: an honest user communicates with an honest IdP and a malicious RP. The adversary then receives the oracle $\mathcal{O}\text{SRes}_{\text{HUserIdP}}$. On input of a message sent from the RP to the user, this oracle models the complete message processing by the user and the IdP specified in $\text{SReq}_{\text{User}}, \text{SRes}_{\text{IdP}},$ and $\text{SRes}_{\text{User}}$. It returns the corresponding message from the user to the RP. Furthermore, the adversary does not receive an actual challenge from the security game. Instead, it receives challenge oracles.
The security and privacy proof sketches follow the structure outlined below:

\begin{description}[itemsep=0em, parsep=0pt, labelindent=0pt, leftmargin=2em]
\item[Unlinkability.] A malicious RP sees only pseudonyms that the IdP has rerandomized using a fresh common exponent. Because the user's secret key is a nonzero exponent, the resulting mask is uniformly distributed, making the masked tuple statistically independent of the user. The RP can verify consistency but learns nothing beyond the context and the account bound. Two accounts of the same user therefore appear indistinguishable from accounts of
different users.
\item[Partial Unobservability.] A malicious IdP observes the pairwise pseudonym, which is the RP pseudonym raised to the user's secret key. For two honest RPs, distinguishing which one produced it reduces to a DDH-variant problem. The account and session pseudonyms are independent random values and provide no additional information. The IdP still learns the policy, the threshold, and whether repeated interactions correspond to the same hidden relationship, as permitted by our privacy model and required to enforce per-service thresholds.
\item[Threshold Soundness.] The IdP counts accounts per hidden relationship and rejects additional registrations once the threshold is reached. If a malicious user reports the correct relationship and account pseudonyms, the counter reflects every registration. Any deviation is detected by the IdP signature, the RP's policy check, or the algebraic consistency checks. Exceeding the threshold therefore requires forging a signature or breaking these checks.
\item[Session Binding.] The RP binds each authentication to a fresh session secret and verifies the session pseudonym against it. A valid token must be signed by the IdP, which the user cannot forge, and the RP consumes the session secret after use, preventing old tokens from being replayed. Each successful authentication is therefore bound to a fresh session and a registered account.
\end{description}

\paragraph{Unlinkability}
We show unlinkability in two steps. First, we show that all protocol messages from honest users to a malicious RP contain only information that is independent of the user identity $uid$. There are two exceptions: 1.) the context information $ctx$ used for registration and 2.) the fact that this user has at most $\tau-1$ other accounts. This holds because, except for $ctx, \tau, aid_1, k_{a,2}, aid,$ and signatures, all messages received by the malicious RP have the format
\begin{align*}
  &\overline{puid}:=puid^{\vartheta}, \overline{ppid}:= ppid^{\vartheta}, \\
  &\overline{ppaid}:= ppaid^{\vartheta}, \overline{ppsid}:= ppsid^{\vartheta}
\end{align*}
for $\vartheta \sample \mathbb{Z}_p^*$.
Because the user is honest, these values have been computed by setting
\begin{align*}
&{puid}:=g^{k_u}, {ppid}:= prid^{k_u},  \\
&{ppaid}:= aid^{k_u},{ppsid}:= sid^{k_u},
\end{align*}
where $g$ is a public parameter and $$prid = g^{k_r}, aid = prid^{k_a}, sid = aid^{\xi}.$$ Due to the zero-knowledge proofs $zk(prid)$, $zk(aid)$, and $zk(sid)$ sent by the malicious RP, we may assume that the RP knows $k_r, k_a,$ and $\xi$.
Combining the three sets of equations yields
\begin{align*}
&\overline{puid}=\left(g^{k_u\vartheta}\right), \overline{ppid}= \left(g^{k_u\vartheta}\right)^{k_r}, \\
&\overline{ppaid}= \left(g^{k_u\vartheta}\right)^{k_r k_a},\overline{ppsid}= \left(g^{k_u\vartheta}\right)^{k_r k_a \xi}.
\end{align*}
The adversary controlling the malicious RP can compute $$\overline{ppid}, \overline{ppaid}, \overline{ppsid}$$ by exponentiating $\overline{puid}$ with information known to the adversary, namely $k_r, k_r \cdot k_a,$ and $k_r \cdot k_a \cdot \xi$. Therefore, the adversary cannot learn anything from $\overline{ppid}, \overline{ppaid}, \overline{ppsid}$ that it cannot also learn from $\overline{puid}, k_r, k_a,$ and $\xi$.

Moreover, the honest IdP has chosen $\vartheta$ uniformly in $\mathbb{Z}_p^*$, and $k_u \neq 0$ holds because the user is honest. Therefore, $k_u\vartheta$ is a uniformly random element of $\mathbb{Z}_p^*$ for each execution.
Consequently, $\overline{puid}$ is a random element of $\mathbb{G}$. Thus, the user identity, relationship, account, and session pseudonyms
$\overline{puid}, \overline{ppid}, \overline{ppaid}, \overline{ppsid}$
do not provide any additional information to the adversary.
This remains true even if the adversary has obtained a set of user keys $k_u$ through some leakage.

Thus, we have reduced the question of unlinkability to whether RPs may link accounts based on the information $k_r$, $prid$, $aid_1$, $k_{a,2}$, $k_a$, $aid$, $\xi$, $sid$, $\tau$, and $ctx$. The question also includes whether they may link accounts based on knowledge that protocols failed because assertions were triggered at the IdP.
If the assertions are not triggered, the RP knows two things: First, the context information $ctx$ applies to the new owner of this account, second this owner has at most $\tau-1$ other accounts. Although this knowledge helps the RP link accounts, our model allows the RP to hold it.
In contrast, the RP creates $k_r$ and $prid$ before any interaction with a user. Hence, they cannot themselves contain information about users or accounts. The values $aid_1, k_{a,2}, k_a$, and $aid$ are chosen uniformly at random per account upon contact. The RP chooses $\xi$ and $sid$ for each Single Sign-On with $aid$. Therefore, within our model, the adversary cannot infer any information about the user identity.

\paragraph{Partial Unobservability}
For each Single Sign-On by the same honest user at the same honest RP, the IdP receives the same pairwise pseudonym $ppid$. Hence, the IdP can learn whether an honest user authenticated to the same honest RP as before or to a different honest RP. This holds even if the user uses another account the second time. Therefore, we do not have full unobservability. More importantly, $\tau_r$ and $ctx_r$ constitute the only information that helps the IdP to identify this honest RP. We call this property partial unobservability.

To simplify the proof and its sketch, we show partial unobservability in three steps: First, we reduce partial unobservability to a question about the order of the elements in a particular quintuple. In contrast, the Decisional Diffie-Hellman assumption concerns the indistinguishability of a particular triple from a random triple. Second, we reduce this question about the order of the elements to the indistinguishability of a particular quintuple from a random quintuple. Finally, we reduce this indistinguishability question to the Decisional Diffie-Hellman assumption. Because of these reductions, we regard the intermediate assumptions as modifications of the Decisional Diffie-Hellman assumption.

In the first step, we reduce partial unobservability to the first modification of the Decisional Diffie-Hellman assumption.
For each request by an honest user with identity $uid$ and pseudonym $puid$, the IdP receives at most $\tau, ctx, ppid, ppaid, ppsid$ and a hash value that it can compute itself. The IdP has stored $uid, puid$, and $ctx_i$ in $\text{JUpd}_{\text{IdPfUser}}$ or beforehand, and it learns $uid$ because the channel is authenticated. Hence, the IdP learns at most
$$\tau_r, ctx_r,ctx_i, uid, puid, ppid, ppaid, ppsid$$
about RPs from the user. Independently of user behavior, the IdP knows all RP identities $rid$ and their pseudonyms $prid$. Because of the zero-knowledge proofs checked by the honest user and our assumption on the hardness of DDH, which implies the hardness of computing the discrete logarithm, the pseudonyms of distinct RPs have been chosen independently. We can therefore confine ourselves to a scenario with only two honest RPs in this sketch.
For honest users,
\[
ppid:=prid^{k_u},
ppaid:=aid^{k_u},ppsid:=sid^{k_u}
\]
with $k_u \sample \mathbb{Z}_p^*$, and for honest RPs,
\[
aid:=prid^{k_a},
sid:=aid^{\xi}
\]
with $k_a,\xi \sample \mathbb{Z}_p^*$ chosen uniformly at random and hence independently of $rid$ or $prid$.
Thus, for each account, $$ppaid = ppid^{k_a}, ppsid= ppaid^{\xi}$$ are uniformly random elements of $\mathbb{G}$ that are independent of $prid$. Hence, we may disregard $ppaid$ and $ppsid$ for adversaries that control the IdP and try to identify the RP. Therefore, for RPs with the same $\tau$ and $ctx$, partial unlinkability holds if and only if the IdP cannot link the RP pseudonyms $prid$ to the pairwise pseudonyms $ppid$ while also knowing the user pseudonyms $puid$. This is equivalent to the IdP being unable to distinguish whether the pairwise pseudonyms $ppid_0, ppid_1$ in the quintuple $$prid_0, prid_1, puid, ppid_b, ppid_{(1-b)}$$ appear in the same order as the pseudonyms $prid_0, prid_1$.

By construction, honest users and RPs generate
$$ prid_b = g^{k_{r_b}}, puid = g^{k_u},ppid_b = g^{k_u \cdot k_{r_b}}.$$
Hence, we can reduce the question of partial unobservability to the following modification of the Decisional Diffie-Hellman assumption. For a fixed group and a fixed generator $g$, the adversary is given the quintuple $$g^{x_0}, g^{x_1}, g^{y}, g^{x_by}, g^{x_{(1-b)}y},$$ where $x_0, x_1,y\sample \mathbb{Z}_p^*$ are chosen uniformly at random, and must guess the bit $b$.

In the second step, we reduce this modification of the Decisional Diffie-Hellman assumption to another modification. In this second variant, we consider the quintuple $$g^{x_0}, g^{x_1}, g^{y}, g^{z_b}, g^{w_b}.$$ Here, $x_0,x_1,y, z_1, w_1 \sample \mathbb{Z}_p^*$ are chosen uniformly at random, and $z_0:= x_0y, w_0:=x_1y$. This means that the adversary must check whether both of the last two elements are random or Diffie-Hellman keys. We may have an adversary for the former experiment that is good at guessing the order of the last two elements if they are indeed Diffie-Hellman keys. In the reduction, we therefore check whether this adversary still succeeds in guessing the order if we permute it randomly. Success indicates Diffie-Hellman keys, whereas failure indicates random elements.

In the last step, we reduce the latter variant to the original Diffie-Hellman assumption using a hybrid argument. Given the Diffie-Hellman triple
$$g^{x}, g^{y}, g^{z_b},$$
where $x,y,z_1\sample \mathbb{Z}_p^*$ are chosen uniformly at random and $z_0=xy$, we construct a quintuple that equals one of the two quintuples of the former experiment half of the time. In the other half of the cases, the adversary wins the experiment with probability exactly 50 percent by the nature of the hybrid argument.

\paragraph{Threshold Soundness and Session Binding}
Threshold soundness and session binding hold for similar reasons. The channel between the honest IdP and the malicious user that tries to trick the honest IdP and an honest RP is authenticated. Therefore, the IdP learns the user identity $uid$ and can look up $puid$ in $\mathcal{M}_{\text{User}}$ upon receiving a message from this user. The IdP cannot verify the correctness of the other information, namely $ctx, \tau$, and the relationship, account, and session pseudonyms
$$ppid, ppaid, ppsid.$$
Again, note that $ppid$ is unique for this pair of RP and user. The IdP counts the number of accounts per $ppid$ with $\text{ctr}(ppid)$. Furthermore, $ppaid$ and $ppsid$ are the unique pseudonyms related to this account with identity $aid$ and session ID $sid$, respectively.
The IdP acts as if the information were correct. Later, the RP can verify this correctness. For this purpose, the user forwards a message that the IdP has signed. This message contains the received $ctx, \tau$ and the received but now masked pseudonyms
\begin{align*}
  &\overline{puid}:=puid^{\vartheta}, \overline{ppid}:=ppid^{\vartheta}, \\
  &\overline{ppaid}:=ppaid^{\vartheta}, \overline{ppsid}:=ppsid^{\vartheta}.
\end{align*}
If the user had computed these values correctly, then $$\overline{ppid}=\overline{puid}^{k_r}, \overline{ppaid}=\overline{ppid}^{k_a}, \overline{ppsid}=\overline{ppaid}^{\xi}$$ would have to hold. The exponents $k_r, k_a, \xi$ are known to the honest RP. The honest IdP has constructed $\overline{puid}$ based on the user identity, independently of any information the user has provided after joining.
Thus, in all of our protocols, the honest RP detects incorrect information provided to the IdP or to the honest RP at the latest when checking the equations.

In the deletion protocol, the RP must check the equations and notify the IdP before the IdP fully acts as if the provided information were correct and decreases $\text{ctr}(ppid)$. To guarantee the integrity of the channel through the user for this notification, the IdP and the RP use the pseudonyms $$ppid= puid^{k_r}, \widetilde{puid}= puid^{\theta}.$$ A new $\theta \sample \mathbb{Z}_p^*$ is chosen uniformly at random for each deletion request. They use these pseudonyms to generate a common secret key $$H(\widetilde{ppid})=H(puid^{k_r \theta})$$ in a Diffie-Hellman manner for signing the messages sent through this channel. Hence, $\text{ctr}(ppid)$ always displays at least the number of accounts with respect to\ $ppid$.

\paragraph{Anonymous Account Creation}
The privacy of our anonymous account creation follows directly from the previous proof sketches. The only difference is that we additionally compute a two-round WI-Schnorr partially blind signature beforehand. This has already been proven anonymous in the random oracle model by \cite{abe2000provably}.

\section{Performance Evaluation} %
\label{sec:eval}
In the following, we describe the setup of our experiments used to evaluate the performance of our approach, along with the corresponding results.

\subsection{Setup}
Our approach has been implemented as a fully functional open-source prototype\footnote{\url{https://github.com/UHH-ISS/UPPIT-SSO}}. %
The IdP and RP are written in Rust and share a common library. Both expose a non-blocking REST API, allowing the protocol to be parallelized across the CPU cores. Each core is assigned one Tokio~\cite{tokiors} worker thread. The user client is implemented in two versions: one written in TypeScript as a Node.js library, demonstrating SSO in a browser-based application and another implemented in Rust, showcasing SSO functionality outside the browser context. The system operates on the elliptic curve \textit{NID secp384r1} and uses SHA3-256 hashes. The Rust implementation utilizes OpenSSL for elliptic curve computations, while the Node.js client relies on built-in cryptographic operations. Each experiment was repeated $10^5$ times to measure the mean execution time and standard deviation of each protocol phase, using Criterion.rs~\cite{criterionrs} for benchmarking. For UPPIT, the benchmarks were conducted on the Rust implementations. Further, we used flamegraph~\cite{flamegraph} to identify the operations contributing most to the overhead.
The experiments were conducted on a system with an Apple M4 Pro chip
and 48 GB of RAM.
For OIDC, PPOIDC, UPPRESSO, AIF-ZKP, and OPPID, we used the existing Go benchmark of the OPPID artifact~\cite{oppid_artifacts} to re-run the experiments on our hardware.
For the remaining related work listed in \cref{tab:rw}, we used pinned original implementations with benchmark adapters to measure the sign-on whenever a public implementation was available and could run on our hardware without modifications to its protocol or cryptography.

\begin{table}[!t]
\centering
\caption{Protocol round-trips for each protocol step, showing separate round-trips for the user (U) and the RP, in comparison with the de facto SSO standard OIDC.}
\label{tab:rtts}
\begin{threeparttable}
\begin{tabular}{lccc}
\toprule
    & \textbf{Join} & \textbf{Registration} & \textbf{SSO}  \\
\midrule
OIDC~\cite{sakimura2023openid} & n/a\tnote{1}  & 5-6\tnote{2}            & 5      \\
\emph{Our Work} & RP: 1 / U: 1-3\tnote{3}    & 3            & 3      \\
\bottomrule
\end{tabular}
\begin{tablenotes}
        {\fontsize{8pt}{10pt}\selectfont
        \item[1] Joining the IdP is not part of the OIDC flow.}
        {\fontsize{8pt}{10pt}\selectfont
        \item[2] Optionally the RP can ask the IdP for user info.}
        {\fontsize{8pt}{10pt}\selectfont
        \item[3] Anonymous account creation requires 3 RTT in total.}
\end{tablenotes}
\end{threeparttable}
\end{table}

\subsection{Results}
This section discusses the experimental results, summarized in Tables II to IV. The message complexity of our approach, i.e., how many protocol round-trips are required until a user is authenticated and authorized in our system, is shown in \cref{tab:rtts}.

\paragraph{User Join}
The protocol's overhead during user join comes from generating a key pair and signing a message for the IdP, averaging 0.76 ms (see first column of \cref{tab:eval_results}).
Flame graphs indicate that 60.65\% of the execution time is spent on signature creation.
The IdP's overhead involves validating the message signature, averaging 0.32 ms.
The total user join time is 1.3 ms, with one round-trip (see \cref{tab:rtts}). If the user opts to create an anonymous account as described in \cref{sec:anonymous_account}, this requires two additional round-trips and the computation of a partial blind signature. Since the join process is performed only once per user, the resulting overhead is negligible.

\paragraph{RP Join} The total RP join overhead is slightly higher than that of the user due to the non-interactive ZKP and the additional certificate generation by the IdP and its subsequent verification by the RP. On average, the IdP requires 1.3 ms, while the RP requires 1 ms, slightly more than the user. The average total join time remains low, involving a single round-trip.

\begin{table}[!t]
\centering
\caption{Mean computation times and standard deviations for all phases (Join, Registration, SSO) across RP, User (U), and IdP. All values are in milliseconds.}
\label{tab:eval_results}
\begin{tabular}{llccc}
\toprule
\textbf{Phase} & \textbf{Metric} & \textbf{RP} & \textbf{User} & \textbf{IdP} \\
\midrule
\multirow{2}{*}{\textbf{Join}}
  & Mean        & 1.052   & 0.764   & 1.289 (RP) / 0.327 (U) \\
  & Std. Dev.   & 0.070   & 0.051   & 0.068 (RP) / 0.096 (U) \\
\midrule
\multirow{2}{*}{\textbf{Register}}
  & Mean        & 1.854   & 1.010   & 1.864 \\
  & Std. Dev.   & 0.143   & 0.063   & 0.090 \\
\midrule
\multirow{2}{*}{\textbf{SSO}}
  & Mean        & 2.518   & 0.647   & 2.254 \\
  & Std. Dev.   & 0.115   & 0.038   & 0.168 \\
\bottomrule
\end{tabular}
\end{table}

\paragraph{Registration} Account creation results are summarized in the second column of \cref{tab:eval_results}. The user blinds two values and verifies the ZKP, taking an average of 1 ms. The IdP generates a blinding value, blinds three values, and creates a certificate, requiring 1.86 ms on average. The RP verifies the certificate, generates a ZKP, blinds two values, and compares them to those in the certificate, taking 1.85 ms on average. Overall, the total time for account creation is small, taking three round-trips (see \cref{tab:rtts}), especially since it is a one-time operation per account. Compared to OIDC, our protocol is consistently two round-trips faster, and even three round-trips faster when the RP requests additional \emph{user info} (e.g., name, gender, or email) from the IdP.

\paragraph{Single Sign-On} Results for the SSO are shown in the third column of \cref{tab:eval_results}. Unlike the previous operation, login is not a one-time process. Our experiment shows a low average execution time of 0.65 ms for the user, which is important for low-performance devices, such as those in the IoT sector.
The IdP generates a blinding value, blinds four values, and creates a login certificate, taking an average of 2.25 ms. The RP verifies the certificate, generates a ZKP and three blinded values, and checks their equality with those in the certificate, requiring 2.51 ms. Overall, the total time required for SSO is low, with only three round-trips (see \cref{tab:rtts}), compared to the five round-trips required by the OIDC standard.

\paragraph{Comparison with Related Work} \cref{tab:res_rw} presents the mean SSO execution times and corresponding normalized values for various approaches.

OIDC has the lowest measured RP time, but provide only basic privacy for SSO and do not satisfy the privacy property of unobservability,
thereby avoiding expensive computations.
In contrast, our approach achieves low overall computation time for the user during Single Sign-On while being the only method that meets all requirements outlined in \cref{sec:req} without compromising privacy.
SPRESSO achieves the lowest user-side time at 0.11~ms, and BISON the lowest IdP time at 0.32~ms. However, SPRESSO only provides unobservability and no unlinkability, whereas BISON trades lower RP and IdP computation times for a
user-side operation that is 3.29$\times$ slower than ours.
OPPID employs a pseudonym computation method similar to UPPRESSO but incorporates RP authentication~\cite{kroschewski2025oppid}, which results in higher execution times. In contrast, AIF-ZKP, a predecessor developed by the OPPID authors that lacks the unlinkability feature, utilizes almost identical calculations but achieves lower execution times than OPPID due to the absence of unlinkability.
PPOIDC requires users to generate a computationally expensive proof while allowing the IdP to verify it quickly ~\cite{hammann2020privacy,kroschewski2025oppid}, however, it does not offer additional privacy benefits compared to our approach. Consequently, this method imposes a computational burden on users, which is critical for mobile devices, where intensive computations can lead to unnecessary battery drain.
Compared to OPPID, the approach most similar to ours in terms of privacy and security but lacking support for thresholds, account deletions, and key migrations, our method requires only 50\% of OPPID’s overall execution time while meeting all requirements. However, our protocol introduces some signaling overhead due to the use of multiple pseudonyms, which increases the number of bytes per message.

\begin{table}[!t]
\centering
\begin{threeparttable}
\caption{Comparison of mean SSO computation time (ms) with related work. Normalized values: $<1.0$ are faster, and values $>1.0$ are slower than our work.}
\label{tab:res_rw}

\setlength{\tabcolsep}{3pt}     %

\begin{tabular}{lcccccc}
\toprule
 & \multicolumn{2}{c}{RP} & \multicolumn{2}{c}{User} & \multicolumn{2}{c}{IdP} \\
\cmidrule(lr){2-3}\cmidrule(lr){4-5}\cmidrule(lr){6-7}
\textbf{Approach} & [ms] & norm. & [ms] & norm. & [ms] & norm. \\
\midrule
OIDC~\cite{sakimura2023openid} & \textbf{0.02} & 0.01 & n/a & n/a & 0.70 & 0.31 \\
PPOIDC~\cite{hammann2020privacy} & 0.02 & 0.01 & 1133 & $1.8 \cdot 10^3$ & 2.67 & 1.18 \\
UPPRESSO~\cite{guo2021uppresso} & 0.40 & 0.16 & 0.21 & 0.33 & 0.92 & 0.41 \\
AIF-ZKP~\cite{kroschewski2023save} & 3.38 & 1.34 & 0.89 & 1.37 & 4.67 & 2.07 \\
OPPID~\cite{kroschewski2025oppid} & 4.05 & 1.61 & 1.56 & 2.41 & 5.04 & 2.23 \\
EL PASSO~\cite{zhang2021passo} & 2.66 & 1.06 & 1.58 & 2.44 & n/a\tnote{1} & n/a \\
BISON~\cite{heher2024bison} & 0.88 & 0.35 & 2.13 & 3.29 & \textbf{0.32} & 0.14 \\
UnlimitID~\cite{isaakidis2016unlimitid} & n/a\tnote{1} & n/a & 3.89 & 6.01 & 2.03 & 0.90 \\
SPRESSO~\cite{fett2015spresso} & 0.43 & 0.17 & \textbf{0.11} & 0.17 & 39.36 & 17.46 \\
Idemix~\cite{camenisch2002design,hyperledger2020idemixgen}\tnote{2} & 2.78 & 1.10 & 1.60 & 2.48 & n/a\tnote{1} & n/a \\
U-Prove~\cite{paquin2011u} & 11.79 & 4.68 & 5.84 & 9.03 & n/a\tnote{1} & n/a \\
\midrule
\textit{Our Work} & 2.52 & 1.00 & 0.65 & 1.00 & 2.25 & 1.00 \\
\bottomrule
\end{tabular}
\begin{tablenotes}
    {\fontsize{8pt}{10pt}\selectfont
        \item[1] No active role or computation during sign-on.}
        \item[2] Hyperledger uses the same Go implementation from IBM.
\end{tablenotes}
\end{threeparttable}
\end{table}

\section{Limitations and Enhancements}
\label{sec:limits}
Our threat model makes the following assumptions and trade-offs, which we consider sufficient for our setting. We do not protect against re-identification attacks in which users voluntarily disclose personally identifiable information (e.g., names, addresses, emails) to an RP or IdP, as such risks are under user control and can be avoided. Finally, we do not aim to achieve unlinkability against colluding RPs and the IdP, as this is infeasible without weakening the threat model: metadata alone (e.g., login timing) can reveal the user, and countermeasures such as batching conflict with the requirement for fast SSO logins.

\section{Conclusion}
\label{sec:conclusion}
This paper introduces an unlinkable SSO system that employs pairwise pseudonyms and RP-defined thresholds to deliver robust privacy guarantees.
To the best of our knowledge, it is the first privacy-preserving Single Sign-On system that simultaneously supports unlinkability, partial unobservability, multiple anonymous accounts per RP, and the full account lifecycle including account deletion and key migration.
Both theoretical analysis and experimental evaluation confirm that our approach preserves unlinkability between users and their respective RPs without compromising performance. We further showed that our system remains unlinkable even in the presence of malicious users, RPs, and IdP.

In future work, we aim to enhance the system to prevent the IdP from learning the number of accounts at the same RP associated with a user and the thresholds during registration.

\section*{Acknowledgment}
We thank Sylvain Chatel for his valuable feedback.
The authors used generative AI to revise the text in this paper to improve the text quality without adding new information.

\bibliographystyle{IEEEtran}
\bibliography{bib}

\begin{thebibliography}{10}
\providecommand{\url}[1]{#1}
\csname url@samestyle\endcsname
\providecommand{\newblock}{\relax}
\providecommand{\bibinfo}[2]{#2}
\providecommand{\BIBentrySTDinterwordspacing}{\spaceskip=0pt\relax}
\providecommand{\BIBentryALTinterwordstretchfactor}{4}
\providecommand{\BIBentryALTinterwordspacing}{\spaceskip=\fontdimen2\font plus
\BIBentryALTinterwordstretchfactor\fontdimen3\font minus
  \fontdimen4\font\relax}
\providecommand{\BIBforeignlanguage}[2]{{%
\expandafter\ifx\csname l@#1\endcsname\relax
\typeout{** WARNING: IEEEtran.bst: No hyphenation pattern has been}%
\typeout{** loaded for the language `#1'. Using the pattern for}%
\typeout{** the default language instead.}%
\else
\language=\csname l@#1\endcsname
\fi
#2}}
\providecommand{\BIBdecl}{\relax}
\BIBdecl

\bibitem{Expedia}
N.~Heath, ``Expedia on how one extra data field can cost \$12m,''
  \url{https://www.zdnet.com/article/expedia-on-how-one-extra-data-field-can-cost-12m/},
  2010, accessed: 2024-10-18.

\bibitem{nist80063c4}
\BIBentryALTinterwordspacing
{National Institute of Standards and Technology}, ``Digital identity
  guidelines: Federation and assertions,'' National Institute of Standards and
  Technology (NIST), NIST Special Publication 800-63C-4, 2025, accessed:
  2026-07-09. [Online]. Available:
  \url{https://pages.nist.gov/800-63-4/sp800-63c.html}
\BIBentrySTDinterwordspacing

\bibitem{ammari2019self}
T.~Ammari, S.~Schoenebeck, and D.~Romero, ``Self-declared throwaway accounts on
  reddit: How platform affordances and shared norms enable parenting disclosure
  and support,'' \emph{Proceedings of the ACM on human-computer interaction},
  vol.~3, no. CSCW, pp. 1--30, 2019.

\bibitem{tabassum2024investigating}
M.~Tabassum, A.~Mackey, A.~Schuett, and A.~Lerner, ``Investigating moderation
  challenges to combating hate and harassment: The case of $\{$Mod-Admin$\}$
  power dynamics and feature misuse on reddit,'' in \emph{33rd USENIX Security
  Symposium (USENIX Security 24)}, 2024, pp. 37--54.

\bibitem{guo2025throwaway}
C.~Guo and K.~Caine, ``Throwaway accounts and moderation on reddit,'' in
  \emph{Symposium on Usable Security and Privacy (USEC)}, 2025.

\bibitem{dey2010pseudoid}
A.~Dey and S.~Weis, ``{PseudoID: Enhancing Privacy for Federated Login},''
  \emph{Hot topics in privacy enhancing technologies}, 2010.

\bibitem{camenisch2002design}
J.~Camenisch and E.~Van~Herreweghen, ``Design and implementation of the idemix
  anonymous credential system,'' in \emph{Proceedings of the 9th ACM Conference
  on Computer and Communications Security}, 2002, pp. 21--30.

\bibitem{fett2015spresso}
D.~Fett, R.~K{\"u}sters, and G.~Schmitz, ``Spresso: A secure,
  privacy-respecting single sign-on system for the web,'' in \emph{Proceedings
  of the 22nd ACM SIGSAC Conference on Computer and Communications Security},
  2015, pp. 1358--1369.

\bibitem{isaakidis2016unlimitid}
M.~Isaakidis, H.~Halpin, and G.~Danezis, ``Unlimitid: Privacy-preserving
  federated identity management using algebraic macs,'' in \emph{Proceedings of
  the 2016 ACM on Workshop on Privacy in the Electronic Society}, 2016, pp.
  139--142.

\bibitem{halpin2017nextleap}
H.~Halpin, ``{NEXTLEAP: Decentralizing Identity with Privacy for Secure
  Messaging},'' in \emph{Proceedings of the 12th International Conference on
  Availability, Reliability and Security}, 2017.

\bibitem{paquin2011u}
C.~Paquin and G.~Zaverucha, ``U-prove cryptographic specification v1. 1,''
  \emph{Technical Report, Microsoft Corporation}, 2011.

\bibitem{sakimura2023openid}
N.~Sakimura, J.~Bradley, M.~B. Jones, B.~de~Medeiros, and C.~Mortimore,
  ``{OpenID Connect Core 1.0 incorporating errata set 2},'' OpenID Foundation,
  Dec. 2023, version of 15 December 2023.
  \url{https://openid.net/specs/openid-connect-core-1_0.html}.

\bibitem{signInWithApple}
\BIBentryALTinterwordspacing
A.~Inc., ``Sign in with apple,'' October 2023, accessed on 2024-11-05.
  [Online]. Available: \url{https://developer.apple.com/sign-in-with-apple/}
\BIBentrySTDinterwordspacing

\bibitem{EUDI_ARF_3_0_0}
{European Digital Identity Cooperation Group}, ``European digital identity
  wallet: Architecture and reference framework,''
  \url{https://github.com/eu-digital-identity-wallet/eudi-doc-architecture-and-reference-framework/tree/v3.0.0},
  2026, version 3.0.0.

\bibitem{kroschewski2025oppid}
M.~Kroschewski, A.~Lehmann, and C.~{\"O}zbay, ``Oppid: single sign-on with
  oblivious pairwise pseudonyms,'' \emph{Proceedings on Privacy Enhancing
  Technologies}, 2025.

\bibitem{easycrypt_software}
\BIBentryALTinterwordspacing
{EasyCrypt Developers}, ``Easycrypt: Computer-aided cryptographic proofs,''
  software. [Online]. Available: \url{https://github.com/EasyCrypt/easycrypt}
\BIBentrySTDinterwordspacing

\bibitem{tamarin_software}
\BIBentryALTinterwordspacing
{Tamarin Prover Developers}, ``The tamarin prover,'' software for security
  protocol verification. [Online]. Available:
  \url{https://github.com/tamarin-prover/tamarin-prover}
\BIBentrySTDinterwordspacing

\bibitem{rfc6749}
D.~Hardt, ``The oauth 2.0 authorization framework,'' Internet Requests for
  Comments, RFC 6749, 2012.

\bibitem{webauthn3}
{W3C}, ``{Web Authentication: An API for accessing Public Key Credentials -
  Level 3},'' October 2023, \url{https://www.w3.org/TR/webauthn-3/}.

\bibitem{fido2}
{FIDO Alliance}, ``{FIDO2: User Authentication Specifications Overview},''
  November 2025, \url{https://fidoalliance.org/specifications/}.

\bibitem{fett2015analyzing}
D.~Fett, R.~K{\"u}sters, and G.~Schmitz, ``Analyzing the browserid sso system
  with primary identity providers using an expressive model of the web,'' in
  \emph{Computer Security--ESORICS 2015: 20th European Symposium on Research in
  Computer Security, Vienna, Austria, September 21-25, 2015, Proceedings, Part
  I 20}.\hskip 1em plus 0.5em minus 0.4em\relax Springer, 2015, pp. 43--65.

\bibitem{asghar2018prima}
M.~R. Asghar, M.~Backes, and M.~Simeonovski, ``Prima: Privacy-preserving
  identity and access management at internet-scale,'' in \emph{2018 IEEE
  International Conference on Communications (ICC)}.\hskip 1em plus 0.5em minus
  0.4em\relax IEEE, 2018, pp. 1--6.

\bibitem{simeonovski2015oblivion}
M.~Simeonovski, F.~Bendun, M.~R. Asghar, M.~Backes, N.~Marnau, and P.~Druschel,
  ``Oblivion: Mitigating privacy leaks by controlling the discoverability of
  online information,'' in \emph{ACNS 2015}, 2015.

\bibitem{hyperledger2020idemixgen}
{Hyperledger}, ``{Identity Mixer MSP configuration generator (idemixgen)},''
  2020, accessed: 2024-11-05.

\bibitem{he2024arpsso}
J.~He, L.~Lei, Y.~Wang, P.~Wang, and J.~Jing, ``Arpsso: an oidc-compatible
  privacy-preserving sso scheme based on rp anonymization,'' in \emph{European
  Symposium on Research in Computer Security}.\hskip 1em plus 0.5em minus
  0.4em\relax Springer, 2024, pp. 268--288.

\bibitem{sabouri2015abc4trust}
A.~Sabouri and K.~Rannenberg, ``Abc4trust: protecting privacy in identity
  management by bringing privacy-abcs into real-life,'' in \emph{Privacy and
  Identity Management for the Future Internet in the Age of Globalisation: 9th
  IFIP WG 9.2, 9.5, 9.6/11.7, 11.4, 11.6/SIG 9.2. 2 International Summer
  School, Patras, Greece, September 7-12, 2014, Revised Selected Papers
  9}.\hskip 1em plus 0.5em minus 0.4em\relax Springer, 2015, pp. 3--16.

\bibitem{alpar2017irma}
G.~Alp{\'a}r, F.~Van Den~Broek, B.~Hampiholi, B.~Jacobs, W.~Lueks, and
  S.~Ringers, ``Irma: practical, decentralized and privacy-friendly identity
  management using smartphones,'' in \emph{10th Workshop on Hot Topics in
  Privacy Enhancing Technologies (HotPETs 2017)}, 2017, pp. 1--2.

\bibitem{rannenberg2015attribute}
K.~Rannenberg, J.~Camenisch, and A.~Sabouri, ``Attribute-based credentials for
  trust,'' \emph{Identity in the Information Society, Springer}, 2015.

\bibitem{BSI_TR03110_2016}
{BSI (Federal Office for Information Security)}, ``Advanced security mechanisms
  for machine readable travel documents and eidas token – part 2: Protocols
  for electronic identification, authentication and trust services (eidas),''
  Tech. Rep. TR-03110, Dec. 2016.

\bibitem{zhang2021passo}
Z.~Zhang, M.~Kr{\'o}l, A.~Sonnino, L.~Zhang, and E.~Rivi{\`e}re, ``El passo:
  efficient and lightweight privacy-preserving single sign on,''
  \emph{Proceedings on Privacy Enhancing Technologies}, 2021.

\bibitem{guo2021uppresso}
\BIBentryALTinterwordspacing
C.~Guo, J.~Lin, Q.~Cai, W.~Wang, F.~Li, Q.~Wang, J.~Jing, and B.~Zhao,
  ``Uppresso: Untraceable and unlinkable privacy-preserving single sign-on
  services,'' 2022. [Online]. Available: \url{https://arxiv.org/abs/2110.10396}
\BIBentrySTDinterwordspacing

\bibitem{eudi_data_deletion_2025}
\BIBentryALTinterwordspacing
{European Commission}, ``{{L+M}: Requesting Erasure of Personal Data at a
  Wallet-Relying Party and Reporting a Wallet-Relying Party to the Competent
  Data Protection Supervisory Authority},'' May 2025. [Online]. Available:
  \url{https://eudi.dev/latest/discussion-topics/l\%2Bm-data-deletion-and-reporting-of-wrp-to-dpa/}
\BIBentrySTDinterwordspacing

\bibitem{xu2023miso}
R.~Xu, S.~Yang, F.~Zhang, and Z.~Fang, ``Miso: legacy-compatible
  privacy-preserving single sign-on using trusted execution environments,'' in
  \emph{2023 IEEE 8th European Symposium on Security and Privacy
  (EuroS\&P)}.\hskip 1em plus 0.5em minus 0.4em\relax IEEE, 2023, pp. 352--372.

\bibitem{hammann2020privacy}
S.~Hammann, R.~Sasse, and D.~Basin, ``Privacy-preserving openid connect,'' in
  \emph{Proceedings of the 15th ACM Asia conference on computer and
  communications security}, 2020, pp. 277--289.

\bibitem{kroschewski2023save}
M.~Kroschewski and A.~Lehmann, ``Save the implicit flow? enabling
  privacy-preserving rp authentication in openid connect,'' \emph{Proceedings
  on Privacy Enhancing Technologies}, 2023.

\bibitem{heher2024bison}
J.~Heher, L.~Heimberger, and S.~More, ``Bison: Blind identification through
  stateless scope-specific derivation,'' \emph{arXiv preprint
  arXiv:2406.01518}, 2024.

\bibitem{rfc8446}
\BIBentryALTinterwordspacing
E.~Rescorla, ``{The Transport Layer Security (TLS) Protocol Version 1.3},'' RFC
  8446, Aug. 2018. [Online]. Available:
  \url{https://www.rfc-editor.org/info/rfc8446}
\BIBentrySTDinterwordspacing

\bibitem{katz-introduction-2007}
J.~Katz and Y.~Lindell, \emph{Introduction to Modern Cryptography},
  2nd~ed.\hskip 1em plus 0.5em minus 0.4em\relax {CRC} Press, 2007.

\bibitem{abe1996date}
M.~Abe and E.~Fujisaki, ``How to date blind signatures,'' in
  \emph{International Conference on the Theory and Application of Cryptology
  and Information Security}.\hskip 1em plus 0.5em minus 0.4em\relax Springer,
  1996, pp. 244--251.

\bibitem{abe2000provably}
M.~Abe and T.~Okamoto, ``Provably secure partially blind signatures,'' in
  \emph{Advances in Cryptology—CRYPTO 2000: 20th Annual International
  Cryptology Conference Santa Barbara, California, USA, August 20--24, 2000
  Proceedings 20}.\hskip 1em plus 0.5em minus 0.4em\relax Springer, 2000, pp.
  271--286.

\bibitem{tokiors}
{Tokio Developers}, ``{Tokio}: A runtime for writing reliable, asynchronous,
  and slim applications with {Rust},'' \url{https://github.com/tokio-rs/tokio},
  2026, version 1.38.0, accessed November 16, 2026.

\bibitem{criterionrs}
B.~Heisler and J.~Aparicio~{et al.}, ``Criterion.rs: Statistics-driven
  benchmarking library for rust,''
  \url{https://github.com/bheisler/criterion.rs}, 2026, version 0.5.1, accessed
  November 16, 2026.

\bibitem{flamegraph}
{Ferrous Systems GmbH et al.}, ``[cargo-]flamegraph: Easy flamegraphs for rust
  projects and everything else,''
  \url{https://github.com/flamegraph-rs/flamegraph}, 2026, version 0.6.7,
  accessed November 16, 2026.

\bibitem{oppid_artifacts}
M.~Kroschewski, ``{OPPID: Single Sign-On with Oblivious Pairwise Pseudonyms
  Artifacts},'' \url{https://github.com/jmakr0/OPPID-artifacts}, 2025,
  accessed: 2026-04-14.

\end{thebibliography}

\appendices

\section{Data Availability}
We will publicly release our protocol implementation upon publication under an open-source license. The corresponding artifacts are available at: {\ttfamily\url{https://github.com/UHH-ISS/UPPIT-SSO}}.

The repository contains a \texttt{README.md} file with step-by-step instructions to deploy the system, execute the implementation, reproduce all experiments, and generate the reported benchmarks and flame graphs. A \texttt{docker-compose} setup is provided to ensure a consistent and reproducible execution environment with minimal setup effort.
However, we executed all scripts natively on our machine without Docker. We also provide scripts for running the benchmarks natively. These require all necessary dependencies to be installed on the host system.
The repository also includes a copy of the OPPID evaluation artifacts \cite{oppid_artifacts} and the pinned original implementations with benchmark adapters for EL PASSO, BISON, UnlimitID, SPRESSO, IBM Idemix, U-Prove. These enable the reproduction of the related work results. Hyperledger Idemix builds on the Go implementation of IBM Idemix. We therefore did not conduct separate benchmarks for Hyperledger Idemix.
Our artifact contains formal verification in EasyCrypt and Tamarin.

All experiments reported in the paper can be reproduced using the provided artifacts.
\section{Ethical Considerations}
We have carefully considered the ethical implications in accordance with the conference guidelines.
Our work affects users, relying parties (RPs), identity providers (IdPs), and regulators. We aim to strengthen privacy while preserving deployability and resistance to abuse. In the following, we discuss our approach with respect to benefits, risks and harms, mitigations, respect for law and the public interest, and research ethics.

\paragraph{Benefits}
Our system reduces cross-service tracking by preventing IdPs from observing logins and preventing RPs from linking accounts. This enhances user privacy and autonomy. Privacy-preserving attribute proofs (e.g., age thresholds) support data minimization and reduce the need for invasive data collection. Supporting bounded unlinkable identities via thresholds improves usability while enabling controlled account multiplicity. We also support the full lifecycle of SSO, i.e., account creation, login, account deletion, and key migration.

\paragraph{Risks and Harms}
Anonymity may introduce risks by facilitating Sybil attacks, enabling evasion of bans, and reducing accountability, which malicious actors may exploit. Furthermore, stronger anonymity may create tension with regulatory enforcement goals.

\paragraph{Mitigations, Laws and Public Interests}
We mitigate these risks through threshold support, which allows RPs to limit the number of accounts per user. We also provide full lifecycle support (deletion and key migration), preventing permanent exhaustion of identities. Our design is compatible with existing defenses such as rate limiting.

The system does not eliminate accountability. RPs and IdPs may cooperate under legal authority (e.g., court orders) to enforce actions such as permanent bans or, where possible, identify users. However, our anonymous SSO protocol extension (see APPIT-SSO~\cref{sec:anonymous_account}) intentionally prevents deanonymization. In such cases, enforcement must rely on external data (e.g., IP-based identification).

\paragraph{Research Ethics}
Our work is theoretical and system-oriented. We do not collect user data, interact with human subjects, or experiment on live systems; thus, we avoid risks related to consent, data protection, or service disruption.

We conclude that the privacy benefits outweigh the potential risks. The system reduces structural privacy harms of centralized SSO while incorporating safeguards against abuse. Although stronger privacy limits certain forms of accountability, this trade-off is explicit, bounded, and consistent with data minimization and user rights. We therefore consider both the research and its publication ethically justified.
\begin{table}[!t]
    \centering
    \caption{The notation and symbols used in this paper.}
    \label{notationtable}
    \setlength{\tabcolsep}{3.5pt}     %
    \resizebox{\columnwidth}{!}{%
    \begin{tabular}{l p{5.5cm}}
        \toprule
        \textbf{Notation} & \textbf{Description} \\
        \midrule
        $r$ & A relying party $r$ (RP) with ID $rid \in \mathcal{R}$.\\
        $u$ & A user $u$ with ID $uid \in \mathcal{U}$.\\
        $i$ & The identity provider (IdP).\\
        \midrule
        $\tau_r, \tau$ & Thresholds.\\
        $\xi, \vartheta, \theta$ & Random secret values. \\
        $\widebar{x}, \widetilde{x}$ & Masked value of $x$.\\
        $cert_x$ & Certificate of entity $x$ containing their ID.\\
        $prid$ & RP-specific pseudonymous identity. \\
        $puid$ & User-specific pseudonymous identity. \\
        $aid$ & RP-specific account identity. \\
        $sid$ & Session identity for account identity $aid$. \\
        $ppid$ & RP-user-specific pairwise pseudo. ID. \\
        $ppaid$ & RP-user-specific pairw. pseudo. account ID. \\
        $ppsid$ & Pairwise pseudonymous session ID. \\
        $k_r$ & Secret key $k_r$ w.r.t. pseudo. ID of entity $r$. \\
        $k_u$ & Secret key $k_u$ w.r.t. pseudo. ID of entity $u$. \\
        $k_a$ & Secret key $k_a$ w.r.t. account ID $aid$. \\
        $ctx_{r}$ & User attributes required by the RP.
        \\
        $ctx_{i}$ & User attributes stored by the IdP.
        \\
        \midrule
        $\text{ctr}({\textit{ppid}})$ & Counter of registrations with $ppid$.\\%
        $\sigma_x(m)$ & Signature of message $m$ by entity $x$. \\
        $\sigma_{xy}(m)$ & Signature of message $m$ with a symmetric key shared between entities $x$ and $y$. \\
        $[m]_{x}$ & Signed message $[ m, \sigma_x(m)]$.\\
        $[m]_{xy}$ & Signed message $[ m, \sigma_{xy}(m)]$.\\
        $zk(prid)$ & non-interactive zero-knowledge proof that the discrete log of $prid$ is known \\
        \midrule
        $\mathcal{M}_{\text{tmpAcc}}$ & RP-specific member set of $(aid,k_a)$.\\
        $\mathcal{M}_{\text{Acc}}$ & RP-specific member set of $(aid,k_a,\xi)$.\\
        $\mathcal{M}_{\text{RP}}$ & IdP-specific member set of $(rid, prid)$.\\
        $\mathcal{M}_{\text{UserCtx}}$ & IdP-specific member set of $(uid, ctx_i)$.\\
        $\mathcal{M}_{\text{User}}$ & IdP-specific member set of $(uid, puid)$. \\
        $\mathcal{M}_{\text{UserCon}}(ppid))$ & IdP-spec. mem. set of $ppid'$ of RP and user. \\
        $\mathcal{M}_{\text{UserAcc}}(ppid)$ & IdP-spec.\ mem. set of $(ppaid, ppsid, m, h)$. \\
        $\mathcal{M}_{\text{UserPP}}(puid)$ & IdP-spec. mem. set of $(ppid,\text{ctr}(ppid),$ $\tau(ppid), \mathcal{M}_{\text{UserAcc}}(ppid), \mathcal{M}_{\text{UserCon}}(ppid)))$. \\
        $\mathcal{M}_{\text{UserPP}}$ & IdP-specific set of $(puid,\mathcal{M}_{\text{UserPP}}(puid))$ \\
        \bottomrule
    \end{tabular}
    }%
\end{table}
\section{Proofs of UPPIT}
\label{sec:FullProofs}
In this section, we present complete proofs
of our protocols and demonstrate that they satisfy all the security and privacy properties outlined in \cref{sec:req}. The oracles are defined in Figures \cref{fig:detailedprotocol} to \cref{fig:oracle_thresholdasession}. A detailed notation is given in \cref{notationtable} and a formal model of initialization, state updates, joining, registration, and SSO-based authentication (see~\cref{fig:detailedprotocol}), as well as the processes for account deletion and key or account migration (see~\cref{fig:detailedprotocol_deletion} and \cref{fig:detailedprotocol_deletion_2}).

\subsection{Unlinkability}
\label{sec:proof_unlinkability}
In the following, we prove the unlinkability of our protocol. Recall that unlinkability ensures that the user's identity remains hidden from the RP, which identifies users only by their RP-specific account identifiers. Consequently, if a user authenticates with two different accounts at one RP, the RP cannot determine whether these accounts belong to the same user or to different users.

\begin{lemma} \label{lem:unlink1}
$\forall$ adversaries $\mathcal{A} \colon  \exists$ adversary $\mathcal{A}'\colon$
$$Pr[\text{Exp}_{\mathcal{A}, \text{UPPIT}}^{\text{UNLINK}}(\kappa)]= Pr[\text{Exp}_{\mathcal{A}', \text{UPPIT}}^{\text{REDUNLINK}}(\kappa)].$$
\end{lemma}
\begin{proof}
Construct $\mathcal{A}'$ on input $1^{\kappa}, \text{RP}_{\text{Cert}}, \mathbb{G}, g, pk_i, sk_i$ and access to all oracles in $\mathcal{O}\text{s}^{\text{REDUNLINK}}$ as follows:
\begin{itemize}
  \item $\mathcal{O}\text{s}^{\text{rebuiltUNLINK}}:= \mathcal{O}\text{s}^{\text{REDUNLINK}} \setminus \{\mathcal{O}\text{SInit}_{\text{HUser}}^{\text{REDUNLINK}},$ \\
        $\text{\hspace{0.25cm}} \mathcal{O}\text{RReq}_{\text{HUserIdP}}^{\text{REDUNLINK}}, \mathcal{O}\text{RReq}_{\text{HUserIdP}}^{\text{REDUNLINK}, b},$ \\
        $\text{\hspace{0.25cm}} \mathcal{O}\text{DReq}_{\text{HUserIdP}}^{\text{REDUNLINK}}, \mathcal{O}\text{SReq}_{\text{HUserIdP}}^{\text{REDUNLINK}}\} $
  \item Construct $\mathcal{O}\text{SInit}_{\text{HUser}}^{\text{rebuiltUNLINK}}$ on input $rid, aid$ as follows: Call $\mathcal{O}\text{SInit}_{\text{HUser}}^{\text{REDUNLINK}}(rid, aid)$. Output $aid$.
  \item $\forall \mathcal{O}X_Y \in \{\mathcal{O}\text{RReq}_{\text{HUserIdP}}^{\text{REDUNLINK}},\mathcal{O}\text{RReq}_{\text{HUserIdP}}^{\text{REDUNLINK}, b}\}\colon$ \\
        Construct $\mathcal{O}X_Y^{\text{rebuiltUNLINK}}$ on input in particular $rid, aid_1$ as follows: \pcassert $prid$ w.r.t.\ $rid$ is known to $\mathcal{A}$. Call $\mathcal{O}X_Y(\dots, rid, aid_1, \dots)$ and receive $k_{a,2}$. Output $$aid_1, k_{a,2}, [g^{r}, prid^r, aid^r]_i,$$ where $r,t\sample \mathbb{Z}_p^*$.
  \item $\forall \mathcal{O}X_Y \in \{\mathcal{O}\text{RReq}_{\text{HUserIdP}}^{\text{REDUNLINK}},\mathcal{O}\text{RReq}_{\text{HUserIdP}}^{\text{REDUNLINK}, b}$, \\
        $\text{\hspace{0.25cm}} \mathcal{O}\text{SReq}_{\text{HUserIdP}}^{\text{REDUNLINK}},\mathcal{O}\text{DReq}_{\text{HUserIdP}}^{\text{REDUNLINK}}\}\colon$ \\
  Construct $\mathcal{O}X_Y^{\text{rebuiltUNLINK}}$ on input in particular $rid, aid, sid$ as follows: \pcassert $prid$ w.r.t.\ $rid$ is known to $\mathcal{A}$. Call $\mathcal{O}X_Y^{\text{UNLINK}}(rid, aid, \dots)$.
  For $X=\text{SReq}$ output $$aid, [g^{r}, prid^r, aid^r, sid^r]_i,$$ and for $X=\text{DReq}$ output $$aid, [g^{r}, prid^r, aid^r, sid^r, g^{t}]_i$$ where $r,t\sample \mathbb{Z}_p^*$. %
  For $\text{DReq}$, additionally to its output, the stored information needs to be adjusted. Compute and store $$m:=[g^{r}, prid^r, aid^r, sid^r, g^{t}]_i$$ and $$k_{ri}:=H(prid^t).$$
  
\end{itemize}
If $prid$ would not be known to the adversary this would mean that $\mathcal{O}\text{JUpd}^{\text{rebuiltUNLINK}}_{\text{HIdPfRP}}(prid)$ was not called, i.e. this malicious RP has not joined and hence the oracle should abort. Apart from this abortion, the constructed oracle also yields the desired output:
The actual output of $\mathcal{O}X_{\text{HUserIdP}}^{\text{UNLINK}}$ with $X=\text{RReq}$ is $$[puid^{\theta}, ppid^{\theta}, ppaid^{\theta}]_i = [g^{\theta\cdot k_u}, prid^{\theta\cdot k_u}, aid^{\theta \cdot k_u}]_i$$ where $\theta \sample \mathbb{Z}_p^*$. Now, $\theta \cdot k_u$ admits the same distribution as $\theta$. Hence, $\theta \cdot k_u$ admits the same distribution as $r$, and so the triples output by $\mathcal{O}X_{\text{HUserIdP}}^{\text{UNLINK}}$ and $\mathcal{O}X_{\text{HUserIdP}}^{\text{rebuiltUNLINK}}$ for $X=\text{RReq}$ are identical.
Similarly, we can argue for $X \in \{\text{SReq}, \text{DReq}\}$. This results in the equality that was to be proven.
\end{proof}

\begin{lemma} \label{lem:unlink2}
$\forall$ adversaries $\mathcal{A}\colon Pr[\text{Exp}_{\mathcal{A}, \text{UPPIT}}^{\text{REDUNLINK}}(\kappa)] = \frac{1}{2}$.
\end{lemma}
\begin{proof}
Here, the output of all oracles with input corresponding to an honest user and a malcious RP (i.e. $uid \in \text{HUser}$ and $rid \in \text{HRP}$) is either a normal return without a value, the value $k_{a,2}$, which is chosen uniformly in $\mathbb{Z}_p^*$ and hence is independent from $b$, or an assertion. Whether an assertion occurs or not is the only information the challenge bit $b$ can influence. The assertions that are not independent of $b$ are exactly
\begin{itemize}
  \item the assertions in $\mathcal{O}\text{RReq}_{\text{HUser}}(uid/uid_b, rid, \dots)$ (called by $\mathcal{O}\text{RReq}_{\text{HUserIdP}}^{\text{REDUNLINK}}(uid, rid, \dots)$ and \\$\mathcal{O}\text{RReq}_{\text{HUserIdP}}^{\text{REDUNLINK}}(uid_0, uid_1, rid, \dots))$, which check whether there has been an invocation of $\mathcal{O}\text{RInit}_{\text{HUser}}(uid/uid_b, rid)$ (called by $\mathcal{O}\text{RInit}_{\text{HUser}}^{\text{REDUNLINK}}(uid, rid)$ and \\$\mathcal{O}\text{RInit}_{\text{HUser}}^{\text{REDUNLINK}}(uid_0,uid_1, rid)$) for the same user and RP
  \item and the assertions in the registration checking the counter against the threshold.
\end{itemize}
But for all these cases $regposs$ is false and the experiment aborts. Hence, all cases in which the experiment does not abort are cases in which everything the adversary sees is independent of $b$.
\end{proof}

\begin{theorem}
  $\forall$ adversaries $\mathcal{A} \colon \Pr[\text{Exp}_{\mathcal{A}, \text{UPPIT}}^{\text{UNLINK}}(\kappa)] = \frac{1}{2}$.
\end{theorem}
\begin{proof}
Follows directly from \cref{lem:unlink1} and \cref{lem:unlink2}.
\end{proof}

\subsection{Partial Unobservability}
\label{sec:proof_partial_unobervability}
In the following, we prove that our protocol is partially unobservable. Recall that partial unobservability ensures that, the RP's identity remains hidden from the IdP, preventing the IdP from determining which RPs the user accesses.

\begin{lemma} \label{lem:unobs1}
$\forall$ probabilistic polynomial-time adversaries $\mathcal{A} \colon  \exists$ adversary $\mathcal{A}'$ and polynomials $p_{\text{User}},p_{\text{RP}}  \colon$
\begin{align*}
    &\left\lvert \Pr[\text{Exp}_{\mathcal{A}, \text{UPPIT}}^{\text{PARTUNOBS}}(\kappa)]- \frac{1}{2}\right\rvert \\
    &\leq p_{\text{User}}(\kappa) \binom{p_{\text{RP}}(\kappa)}{2}\left\lvert \Pr[\text{Exp}_{\mathcal{A}', \text{UPPIT}}^{\text{DDH}}(\kappa)]-\frac{1}{2}\right\rvert.
\end{align*}
\end{lemma}
\begin{proof}
Construct $\mathcal{A}'$ on input $1^{\kappa}, \text{RP}_{\text{Cert}}, \mathbb{G}, p, g$, $g^{x_0}$, $g^{x_1}$, $g^y$, $g^{z_0}:=g^{x_by}$, $g^{z_1}:=g^{x_{1-b}y}$ (i.e. let $b$ denote the hidden bit $b_{\text{DDH}}$ from $\text{Exp}_{\mathcal{A}', \text{UPPIT}}^{\text{DDH}}(\kappa))$ as follows:
\begin{itemize}
  \item First run the adversary $\mathcal{A}$ and the whole preparation of $\text{Exp}_{\mathcal{A}, \text{UPPIT}}^{\text{PARTUNOBS}}(\kappa)$ except for choosing $b$ until before giving $\mathcal{A}$ access to the oracles:
  \begin{itemize}
    \item $\text{HRP, CRP, HUser, CUser},\mathcal{M}_{\text{UserCtx}} \sample \mathcal{A}(1^{\kappa})$
    \item $\pcassert \text{HRP} \neq \emptyset; \pcassert \text{HUser} \neq \emptyset; \text{HIdP} := \text{false}$
    \item $\pcassert \text{HUser } \dot{\cup} \text{ CUser} = \{uid \mid (uid, \cdot) \in \mathcal{M}_{\text{UserCtx}}\}$
    \item $\text{RP}_{\text{Cert}}, \mathbb{G}, g, sk_i, pk_i \sample \text{Setup}(1^{\kappa}) \text{ such that }$ \\
    $ \forall rid \in \text{HRP } \dot{\cup} \text{ CRP}\colon \exists cert_r \in \text{RP}_{\text{Cert}} \colon rid \in cert_r$
    \item $onetime = \text{true}; \pi_0 \sample S_{\#\text{HRP}}$
  \end{itemize}
  \item Then, sample an honest user and two honest RPs uniformly at random for which we will pretend that $puid^+=g^y$, $prid_0^+=g^{x_0}$, and $prid_1^+=g^{x_1}$:
  \begin{itemize}
    \item $uid^+ \sample \text{HUser}, rid^+_0,rid^+_1 \sample \text{HRP} \text{ with } rid^+_0\neq rid^+_1$
  \end{itemize}
  \item Let $\mathcal{O}\text{s}^{\text{rebuiltPARTUNOBS}}$ be the empty set. For each oracle $\mathcal{O}$ in $\mathcal{O}\text{s}^{\text{PARTUNOBS}}$ define $\mathcal{O}'$ just as $\mathcal{O}$ except for the following changes and include it in $\mathcal{O}\text{s}^{\text{rebuiltPARTUNOBS}}$ where we assume that $rid$ denotes the id of the RP after the permutation $\pi$ has been applied if the oracle uses a permutation:
  \begin{itemize}
    \item Whenever the oracle wants to compute $puid, ppid, ppaid$ or $ppsid$ w.r.t.\ $uid^+$ and w.r.t.\ $rid \notin \{rid^+_0,rid^+_1\}$%
    , then either is $rid \in \text{HRP}$ and $\mathcal{A}'$ finds $k_r, k_a$ and $\xi$ in $\text{HRP}_{\text{Data}}$ or $rid \in \text{CRP}$ and the zero-knowledge proofs provided to the honest user ensure that $\mathcal{A}$ knows $k_r, k_a$ and $\xi$ and therefore (because $\mathcal{A}'$ runs $\mathcal{A}$) also $\mathcal{A}'$ has this information. So in this case, do not compute $puid:= g^{k_u}, ppid=prid^{k_u}, ppaid=aid^{k_u}$ or $ppsid=sid^{k_u}$, but rather set $puid:=g^y, ppid:= puid^{k_r}, ppaid:=ppid^{k_a}, ppsid:=ppaid^{\xi}$.
    \item Whenever the oracle wants to compute $puid, ppid, ppaid$ or $ppsid$ w.r.t.\ $uid^+$ and w.r.t.\ $rid:=rid^+_i$ but does not include $rid^+_{1-i}$, then set $puid:=g^y, ppid:= g^{z_{i}}, ppaid:=ppid^{k_a}, ppsid:=ppaid^{\xi}$ where $k_a$ and $\xi$ can be found in $\text{HRP}_{\text{Data}}$ for $rid= rid^+_i$ together with $prid:= g^{x_i}$.
    \item Whenever the challenge oracle is called not w.r.t. $uid^+$ as well as $rid^+_0$ and $rid^+_1$, the behaviour is undefined
    \item Whenever the challenge oracle is called w.r.t. these three and wants to compute $puid, ppid, ppaid$ w.r.t.\ $uid^+$ and w.r.t.\ $rid^+_0$ and $rid^+_1$, then it is the challenge oracle, $k_a$ has been generated within this oracle and is known therefore.  Here, ignore which $rid$ has been the second and which $rid$ has been the third argument to this oracle. Then set $puid:=g^y, ppid_b:= g^{z_0} (=g^{x_by}), ppaid_b:=ppid_b^{k_a}$.
  \end{itemize}

  \item $b^* \sample \mathcal{A}{\mathcal{O}\text{s}^{\text{rebuiltPARTUNOBS}}}(1^{\kappa}, \text{RP}_{\text{Cert}}, \mathbb{G}, g, pk_i)$
  \item If $\mathcal{A}$ has chosen $uid^+, rid^+_0, rid^+_1$ as input to the challenge oracle, then output $b^*$; else sample and output $b^*\sample \{0,1\}$
\end{itemize}

So, the output of $\mathcal{A}'$ is independent of $b_{\text{DDH}}$ if $\mathcal{A}$ chooses the three ids $uid^+, rid^+_0, rid^+_1$ as input for the challenge oracle. We will denote this event with $E$. Then:
$$\Pr[\text{Exp}_{\mathcal{A}', \text{UPPIT}}^{\text{DDH}}(\kappa) \mid E] =\frac{1}{2}.$$ If $\neg E$, then the experiment simulated by $\mathcal{A}'$ is identical with the experiment $\text{Exp}_{\mathcal{A}, \text{UPPIT}}^{\text{PARTUNOBS}}(\kappa)$ for $\pi:= \pi_b$ with $\pi_1 \in S_{\#\text{HRP}}$ being the permutation which satisfies for all $rid \in \text{HRP}$ if $\pi_0(rid) \notin \{rid^+_0,rid^+_1\}$ then $\pi_1(rid)=\pi_0(rid)$, else if $\pi_0(rid)=rid^+_i$ then $\pi_1(rid)=rid^+_{1-i}$. Therefore, $$\Pr[\text{Exp}_{\mathcal{A}', \text{UPPIT}}^{\text{DDH}}(\kappa) \mid \neg E] =\Pr[\text{Exp}_{\mathcal{A}, \text{UPPIT}}^{\text{PARTUNOBS}}(\kappa)].$$

Now,
$\mathcal{A}$ does not know the choice of $(uid^+, rid^+_0, rid^+_1)$ and cannot learn it by construction of the oracles as they prevent learning $\pi_b$ with respect to the anonymity groups constituted by $\mathcal{M}_{\text{Joined}}$ and the assertion that $rid^+_0, rid^+_1$ are in the same anonymity group. Therefore $\Pr[\neg E]= \frac{1}{\#\text{HUser}\cdot \binom{\#\text{HRP}}{2}}$.
Hence,
\begin{align*}
  &\Pr[\text{Exp}_{\mathcal{A}', \text{UPPIT}}^{\text{DDH}}(\kappa)] \\
  =& \Pr[E] \cdot \Pr[\text{Exp}_{\mathcal{A}', \text{UPPIT}}^{\text{DDH}}(\kappa) \land E] \\
  &+ \Pr[\neg E] \cdot \Pr[\text{Exp}_{\mathcal{A}', \text{UPPIT}}^{\text{DDH}}(\kappa) \land \neg E] \\
  =& \Pr[E] \cdot \frac{1}{2} \\
  &+ \Pr[\neg E] \cdot \Pr[\text{Exp}_{\mathcal{A}, \text{UPPIT}}^{\text{PARTUNOBS}}(\kappa)] \\
\end{align*}
and therefore
\begin{align*}
  &\Pr[\text{Exp}_{\mathcal{A}, \text{UPPIT}}^{\text{PARTUNOBS}}(\kappa)] - \frac{1}{2} \\
  =& \frac{1}{\Pr[\neg E]}\left(\Pr[\text{Exp}_{\mathcal{A}', \text{UPPIT}}^{\text{DDH}}(\kappa)] - (\Pr[E]) \cdot \frac{1}{2}\right) - \frac{1}{2} \\
  =& \frac{1}{\Pr[\neg E]}\left(\Pr[\text{Exp}_{\mathcal{A}', \text{UPPIT}}^{\text{DDH}}(\kappa)] - (1-\Pr[\neg E])\right.\\
  &\qquad\left. \cdot \frac{1}{2} - \Pr[\neg E] \cdot\frac{1}{2}\right) \\
  =& \frac{1}{\Pr[\neg E]}\left(\Pr[\text{Exp}_{\mathcal{A}', \text{UPPIT}}^{\text{DDH}}(\kappa)] - \frac{1}{2}\right) \\
  =& \#\text{HUser}\cdot \binom{\#\text{HRP}}{2}\left(\Pr[\text{Exp}_{\mathcal{A}', \text{UPPIT}}^{\text{DDH}}(\kappa)] - \frac{1}{2}\right) \\
\end{align*}
Since $\mathcal{A}$ is probabilistic, there is a polynomial $p_{\text{User}}$ bounding the number of honest Users and a polynomial $p_{\text{RP}}$ bounding the number of honest RPs, i.e.\ $\#\text{HUser}<p_{\text{User}}(\kappa)$ and $\#\text{HRP}<p_{\text{RP}}(\kappa)$. This concludes the lemma.

\end{proof}

\begin{lemma} \label{lem:unobs2}
$\forall$ probabilistic polynomial-time adversaries $\mathcal{A} \colon  \exists$ probabilistic polynomial-time adversary $\mathcal{A}'\colon$
$$\left\lvert \Pr[\text{Exp}_{\mathcal{A}, \text{UPPIT}}^{\text{DDH}}(\kappa)] - \frac{1}{2} \right\rvert = 2\left\lvert \Pr[\text{Exp}_{\mathcal{A}', \text{2}}^{\text{DDH}}(\kappa)] -\frac{1}{2} \right\rvert.$$
\end{lemma}
\begin{proof}
We denote by $b_{\text{2}}, b^*_{\text{2}}$ the bits in $\text{Exp}_{\mathcal{A}', \text{2}}^{\text{DDH}}(\kappa)$ and by $b_{\text{UPPIT}}$, $b^*_{\text{UPPIT}}$ the bits in $\text{Exp}_{\mathcal{A}, \text{UPPIT}}^{\text{DDH}}(\kappa)$.
Construct $\mathcal{A}'$ on input $1^{\kappa}, \mathbb{G}, p, g$, $g^x$, $g^v$, $g^y, g^{z_{b_{\text{2}}}}, g^{w_{b_{\text{2}}}}$ as follows:
\begin{itemize}
  \item $b' \sample \{0,1\}$
  \item If $b'=0$ then compute $$b^*_{\text{UPPIT}} \sample \mathcal{A}(1^{\kappa}, \mathbb{G}, p, g, g^x, g^{v}, g^y, g^{z_{b_{\text{2}}}}, g^{w_{b_{\text{2}}}})$$ else compute $$b^*_{\text{UPPIT}} \sample \mathcal{A}(1^{\kappa}, \mathbb{G}, p, g, g^x, g^v, g^y, g^{w_{b_{\text{2}}}}, g^{z_{b_{\text{2}}}}).$$
  \item Output $b^*_2:=(b' \neq b^*_{\text{UPPIT}})$.
\end{itemize}

Now, assume $b_2=0$. In this case, $b_{\text{UPPIT}}$ from the simulated experiment $\text{Exp}_{\mathcal{A}, \text{UPPIT}}^{\text{DDH}}(\kappa)$ equals $b'$. If $b'=0$, this means that the unpermutated tuple 
$$1^{\kappa}, \mathbb{G}, p, g, g^x, g^v, g^y, g^{xy}, g^{vy}$$
is given to $\mathcal{A}$ and vice versa. 
So, $\mathcal{A}$ wins the simulated $\text{Exp}_{\mathcal{A}, \text{UPPIT}}^{\text{DDH}}(\kappa)$ if it outputs $b_{\text{UPPIT}}^*=b_{\text{UPPIT}}=b'$. In this case,
$$b_2^*=(b' \neq b_{\text{UPPIT}}^*) = (0 \neq 0) = 0.$$
But in this case, $\mathcal{A}'$ guesses $b_2^*$ correctly and wins $\text{Exp}_{\mathcal{A}', \text{2}}^{\text{DDH}}(\kappa)$ too.
Therefore,
\begin{align*}
  \Pr[\text{Exp}_{\mathcal{A}', \text{2}}^{\text{DDH}}(\kappa) \mid b_{\text{2}}=0] = \Pr[\text{Exp}_{\mathcal{A}, \text{UPPIT}}^{\text{DDH}}(\kappa)].
\end{align*}
Furthermore,
$$\Pr[\text{Exp}_{\mathcal{A}', \text{2}}^{\text{DDH}}(\kappa) \mid b_{\text{2}}=1] = \frac{1}{2}$$ as the challenge for $\mathcal{A}$ becomes independent of $b_{\text{UPPIT}}$ in this case.

Hence,
\begin{align*}
\Pr &[\text{Exp}_{\mathcal{A}', \text{2}}^{\text{DDH}}(\kappa)] \\
=& \Pr[\text{Exp}_{\mathcal{A}', \text{2}}^{\text{DDH}}(\kappa) \land b_{\text{2}}=0] \\
&+ \Pr[\text{Exp}_{\mathcal{A}', \text{2}}^{\text{DDH}}(\kappa) \land b_{\text{2}}=1] \\
=& \Pr[b_{\text{2}}=0] \cdot \Pr[\text{Exp}_{\mathcal{A}', \text{2}}^{\text{DDH}}(\kappa) \mid b_{\text{2}}=0] \\
&+ \Pr[b_{\text{2}}=1] \cdot \Pr[\text{Exp}_{\mathcal{A}', \text{2}}^{\text{DDH}}(\kappa) \mid b_{\text{2}}=1] \\
=& \frac{1}{2} \Pr[\text{Exp}_{\mathcal{A}, \text{\text{UPPIT}}}^{\text{DDH}}(\kappa)] + \frac{1}{4}
\end{align*}
This shows the statement of the lemma.

\end{proof}

\begin{lemma} \label{lem:unobs3}
$\forall$ probabilistic polynomial-time adversaries $\mathcal{A} \colon  \exists$ probabilistic polynomial-time adversary $\mathcal{A}'\colon$
$$ \left\lvert \Pr[\text{Exp}_{\mathcal{A}, \text{2}}^{\text{DDH}}(\kappa)] - \frac{1}{2} \right\rvert =2\left\lvert \Pr[\text{Exp}_{\mathcal{A}', \text{orig}}^{\text{DDH}}(\kappa)] -\frac{1}{2} \right\rvert.$$
\end{lemma}

\begin{proof}
The lemma holds by an hybrid argument.
We denote by $b_{\text{orig}}, b^*_{\text{orig}}$ the bits in $\text{Exp}_{\mathcal{A}', \text{orig}}^{\text{DDH}}(\kappa)$ and by $b_{\text{2}}$, $b^*_{\text{2}}$ the bits in $\text{Exp}_{\mathcal{A}, \text{2}}^{\text{DDH}}(\kappa)$.
Construct $\mathcal{A}'$ on input $1^{\kappa}, \mathbb{G}, p, g$, $g^x$, $g^y$, $g^{z_{b_{\text{orig}}}}$ as follows:
\begin{itemize}
  \item $b' \sample \{0,1\}, v, w \sample \mathbb{Z}_p^*$.
  \item If $ \neg b'$ then compute $$b^*_{\text{2}} \sample \mathcal{A}(1^{\kappa}, \mathbb{G}, p, g, g^v, g^{x}, g^y, g^{vy}, g^{z_{b_{\text{orig}}}})$$ else compute $$b^*_{\text{2}} \sample \mathcal{A}(1^{\kappa}, \mathbb{G}, p, g, g^x, g^v, g^y, g^{z_{b_{\text{orig}}}}, g^{w}).$$
  \item Output $b^*_{\text{orig}}:=b^*_{\text{2}}$.
\end{itemize}
Now,
\begin{align*}
  &\Pr[\text{Exp}_{\mathcal{A}', \text{orig}}^{\text{DDH}}(\kappa) \mid b_{\text{orig}}=0] \\
  =&\Pr[b_2^*=0\mid b_{\text{orig}}=0] \\
  =& \Pr[b'=0] \cdot \Pr[b_2^*=0\mid b_{\text{orig}}=0 \land b'=0] \\
  &+  \Pr[b'=1] \cdot \Pr[b_2^*=0\mid b_{\text{orig}}=0 \land b'=1].
\end{align*} with $$ \Pr[b_2^*=0\mid b_{\text{orig}}=0 \land b'=0] = \Pr[\text{Exp}_{\mathcal{A}, \text{2}}^{\text{DDH}}(\kappa) \mid b_{\text{2}}=0].$$
Similarly,
\begin{align*}
  &\Pr[\text{Exp}_{\mathcal{A}', \text{orig}}^{\text{DDH}}(\kappa) \mid b_{\text{orig}}=1] \\
  =&\Pr[b_2^*=1\mid b_{\text{orig}}=1] \\
  =& \Pr[b'=0] \cdot \Pr[b_2^*=1\mid b_{\text{orig}}=1 \land b'=0] \\
  &+  \Pr[b'=1] \cdot \Pr[b_2^* =1\mid b_{\text{orig}}=1 \land b'=1].
\end{align*} with $$ \Pr[b_2^*=1\mid b_{\text{orig}}=1 \land b'=1] = \Pr[\text{Exp}_{\mathcal{A}, \text{2}}^{\text{DDH}}(\kappa) \mid b_{\text{2}}=1].$$
Furthermore,
\begin{align*}
\Pr[b_2^* =1\mid &b_{\text{orig}}=0 \land b'=1] \\
&= \Pr[b_2^*=1\mid b_{\text{orig}}=1 \land b'=0]
\end{align*}
meaning that
\begin{align*}
1 =\Pr[b_2^* =0\mid &b_{\text{orig}}=0 \land b'=1] \\
&+ \Pr[b_2^*=1\mid b_{\text{orig}}=1 \land b'=0].
\end{align*}
Hence,
\begin{align*}
\Pr &[\text{Exp}_{\mathcal{A}', \text{orig}}^{\text{DDH}}(\kappa)] \\
=& \Pr[\text{Exp}_{\mathcal{A}', \text{orig}}^{\text{DDH}}(\kappa) \land b_{\text{orig}}=0] \\
&+ \Pr[\text{Exp}_{\mathcal{A}', \text{orig}}^{\text{DDH}}(\kappa) \land b_{\text{orig}}=1] \\
=& \Pr[b_{\text{orig}}=0] \cdot \Pr[\text{Exp}_{\mathcal{A}', \text{orig}}^{\text{DDH}}(\kappa) \mid b_{\text{orig}}=0] \\
&+ \Pr[b_{\text{orig}}=1] \cdot \Pr[\text{Exp}_{\mathcal{A}', \text{orig}}^{\text{DDH}}(\kappa) \mid b_{\text{orig}}=1] \\
=& \Pr[b_{\text{orig}}=0] \cdot \Pr[b'=0] \\
& \hspace{2cm} \cdot \Pr[b_2^*=0\mid b_{\text{orig}}=0 \land b'=0] \\
&+ \Pr[b_{\text{orig}}=0] \cdot \Pr[b'=1] \\
& \hspace{2cm} \cdot \Pr[b_2^*=0\mid b_{\text{orig}}=0 \land b'=1] \\
&+ \Pr[b_{\text{orig}}=1] \cdot \Pr[b'=0] \\
& \hspace{2cm} \cdot \Pr[b_2^*=1\mid b_{\text{orig}}=1 \land b'=0] \\
&+ \Pr[b_{\text{orig}}=1] \cdot \Pr[b'=1] \\
& \hspace{2cm} \cdot \Pr[b_2^* =1\mid b_{\text{orig}}=1 \land b'=1] \\
=& \frac{1}{4} \cdot \Pr[\text{Exp}_{\mathcal{A}, \text{2}}^{\text{DDH}}(\kappa) \mid b_{\text{2}}=0] \\
&+ \frac{1}{4} \\
&+ \frac{1}{4} \cdot \Pr[\text{Exp}_{\mathcal{A}, \text{2}}^{\text{DDH}}(\kappa) \mid b_{\text{2}}=1] \\
=& \frac{1}{2} \cdot \Pr[b_{\text{2}}=0] \cdot \Pr[\text{Exp}_{\mathcal{A}, \text{2}}^{\text{DDH}}(\kappa) \mid b_{\text{2}}=0] \\
&+ \frac{1}{2} \cdot \Pr[b_{\text{2}}=1] \cdot \Pr[\text{Exp}_{\mathcal{A}, \text{2}}^{\text{DDH}}(\kappa) \mid b_{\text{2}}=1] + \frac{1}{4} \\
=& \frac{1}{2} \cdot \Pr[\text{Exp}_{\mathcal{A}, \text{2}}^{\text{DDH}}(\kappa) \land b_{\text{2}}=0] \\
&+ \frac{1}{2} \cdot \Pr[\text{Exp}_{\mathcal{A}, \text{2}}^{\text{DDH}}(\kappa) \land b_{\text{2}}=1] + \frac{1}{4} \\
=& \frac{1}{2} \cdot \Pr[\text{Exp}_{\mathcal{A}, \text{2}}^{\text{DDH}}(\kappa)] + \frac{1}{4}.
\end{align*}
This shows the statement of the lemma.

\end{proof}

\begin{theorem}
If the decisional Diffie-Hellman assumption holds then $\exists \text{ negligible }$ $\text{function } negl \colon$ $\forall$ probabilistic polynomial-time adversaries $\mathcal{A} \colon$  $$\left\lvert\Pr[\text{Exp}_{\mathcal{A}, \text{UPPIT}}^{\text{PARTUNOBS}}(\kappa)] - \frac{1}{2}\right\rvert < negl(\kappa).$$
\end{theorem}
\begin{proof}
Follows directly from \cref{lem:unobs1}, \cref{lem:unobs2} and \cref{lem:unobs3}.
\end{proof}

\subsection{Threshold Soundness}
\begin{theorem}
$\exists \text{ negligible }$ $\text{function } negl \colon$ $\forall$ probabilistic polyn.-time adversaries $\mathcal{A} \colon$  $$\Pr[\text{Exp}_{\mathcal{A}, \text{UPPIT}}^{\text{THRSOUND}}(\kappa)]  < negl(\kappa).$$
\end{theorem}
\begin{proof}
As the user's channel with the IdP is authenticated, the IdP learns the user's identity $uid$ upon contact and having stored the user pseudonym $puid$ in the joining protocol, can retrieve $puid$.
For each new account that is to be registered the IdP checks whether the user matches the received context information $ctx$. Additionally receiving $\tau, ppid,$ and $ppaid$ from the user, the IdP checks if the counter $\text{ctr}(ppid)$ for the received $ppid$ for this $puid$ is smaller than the received threshold $\tau$ and if there is already an account with the pseudonym $ppaid$ of this user in $\text{RUpd}_{\text{IdP}}$.
If the user computes $$ppid:=prid^{k_u}, ppaid:=aid_1^{k_{a,2} \cdot k_u}$$ in $\text{RReq}_{\text{User}}$ correctly and sends these to the IdP during registering at the same honest RP, $ppid$ is identical and $ppaid$ is unique with overwhelming probability as $aid_1=prid^{k_{a,1}}$ is unique with overwhelming probability. So for correct computation and forwarding to the IdP, the user cannot cheat more accounts.

If the user changes $\tau$ or $ctx$, the RP will realize. Either the verification of the signature of $$[\tau, ctx,\overline{puid},\overline{ppid}, \overline{ppaid}]_{i}$$ will fail or the tests $\tau = \tau_r$ and $ctx=ctx_r$ in $\text{RUpd}_{\text{RP}}$.

If the user chooses $ppid\neq prid^{k_u}$, where $prid=g^{k_r}$ is chosen by the RP and $k_u$ is the key the user committed to during joining such that $puid=g^{k_u}$, the RP will realize because either again the verification of the signature will fail or the test $$\overline{ppid}=\overline{puid}^{k_r}$$ in $\text{RUpd}_{\text{RP}}$. Here, the equality test fails if verification of the signature does not because $$\overline{ppid}:=ppid^{\vartheta}, \overline{puid}:=puid^{\vartheta} $$ by the IdP in $\text{RRes}_{\text{IdP}}$ and hence
\begin{align*}
    \overline{ppid}=ppid^{\vartheta} \neq prid^{k_u \cdot \vartheta} &=g^{k_r\cdot k_u \vartheta} \\
    &=puid^{k_r \cdot \vartheta} \\
    &=\overline{puid}^{k_r}.
\end{align*}

If the user computes $ppid$ correctly, but chooses $ppaid \neq aid_1^{k_{a,2} \cdot k_u}$,
the RP will realize because either again the verification of the signature will fail or the test $$\overline{ppaid}=\overline{ppid}^{k_a}$$ in $\text{RUpd}_{\text{RP}}$.
Here, $aid_1=prid^{k_{a,1}}$ is chosen by the RP, $k_u$ is the key the user committed to during joining such that $puid=g^{k_u}$, and $k_{a,2}$ is chosen by the user in $\text{RReq}_{\text{User}}$. In $\text{RUpd}_{\text{RP}}$, having also received $k_{a,2}$ from the user, the RP checks if $k_{a,2}$ is zero and hence if $$aid := aid_1^{k_{a,2}}$$ and $ppaid= aid^{k_u}$ are unique with overwhelming probability and computes $k_a:=k_{a,1}\cdot k_{a,2}$. 
The equality test fails if verification of the signature does not because $$\overline{ppaid}:=ppaid^{\vartheta},\overline{ppid}:=ppid^{\vartheta}$$ by the IdP in $\text{RRes}_{\text{IdP}}$ and hence
\begin{align*}
  \overline{ppaid}=ppaid^{\vartheta} 
  \neq aid_1^{k_{a,2} \cdot k_u \cdot \vartheta} 
  &=prid^{k_{a,1}\cdot k_{a,2}\cdot k_u \cdot \vartheta} \\
  &=prid^{k_a\cdot k_u \cdot \vartheta} \\
  &=ppid^{k_a \cdot \vartheta}\\
  &=\overline{ppid}^{k_a}.  
\end{align*}

That deletion works properly is ensured by the same kind of calculations replacing $aid_1^{k_{a,2}}$ with $aid$ everywhere and additionally by the construction of a shared secret $k_{ri}$ between the RP and the IdP which is used by the RP to sign the message that the account has been deleted and the counter can be decreased. Here, the shared secret is computed in a Diffie-Hellman way where the IdP sends $$\widetilde{puid} := puid^{\theta} $$ to the RP through the user. The RP computes $\widetilde{puid}^{k_r}$ which equals $ppid^{\theta}$. The latter can be computed by the IdP. The shared secret is $k_{ri}:= \text{H}({puid}^{k_r \cdot \theta})$.
\end{proof}

\subsection{Session Binding}
\begin{theorem}
$\exists \text{ negligible }$ $\text{function } negl \colon$ $\forall$ probabilistic polyn.-time adversaries $\mathcal{A} \colon$  $$\Pr[\text{Exp}_{\mathcal{A}, \text{UPPIT}}^{\text{SESSIONBIND}}(\kappa)]  < negl(\kappa).$$
\end{theorem}

\begin{proof}
Similarly, session binding, meaning that each successful authentication via Single Sign-On requires a user to be registered and perform a new honest iteration of the protocol, is provided due to the signature verification and the test of equalities during Single Sign-On in $\text{SVf}_{\text{RP}}$. Here additionally, the equality $$\overline{ppsid}=\overline{ppaid}^{\xi}$$ is tested.
If the user computes $ppid$ and $ppaid$ correctly, but $ppsid \neq sid^{k_u}$, where $sid=aid^{\xi}$ is chosen by the RP and $k_u$ is the key the user committed to during joining such that $puid=g^{k_u}$, and the verification of the signature does not fail, then the equality check must fail because $$\overline{ppsid}:=ppsid^{\vartheta},\overline{ppaid}:=ppaid^{\vartheta}$$  by the IdP in $\text{SRes}_{\text{IdP}}$ and hence
\begin{align*}
    \overline{ppsid}=ppsid^{\vartheta} 
    \neq sid^{k_u \vartheta} 
    &=aid^{\xi k_u \vartheta} \\
    &=ppaid^{\xi \vartheta}\\
    &=\overline{ppaid}^{\xi}.
\end{align*}
\end{proof}
\begin{figure*}  
	\resizebox{0.95725\textwidth}{!}{%
		\begin{minipage}[c]{\textwidth}
			\begin{pchstack}[center, boxed, space=1.5em] %
				\pcsetargs{bodylinesep=1ex,width=0.25\textwidth,nodraft,codesize=\cdsize}%
			\begin{pcvstack}[space=0.5em]

				\procedure {\hdsize{\Circled{0} : \wline{$\text{JInit}_{\text{RP}}(\tau_r, ctx_r)$}}}{%
					k_r \sample \mathbb{Z}_p^*; prid:= g^{k_r} \in \mathbb{G}; \pcreturn (k_r, prid, zk(prid), \tau_r, ctx_r)}
				
				\procedure {\hdsize{\Circled{0} : \wline{$\text{JInit}_{\text{User}}()$}}}{%
					k_u \sample \mathbb{Z}_p^*; puid:= g^{k_u} \in \mathbb{G}; \pcreturn (k_u, puid)}
				
				\procedure {\hdsize{\Circled{0} : \wline{$\text{JUpd}_{\text{IdPfRP}}(rid, prid, zk(prid), \mathcal{M}_{\text{RP}})$}}}{%
                    \pcassert \text{Vf}(prid, zk(prid));
					\pcassert (rid, \cdot) \not \in \mathcal{M}_{\text{RP}} \\ 
					\pcassert (\cdot, prid) \not \in \mathcal{M}_{\text{RP}} \\
                    \mathcal{M}'_{\text{RP}}:=\mathcal{M}_{\text{RP}} \cup \{(rid, prid)\}; \pcreturn \mathcal{M}'_{\text{RP}}}
				
				\procedure {\hdsize{\Circled{0} : \wline{$\text{JRes}_{\text{IdP}}(rid, prid, zk(prid),\tau_r, ctx_r)$}}}{%
					\pcreturn \sigma_i(rid,prid, zk(prid),\tau_r, ctx_r)}
				
				\procedure {\hdsize{\Circled{0} : \wline{$\text{JUpd}_{\text{RP}} (prid,\tau_r, ctx_r,\\
							\text{\hspace{2.85cm}}\sigma_i(rid,prid, zk(prid),\tau_r, ctx_r),{cert}_{r})$}}}{%
					\text{read } rid \text{ from } cert_r\\
                    \pcassert \text{Vf}(pk_i, (rid,prid,zk(prid), \tau_r, ctx_r),\\
                    \hspace{2cm}\sigma_i(rid,prid, zk(prid),\tau_r, ctx_r))\\ 
					{cert}_r':=({cert}_r, prid, zk(prid), \tau_r, ctx_r, \\
                    \hspace{2cm}\sigma_i(rid, prid, zk(prid),\tau_r, ctx_r)) \\ 
                    \pcreturn {cert}_r'}
				
				\procedure {\hdsize{\Circled{0} : \wline{$\text{JUpd}_{\text{IdPfUser}}(uid, puid, \mathcal{M}_{\text{User}}, \mathcal{M}_{\text{UserPP}})$}}}{%
					\pcassert (uid, \cdot) \not \in \mathcal{M}_{\text{User}}; 
					\pcassert (\cdot, puid) \not \in \mathcal{M}_{\text{User}}; 
                    \pcassert puid \neq 1 \\
                    \pcassert (puid, \cdot) \not \in \mathcal{M}_{\text{UserPP}} \\
					\mathcal{M}'_{\text{User}}:=\mathcal{M}_{\text{User}} \cup \{(uid, puid)\}; 
                \mathcal{M}'_{\text{UserPP}}(puid):= \emptyset \\
                \mathcal{M}'_{\text{UserPP}}:=\mathcal{M}_{\text{UserPP}} \cup (puid, \mathcal{M}'_{\text{UserPP}}(puid)) \\
                \pcreturn (\mathcal{M}'_{\text{User}}, \mathcal{M}'_{\text{UserPP}})}
				
				\procedure {\hdsize{\Circled{0} $\rightarrow$ \Circled{R1} : \wline{$\text{RInit}_{\text{User}}()$}}}{%
					\pcreturn}
				\procedure {\hdsize{\Circled{R1} $\rightarrow$ \Circled{R2} : \wline{$\text{RtmpUpd\&Req}_{\text{RP}}(prid, \mathcal{M}_{\text{tmpAcc}})$}}}{%
					k_{a,1} \sample \mathbb{Z}_p^*; aid_{1}:= prid^{k_{a,1}} \in \mathbb{G} \\
                    \mathcal{M}'_{\text{tmpAcc}}:=\mathcal{M}_{\text{tmpAcc}} \cup (aid_{1}, k_{a,1}) \\
					\pcreturn (\mathcal{M}'_{\text{tmpAcc}}, aid_{1}, zk(aid_{1}))}
				
				\procedure {\hdsize{\Circled{R3} : \wline{$\text{RReq}_{\text{User}}(\tau, ctx, k_u, prid, aid_1, zk(aid_1))$}}}{%
                    \text{Vf}(aid_{1}, zk(aid_{1})); k_{a,2} \sample \mathbb{Z}_p^*; ppid:= prid^{k_u} \in \mathbb{G}
                     \\
					ppaid:= aid_1^{ k_{a,2}\cdot k_u} \in \mathbb{G}; \pcreturn (k_{a,2},(\tau, ctx, ppid, ppaid))}
				
				\procedure {\hdsize{\Circled{R4} $\rightarrow$ \Circled{R5} : \wline{$\text{RUpd}_{\text{IdP}}(\tau, ctx, uid, ppid, ppaid, \\ \text{\hspace{5cm}}\mathcal{M}_{\text{UserCtx}}, \mathcal{M}_{\text{User}}, \mathcal{M}_{\text{UserPP}} )$}}}{%
					\pcassert (uid, \cdot) \in \mathcal{M}_{\text{UserCtx}} \text{ (denoted $(uid, ctx_i)$)}; \pcassert ctx \subseteq ctx_i \\
					\pcassert (uid, \cdot) \in \mathcal{M}_{\text{User}} \text{ (denoted $(uid, puid)$)} \\
					\pcassert (puid, \cdot) \in \mathcal{M}_{\text{UserPP}} \text{ (denoted $(puid, \mathcal{M}_{\text{UserPP}}(puid))$)} \\
					\pcif (ppid, \cdot, \cdot, \cdot, \cdot) \not \in \mathcal{M}_{\text{UserPP}}(puid) \pcthen\\		
                    \hspace{0.25cm} \pcassert 1 \leq \tau \\
					\hspace{0.25cm} \text{ctr}'(ppid):=1; \tau'(ppid):=\tau \\
					\hspace{0.25cm} \mathcal{M}'_{\text{UserAcc}}(ppid) := \{(ppaid, \perp, \perp, \perp)\}; \mathcal{M}'_{\text{UserCon}}(ppid):= \emptyset \\
					\hspace{0.25cm} \mathcal{M}'_{\text{UserPP}}(puid):= \mathcal{M}_{\text{UserPP}}(puid) \cup \{(ppid, \text{ctr}'(ppid), \\
					\hspace{3.25cm}\tau'(ppid), \mathcal{M}'_{\text{UserAcc}}(ppid),  \mathcal{M}'_{\text{UserCon}}(ppid))\}
					}
			\end{pcvstack}
			\begin{pcvstack}[space=0.5em]	
                \procedure{}{    
                    \\
                    \pcelse \text{ (denoted $(ppid, \text{ctr}(ppid), \tau(ppid),$} \\
					\hspace{4.25cm}\mathcal{M}_{\text{UserAcc}}(ppid), \mathcal{M}_{\text{UserCon}}(ppid))\text{)}\\			
					\hspace{0.25cm} \pcassert ppaid \not \in \mathcal{M}_{\text{UserAcc}}(ppid) \\
					\hspace{0.25cm} \pcassert \sum_{ppid' \in \mathcal{M}_{\text{UserCon}}(ppid) \cup \{ppid\}} \text{ctr}(ppid') < \tau	\\
                    \hspace{0.25cm} \text{ctr}'(ppid) := \text{ctr}(ppid) + 1; \tau'(ppid):=\tau \\
					\hspace{0.25cm} \mathcal{M}'_{\text{UserAcc}}(ppid) := \mathcal{M}_{\text{UserAcc}}(ppid) \cup \{(ppaid, \perp, \perp, \perp)\}	\\
                    \hspace{0.25cm} \mathcal{M}'_{\text{UserPP}}(puid) := \mathcal{M}_{\text{UserPP}}(puid) \setminus \{(ppid, \text{ctr}(ppid), \tau(ppid), \\
					\hspace{4.25cm} \mathcal{M}_{\text{UserAcc}}(ppid), \mathcal{M}_{\text{UserCon}}(ppid))\} \\
					\hspace{2.75cm} \cup \{(ppid, \text{ctr}'(ppid), \tau'(ppid), \\
					\hspace{4.25cm} \mathcal{M}'_{\text{UserAcc}}(ppid), \mathcal{M}_{\text{UserCon}}(ppid))\} \\
					\mathcal{M}'_{\text{UserPP}}:=\mathcal{M}_{\text{UserPP}} \setminus \{(puid, \mathcal{M}_{\text{UserPP}}(puid))\} \\
					\hspace{2.75cm} \cup \{(puid, \mathcal{M}'_{\text{UserPP}}(puid))\} \\					
					\pcreturn \mathcal{M}'_{\text{UserPP}}
                }
				\procedure {\hdsize{\Circled{R4} $\rightarrow$ \Circled{R5} : \wline{$\text{RRes}_{\text{IdP}}(\tau, ctx, uid, ppid, ppaid, \mathcal{M}_{\text{User}})$}}}{%
					\pcassert (uid, \cdot) \in \mathcal{M}_{\text{User}} \text{ (denoted $(uid, puid)$)}; \vartheta  \sample \mathbb{Z}_p^*\\	
					\overline{puid}:=puid^{\vartheta} \in \mathbb{G}; \overline{ppid}:= ppid^{\vartheta} \in \mathbb{G}; \overline{ppaid}:= ppaid^{\vartheta} \in \mathbb{G}\\
					\pcreturn [\tau, ctx, \overline{puid},\overline{ppid}, \overline{ppaid}]_{i}}			
					
				\procedure {\hdsize{\Circled{R5} $\rightarrow$ \Circled{R6} : \wline{$\text{RRes}_{\text{User}}(aid_1, k_{a,2}, [\tau, ctx, \overline{puid},\overline{ppid}, \overline{ppaid}]_{i})$}}}{%
					\pcreturn (aid_1, k_{a,2}, [\tau, ctx, \overline{puid},\overline{ppid}, \overline{ppaid}]_{i})}
					
				\procedure {\hdsize{\Circled{R6} $\rightarrow$ \Circled{R7} : \wline{$\text{RUpd}_{\text{RP}} (\tau_r, ctx_r, k_r, aid_1, k_{a,2}, \\
							\text{\hspace{2.5cm}}[\tau, ctx, \overline{puid}, \overline{ppid}, \overline{ppaid}]_{i}, \mathcal{M}'_{\text{tmpAcc}}, \mathcal{M}_{\text{Acc}})$}}}{%
					\pcassert \text{Vf}(pk_i, [\tau, ctx,\overline{puid},\overline{ppid}, \overline{ppaid}]_{i}) \\
                    \pcassert \tau =\tau_r \land ctx=ctx_r; \pcassert \overline{ppid}= \overline{puid}^{k_r}\\
					  \pcassert (aid_1, \cdot) \in \mathcal{M}'_{\text{tmpAcc}} \text{ (denoted $(aid_1, k_{a,1})$)}\\
					\pcassert k_{a,2}\in \mathbb{Z}_{p}^*;
                    aid := aid_1^{k_{a,2}} ;
                    k_a := k_{a,1} \cdot k_{a,2} \\
					\pcassert \overline{ppaid}= \overline{ppid}^{k_a}; \mathcal{M}'_{\text{tmpAcc}}:=\mathcal{M}_{\text{tmpAcc}} \setminus \{(aid_1, k_{a,1})\}\\
					\mathcal{M}'_{\text{Acc}}:=\mathcal{M}_{\text{Acc}} \cup \{(aid, k_a, \perp)\}; \pcreturn \mathcal{M}_{\text{tmpAcc}}, \mathcal{M}'_{\text{Acc}}}

				\procedure {\hdsize{\Circled{S0} $\rightarrow$ \Circled{S1} : \wline{$\text{SInit}_{\text{User}}(aid)$}}}{%
					\pcreturn aid}
					
				\procedure {\hdsize{\Circled{S1} $\rightarrow$ \Circled{S2} : \wline{$\text{SUpd}_{\text{RP}}(aid, \mathcal{M}_{\text{Acc}})$}}}{%
					\pcassert (aid, \cdot, \cdot) \in \mathcal{M}_{\text{Acc}}; \xi \sample \mathbb{Z}_p^*\\
					\mathcal{M}'_{\text{Acc}}:=\mathcal{M}_{\text{Acc}} \setminus \{(aid, \cdot, \cdot)\} \cup \{(aid, k_a, \xi)\}; \pcreturn \mathcal{M}'_{\text{Acc}}}		
					
				\procedure {\hdsize{\Circled{S1} $\rightarrow$ \Circled{S2} : \wline{$\text{SReq}_{\text{RP}}(aid, \mathcal{M}_{\text{Acc}})$}}}{%
					\pcassert (aid, \cdot, \cdot) \in \mathcal{M}_{\text{Acc}} \text{ (denoted $(aid, \cdot, \xi)$)}; sid:= aid^\xi \in \mathbb{G};\\
					\pcreturn (sid, zk(sid))}
					
				\procedure {\hdsize{\Circled{S2} $\rightarrow$ \Circled{S3} : \wline{$\text{SReq}_{\text{User}}(k_u, prid, aid, sid, zk(sid)$}}}{%
                    \text{Vf}(sid, zk(sid));
					ppid:= prid^{k_u} \in \mathbb{G}; ppaid:= aid^{k_u} \in \mathbb{G}\\ 
                    ppsid:= sid^{k_u} \in \mathbb{G}; \pcreturn (ppid, ppaid, ppsid)}

			\end{pcvstack}
		\end{pchstack}
	\end{minipage}%
}
\caption{\centering Detailed protocol construction of UPPIT, covering initialization, state updates, joining, registration, and SSO-based authentication.  \Circled{X} $\rightarrow$ \Circled{Y} denotes the execution of the corresponding algorithm between sending message \Circled{X} and sending message \Circled{Y}.}
\label{fig:detailedprotocol}
\end{figure*}
\begin{figure*}  
\resizebox{0.95725\textwidth}{!}{%
	\begin{minipage}[c]{\textwidth}
		\begin{pchstack}[center, boxed, space=1.5em] %
			\pcsetargs{bodylinesep=1ex,width=0.25\textwidth,nodraft,codesize=\cdsize}%
		\begin{pcvstack}[space=0.5em]		
            \procedure {\hdsize{\Circled{S3} $\rightarrow$ \Circled{S4} : \wline{$\text{SRes}_{\text{IdP}}(uid, ppid, ppaid, ppsid, \mathcal{M}_{\text{User}}, \mathcal{M}_{\text{UserPP}})$}}}{%
					\pcassert (uid, \cdot) \in \mathcal{M}_{\text{User}} \text{ (denoted $(uid, puid)$)}\\
					\pcassert (puid, \cdot) \in \mathcal{M}_{\text{UserPP}} \text{ (denoted $(puid, \mathcal{M}_{\text{UserPP}}(puid))$)}\\
					\pcassert (ppid, \cdot, \cdot, \cdot, \cdot) \in \mathcal{M}_{\text{UserPP}}(puid) \\
					\hspace{0.25cm}\text{ (denoted $(ppid, \text{ctr}(ppid), \tau(ppid), \mathcal{M}_{\text{UserAcc}}(ppid),$} \\
                    \hspace{6cm}\text{$\mathcal{M}_{\text{UserCon}}(ppid))$)}\\		
					\pcassert (ppaid, \cdot, \cdot, \cdot) \in \mathcal{M}_{\text{UserAcc}}(ppid); \vartheta  \sample \mathbb{Z}_p^*\\	
					\overline{puid}:=puid^{\vartheta} \in \mathbb{G}; \overline{ppid}:= ppid^{\vartheta} \in \mathbb{G}; \overline{ppaid}:= ppaid^{\vartheta} \in \mathbb{G}\\
					\overline{ppsid}:= ppsid^{\vartheta} \in \mathbb{G}; \pcreturn [\overline{puid},\overline{ppid}, \overline{ppaid}, \overline{ppsid}]_{i}}
					
				\procedure {\hdsize{\Circled{S4} $\rightarrow$ \Circled{S5} : \wline{$\text{SRes}_{\text{User}}(aid, [\overline{puid},\overline{ppid}, \overline{ppaid}, \overline{ppsid}]_{i})$}}}{%
					\pcreturn (aid, [\overline{puid},\overline{ppid}, \overline{ppaid}, \overline{ppsid}]_{i})}
        
            \procedure {\hdsize{\Circled{S5} $\rightarrow$ \Circled{S6} : \wline{$\text{SVf}_{\text{RP}} (k_r, aid, [\overline{puid},\overline{ppid}, \overline{ppaid}, \overline{ppsid}]_{i}, \mathcal{M}_{\text{Acc}})$}}}{%
					v:=\text{Vf}(pk_i, [\overline{puid},\overline{ppid}, \overline{ppaid}, \overline{ppsid}]_{i}) \land \overline{ppid}= \overline{puid}^{k_r}\\
					\hspace{0.75cm} \land (aid, \cdot, \cdot) \in \mathcal{M}_{\text{Acc}} \text{ (denoted $(aid, k_a, \xi) $)}\\
					\hspace{0.75cm} \land \overline{ppaid}= \overline{ppid}^{k_a} \land \overline{ppsid}= \overline{ppaid}^{\xi} \\
                    \mathcal{M}'_{\text{Acc}}:=\mathcal{M}_{\text{Acc}} \setminus \{(aid, k_a, \xi)\} \cup \{(aid, k_a, \perp)\}; 
					\pcreturn v}
        
			\procedure {\hdsize{\Circled{D3} $\rightarrow$ \Circled{D4} : \wline{$\text{DUpd}_{\text{IdP}}(uid, ppid, ppaid, ppsid, \mathcal{M}_{\text{User}}, \mathcal{M}_{\text{UserPP}})$}}}{%
				\pcassert (uid, \cdot) \in \mathcal{M}_{\text{User}} \text{ (denoted $(uid, puid)$)}\\
				\pcassert (puid, \cdot) \in \mathcal{M}_{\text{UserPP}} \text{ (denoted $(puid, \mathcal{M}_{\text{UserPP}}(puid))$)}\\
				\pcassert (ppid, \cdot, \cdot, \cdot, \cdot) \in \mathcal{M}_{\text{UserPP}}(puid) \\
				\hspace{0.25cm}\text{ (denoted $(ppid, \text{ctr}(ppid), \tau(ppid), \mathcal{M}_{\text{UserAcc}}(ppid),$} \\
                \hspace{6cm} \text{$ \mathcal{M}_{\text{UserCon}}(ppid))$)}\\		
				\pcassert (ppaid, \cdot, \cdot, \cdot) \in \mathcal{M}_{\text{UserAcc}}(ppid); \vartheta  \sample \mathbb{Z}_p^*;  \theta  \sample \mathbb{Z}_p^*\\	
				\overline{puid}:=puid^{\vartheta} \in \mathbb{G}; \overline{ppid}:= ppid^{\vartheta} \in \mathbb{G}; \overline{ppaid}:= ppaid^{\vartheta} \in \mathbb{G}\\
				\overline{ppsid}:= ppsid^{\vartheta} \in \mathbb{G}; \widetilde{puid}:= puid^{\theta} \in \mathbb{G}; \widetilde{ppid}:= {ppid}^\theta \in \mathbb{G} \\
				k_{ri}:= \text{H}(\widetilde{ppid}); m := [\overline{puid},\overline{ppid}, \overline{ppaid}, \overline{ppsid}, \widetilde{puid}]_{i}  \\
				\mathcal{M}'_{\text{UserAcc}}(ppid):= \mathcal{M}_{\text{UserAcc}}(ppid) \setminus \{(ppaid, \cdot, \cdot, \cdot)\} \\ 
                \hspace{4.25cm} \cup \{(ppaid, ppsid, m, k_{ri})\} \\
				\mathcal{M}'_{\text{UserPP}}(puid) := \mathcal{M}_{\text{UserPP}}(puid) \setminus \{(ppid, \text{ctr}(ppid), \tau(ppid), \\
				\hspace{4.25cm} \mathcal{M}_{\text{UserAcc}}(ppid), \mathcal{M}_{\text{UserCon}}(ppid))\} \\
				\hspace{3.5cm} \cup \{(ppid, \text{ctr}(ppid), \tau(ppid), \\	
				\hspace{4.25cm} \mathcal{M}'_{\text{UserAcc}}(ppid), \mathcal{M}_{\text{UserCon}}(ppid))\}\\	
				\mathcal{M}'_{\text{UserPP}}:=\mathcal{M}_{\text{UserPP}} \setminus \{(puid, \mathcal{M}_{\text{UserPP}}(puid))\} \\
				\hspace{3.5cm} \cup \{(puid, \mathcal{M}'_{\text{UserPP}}(puid))\} \\					
				\pcreturn \mathcal{M}'_{\text{UserPP}}}
				
			\procedure {\hdsize{\Circled{D3} $\rightarrow$ \Circled{D4} : \wline{$\text{DRes}_{\text{IdP}}(uid, ppid, ppaid, ppsid, \mathcal{M}_{\text{User}}, \mathcal{M}_{\text{UserPP}})$}}}{%
				\pcassert (uid, \cdot) \in \mathcal{M}_{\text{User}} \text{ (denoted $(uid, puid)$)}\\
				\pcassert (puid, \cdot) \in \mathcal{M}_{\text{UserPP}} \text{ (denoted $(puid, \mathcal{M}_{\text{UserPP}}(puid))$)}\\
				\pcassert (ppid, \cdot, \cdot, \cdot) \in \mathcal{M}_{\text{UserPP}}(puid) \\
				\hspace{0.25cm}\text{ (denoted $(ppid, \text{ctr}(ppid), \tau(ppid), \mathcal{M}_{\text{UserAcc}}(ppid),$} \\
                \hspace{6cm}\text{$ \mathcal{M}_{\text{UserCon}}(ppid))$)}\\		
				\pcassert (ppaid, ppsid, \cdot, \cdot) \in \mathcal{M}_{\text{UserAcc}}(ppid) \\
				\hspace{0.25cm}\text{ (denoted $(ppaid, ppsid, m, k_{ri})$)}\\	
				\pcreturn m}

		\end{pcvstack}
		\begin{pcvstack}[space=0.5em]	
\procedure {\hdsize{\Circled{D4} $\rightarrow$ \Circled{D5} : \wline{$\text{DRes}_{\text{User}}(aid, [\overline{puid},\overline{ppid}, \overline{ppaid}, \overline{ppsid}, \widetilde{puid}]_{i})$}}}{%
				\pcreturn (aid, [\overline{puid},\overline{ppid}, \overline{ppaid}, \overline{ppsid}, \widetilde{puid}]_{i})}
				
			\procedure {\hdsize{\Circled{D5} $\rightarrow$ \Circled{D6} : \wline{$\text{DUpd}_{\text{RP}} (k_r, aid, [\overline{puid},\dots, \overline{ppsid}, \widetilde{puid}]_{i}, \mathcal{M}_{\text{Acc}})$}}}{%
				\pcassert{\text{Vf}(pk_i, [\overline{puid},\dots, \overline{ppsid}, \widetilde{puid}]_{i})}; \pcassert{\overline{ppid}= \overline{puid}^{k_r}}\\
				\pcassert{(aid, \cdot, \cdot) \in \mathcal{M}_{\text{Acc}} \text{ (denoted $(aid, k_a, \xi) $)}}\\
				\pcassert{\overline{ppaid}= \overline{ppid}^{k_a} \land \overline{ppsid}= \overline{ppaid}^{\xi}} \\
				\mathcal{M}'_{\text{Acc}} := \mathcal{M}_{\text{Acc}} \setminus \{(aid, k_a, \xi)\}; \pcreturn \mathcal{M}'_{\text{Acc}}}
				
			\procedure {\hdsize{\Circled{D5} $\rightarrow$ \Circled{D6} : \wline{$\text{DRes}_{\text{RP}} (k_r, [\overline{puid},\overline{ppid}, \overline{ppaid}, \overline{ppsid}, \widetilde{puid}]_{i})$}}}{%
				k_{ri}:=\text{H}(\widetilde{puid}^{k_{r}}); h:=\text{H}([\overline{puid},\overline{ppid}, \overline{ppaid}, \overline{ppsid}, \widetilde{puid}]_{i}) \\ \pcreturn [h]_{ri}}
				
			\procedure {\hdsize{\Circled{D6} $\rightarrow$ \Circled{D7} : \wline{$\text{DRes2}_{\text{User}}(ppid, ppaid, ppsid, [h]_{ri})$}}}{%
				\pcreturn (ppid, ppaid, ppsid, [h]_{ri})}
        
        \procedure {\hdsize{\Circled{D7} $\rightarrow$ \Circled{D8} : \wline{$\text{DUpd2}_{\text{IdP}}(uid, ppid, ppaid, ppsid, \\
						\text{\hspace{5.5cm}} [h]_{ri}, \mathcal{M}_{\text{User}}, \mathcal{M}_{\text{UserPP}})$}}}{%
				\pcassert (uid, \cdot) \in \mathcal{M}_{\text{User}} \text{ (denoted $(uid, puid)$)}\\
				\pcassert (puid, \cdot) \in \mathcal{M}_{\text{UserPP}} \text{ (denoted $(puid, \mathcal{M}_{\text{UserPP}}(puid))$)}\\
				\pcassert (ppid, \cdot, \cdot, \cdot) \in \mathcal{M}_{\text{UserPP}}(puid) \\
				\hspace{0.25cm}\text{ (denoted $(ppid, \text{ctr}(ppid), \tau(ppid), \mathcal{M}_{\text{UserAcc}}(ppid),$} \\
                \hspace{6cm} \text{$ \mathcal{M}_{\text{UserCon}}(ppid))$)}\\		
				\pcassert (ppaid, ppsid, \cdot, \cdot) \in \mathcal{M}_{\text{UserAcc}}(ppid) \\
				\hspace{0.25cm}\text{ (denoted $(ppaid, ppsid, m, k_{ri})$)}\\		
				\pcassert{\text{Vf}(k_{ri}, [h]_{ri})}; \pcassert h=\text{H}(m)\\
				\mathcal{M}'_{\text{UserAcc}}(ppid):= \mathcal{M}_{\text{UserAcc}}(ppid) \setminus \{(ppaid, ppsid, \cdot, \cdot)\} \\
				\text{ctr}'(ppid):= \text{ctr}(ppid)-1 \\
                \mathcal{M}'_{\text{UserPP}}(puid) := \mathcal{M}_{\text{UserPP}}(puid) \setminus \{(ppid, \text{ctr}(ppid), \tau(ppid), \\
				\hspace{4.25cm} \mathcal{M}_{\text{UserAcc}}(ppid), \mathcal{M}_{\text{UserCon}}(ppid))\} \\
                \pcif \mathcal{M}'_{\text{UserAcc}}(ppid) \neq \emptyset \pcthen \\
				\hspace{0.25cm} \mathcal{M}'_{\text{UserPP}}(puid) := \mathcal{M}'_{\text{UserPP}}(puid) \cup \{(ppid, \text{ctr}'(ppid), \tau(ppid), \\	
				\hspace{4.25cm} \mathcal{M}'_{\text{UserAcc}}(ppid), \mathcal{M}_{\text{UserCon}}(ppid))\}\\	
				\mathcal{M}'_{\text{UserPP}}:=\mathcal{M}_{\text{UserPP}} \setminus \{(puid, \mathcal{M}_{\text{UserPP}}(puid))\} \\
				\hspace{3.75cm} \cup \{(puid, \mathcal{M}'_{\text{UserPP}}(puid))\} \\
				\pcreturn \mathcal{M}'_{\text{UserPP}}}

				\procedure {\hdsize{\Circled{M0} $\rightarrow$ \Circled{M1} : \wline{$\text{MReq}_{\text{User}}(k_u, k^\star_u, puid^\star, \{(prid_{acc}, aid_{acc}) \\
                \text{\hspace{6.15cm}} \mid acc \in \mathcal{M}_{\text{Acc}^\star} \})$}}}{%
					\pcfor  acc \in \mathcal{M}_{\text{Acc}^\star} \\
					\hspace{0.25cm} ppid_{acc}:= prid_{acc}^{k_u} \in \mathbb{G}; ppid^\star_{acc}:= prid_{acc}^{k^\star_u} \in \mathbb{G} \\ 
                    \hspace{0.25cm} ppaid_{acc}:= aid_{acc}^{k_u} \in \mathbb{G};
					 \text{$ppaid^\star_{acc}$}:= aid_{acc}^{k^\star_u} \in \mathbb{G}\\
					\pcreturn (puid^\star, \{(ppid_{acc}, ppid^\star_{acc}, ppaid_{acc}, ppaid^\star_{acc}) \\
                    \hspace{6cm} \mid acc \in \mathcal{M}_{\text{Acc}^\star} \})}
		\end{pcvstack}
	\end{pchstack}
\end{minipage}%
}
\caption{\centering Detailed protocol construction of UPPIT, covering SSO-based authentication, deletion, and migration. \newline \Circled{X} $\rightarrow$ \Circled{Y} denotes the execution of the corresponding algorithm between sending message \Circled{X} and sending message \Circled{Y}.}
\label{fig:detailedprotocol_deletion}
\end{figure*}
\begin{figure*}
	\resizebox{0.95725\textwidth}{!}{%
		\begin{minipage}[c]{\textwidth}
			\begin{pchstack}[center,boxed,space=1.5em] %
            \pcsetargs{bodylinesep=1ex,width=0.25\textwidth,nodraft,codesize=\cdsize}%
            \begin{pcvstack}[space=0.5em]
\procedure {\hdsize{\Circled{M1} $\rightarrow$ \Circled{M2} : \wline{$\text{MUpd}_{\text{IdP}}(uid, puid^\star, \{(ppid_{acc}, ppid^\star_{acc}, \\
					\text{\hspace{1.35cm}} ppaid_{acc}, ppaid^\star_{acc}) \mid acc \in \mathcal{M}_{\text{Acc}^\star} \}, \mathcal{M}_{\text{User}}, \mathcal{M}_{\text{UserPP}})$}}}{%
					\pcassert (uid, \cdot) \in \mathcal{M}_{\text{User}} \text{ (denoted $(uid, puid)$)}; \\
                    \pcassert (\cdot, puid^\star) \notin \mathcal{M}_{\text{User}}; 
                    \pcassert (puid^\star, \cdot) \notin \mathcal{M}_{\text{UserPP}} \\
                    \pcassert \text{$puid^\star$} \neq 1 \\
					\pcassert (puid, \cdot) \in \mathcal{M}_{\text{UserPP}} \text{ (denoted $(puid, \mathcal{M}_{\text{UserPP}}(puid))$)}\\
                    \pcfor acc \in \mathcal{M}_{\text{Acc}^\star} \\ 
                    \hspace{0.25cm}\pcassert (ppid_{acc}, ppaid_{acc}) \\
                    \hspace{2cm} \notin \{(ppid_{acc'}, ppaid_{acc'}) \mid acc\neq acc' \in \mathcal{M}_{\text{Acc}^\star} \} \\
                    \hspace{0.25cm}\pcassert (ppid^\star_{acc}, ppaid^\star_{acc}) \\
                    \hspace{2cm}\notin \{(ppid^\star_{acc'}, ppaid^\star_{acc'}) \mid acc\neq acc' \in \mathcal{M}_{\text{Acc}^\star} \} \\
					\hspace{0.25cm}\pcassert (ppid_{acc}, \cdot, \cdot, \cdot) \in \mathcal{M}_{\text{UserPP}}(puid) \\
					\hspace{0.5cm}\text{ (denoted $(ppid_{acc}, \text{ctr}(ppid_{acc}), \tau(ppid_{acc}), \mathcal{M}_{\text{UserAcc}}(ppid_{acc}),$}\\	
                    \hspace{0.5cm}\text{\hspace{5.5cm}$\mathcal{M}_{\text{UserCon}}(ppid_{acc}))$)}\\	
					\hspace{0.25cm}\pcassert (ppaid_{acc}, \cdot, \cdot, \cdot) \in \mathcal{M}_{\text{UserAcc}}(ppid_{acc}) \\	
                    \mathcal{M}'_{\text{UserPP}}(puid^\star) := \emptyset \\
                    \pcfor acc \in \mathcal{M}_{\text{Acc}^\star} \\
					\hspace{0.25cm} \pcif (ppid^\star_{acc}, \cdot, \cdot) \notin \mathcal{M}_{\text{UserPP}}(puid^\star) \pcthen \\
					\hspace{0.5cm} \text{ctr}'(ppid^\star_{acc}):= 1; \tau'(ppid^\star_{acc}) :=  \tau(ppid_{acc})\\
					\hspace{0.5cm} \mathcal{M}'_{\text{UserAcc}}(ppid^\star_{acc}):= \{(ppaid^\star_{acc}, \perp, \perp, \perp)\}  \\               
                    \hspace{0.5cm} \mathcal{M}'_{\text{UserCon}}(ppid^\star_{acc}) := \{ppid^\star_{acc'} \mid ppid_{acc'} \in \mathcal{M}_{\text{UserCon}}(ppid_{acc}),\\
                    \hspace{6cm} acc' \in \mathcal{M}_{\text{Acc}^\star} \} \\
					\hspace{0.25cm} \pcelse \text{ (denoted $(ppid^\star_{acc}, \text{ctr}(ppid^\star_{acc}), \tau(ppid^\star_{acc}), $}\\
					\hspace{3.5cm} \mathcal{M}_{\text{UserAcc}}(ppid^\star_{acc}), \mathcal{M}_{\text{UserCon}}(ppid^\star_{acc}))\text{)} \\
			     	\hspace{0.5cm} \text{ctr}'(ppid^\star_{acc}) := \text{ctr}(ppid^\star_{acc}) + 1; \tau'(ppid^\star_{acc}) :=  \tau(ppid^\star_{acc}) \\            
					\hspace{0.5cm} \mathcal{M}'_{\text{UserAcc}}(ppid^\star_{acc}):= \mathcal{M}_{\text{UserAcc}}(ppid^\star_{acc}) \cup \{(ppaid^\star_{acc}, \perp, \perp, \perp)\}  \\
					\hspace{0.5cm} \mathcal{M}'_{\text{UserPP}}(puid^\star) := \mathcal{M}_{\text{UserPP}}(puid^\star) \\
                    \hspace{3cm}\setminus \{(ppid^\star_{acc}, \text{ctr}(ppid^\star_{acc}), \tau(ppid^\star_{acc}), \\
					\hspace{3.5cm} \mathcal{M}_{\text{UserAcc}}(ppid^\star_{acc}), \mathcal{M}_{\text{UserCon}}(ppid^\star_{acc}))\} \\
                    \hspace{0.5cm} \mathcal{M}'_{\text{UserCon}}(ppid^\star_{acc}) := \mathcal{M}_{\text{UserCon}}(ppid^\star_{acc}) \\ \\
                    \hspace{0.25cm} \mathcal{M}'_{\text{UserPP}}(puid^\star) := \mathcal{M}'_{\text{UserPP}}(puid^\star) \\
                    \hspace{3cm}\cup \{(ppid^\star_{acc}, \text{ctr}'(ppid^\star_{acc}), \tau'(ppid^\star_{acc}), \\
					\hspace{3.5cm} \mathcal{M}'_{\text{UserAcc}}(ppid^\star_{acc})), \mathcal{M}'_{\text{UserCon}}(ppid^\star_{acc})\} \\
					\mathcal{M}'_{\text{UserPP}}:=\mathcal{M}_{\text{UserPP}} \setminus \{(puid, \mathcal{M}_{\text{UserPP}}(puid))\} \\	
                    \mathcal{M}'_{\text{UserPP}}:=\mathcal{M}'_{\text{UserPP}} %
                    \cup \{(puid^\star, \mathcal{M}'_{\text{UserPP}}(puid^\star))\} \\	
                    \mathcal{M}'_{\text{User}}:= \mathcal{M}_{\text{User}} \setminus \{(uid, puid)\} \cup \{(uid, puid^\star)\} \\
					\pcreturn (\mathcal{M}'_{\text{User}}, \mathcal{M}'_{\text{UserPP}})} 
            
            \procedure {\hdsize{\Circled{N1} $\rightarrow$ \Circled{N2} : \wline{$\text{NUpd}_{\text{IdP}}(rid, prid^\star, zk(prid^\star), \mathcal{M}_{\text{RP}})$}}}{%
                   \pcassert \text{Vf}(prid^\star, zk(prid^\star)) \\
					\pcassert (rid, \cdot) \in \mathcal{M}_{\text{RP}} \text{ (denoted $(rid, prid)$)} \\ \pcassert (\cdot, prid^\star) \notin \mathcal{M}_{\text{RP}} \\
                    \mathcal{M}'_{\text{RP}} := \mathcal{M}_{\text{RP}} \setminus \{(rid, prid)\} \cup \{(rid, prid^\star)\} \\
                    \pcreturn \mathcal{M}'_{\text{RP}}} 
                    
            \procedure {\hdsize{\Circled{N1} $\rightarrow$ \Circled{N2} : \wline{$\text{NRes}_{\text{IdP}}(rid, prid^\star, zk(prid^\star), \tau^\star_r, ctx^\star)$}}}{%
				\pcassert (rid, prid^\star) \in \mathcal{M}_{\text{RP}} \\ 
                \pcreturn \sigma_i(rid,prid^\star, zk(prid^\star), \tau^\star, ctx^\star)}

            \procedure {\hdsize{\Circled{N2} $\rightarrow$: \wline{$\text{NUpd}_{\text{RP}} (prid^\star, zk(prid^\star),\tau^\star_r, ctx^\star_r,\\ \text{\hspace{3.cm}}\sigma_i(rid,prid^\star, zk(prid^\star),\tau^\star_r, ctx^\star_r),{cert}_{r}')$}}}{%
                    \pcassert cert_r' = (cert_r, \cdot, \cdot, \cdot, \cdot); 
                    \text{read } rid \text{ from } cert_r \\
					\pcassert \text{Vf}(pk_i, (rid,prid^\star, zk(prid^\star),\tau^\star_r, ctx^\star_r), \\
                    \hspace{4cm}\sigma_i(rid,prid^\star, zk(prid^\star),\tau^\star_r, ctx^\star_r))\\ 
					{cert}_r'^\star:=({cert}_r, prid^\star, zk(prid^\star), \tau^\star_r, ctx^\star_r, \sigma_i(rid, prid^\star,  \\
                    \hspace{5.5cm} zk(prid^\star), \tau^\star_r, ctx^\star_r))\\ \pcreturn {cert}_r'^\star}

		\end{pcvstack}
        \begin{pcvstack}[space=0.5em]	
            \procedure {\hdsize{\Circled{S1} $\rightarrow$ \Circled{H2} : \wline{$\text{HUpd\&Res}_{\text{RP}}(aid, \mathcal{M}_{\text{Acc}})$}}}{%
				\pcassert (aid, \cdot, \cdot) \in \mathcal{M}_{\text{Acc}}; k^\star_{a,1} \sample \mathbb{Z}_p^*; aid^\star_1:= (prid^\star)^{k^\star_{a,1}} \in \mathbb{G} \\
				\mathcal{M}'_{\text{Acc}}:=\mathcal{M}_{\text{Acc}} \setminus \{(aid, \cdot, \cdot)\} \cup \{(aid_1^\star, k_{a,1}^\star, \perp)\} \\ 
                \pcreturn (\mathcal{M}'_{\text{Acc}}, aid_1^\star, zk(aid_1^\star))}

            \procedure {\hdsize{\Circled{H2} $\rightarrow$ \Circled{H3} : \wline{$\text{HReq}_{\text{User}}(k_u, prid, prid^\star, aid, aid_1^\star, zk(aid_1^\star))$}}}{%
                \text{Vf}(aid_1^\star, zk(aid_1^\star));
                k_{a,2}^\star \sample \mathbb{Z}_p^*; aid^\star:=(aid^\star_1)^{k_{a,2}^\star } \in \mathbb{G} \\
				ppid:= prid^{k_u} \in \mathbb{G}; ppid^\star:= (prid^\star)^{k_u} \in \mathbb{G} \\ ppaid:= aid^{k_u} \in \mathbb{G};
				{ppaid^\star}:= (aid^\star)^{k_u} \in \mathbb{G} \\ 
                \pcreturn (ppid, ppid^\star, ppaid, ppaid^\star)}
        
            \procedure {\hdsize{\Circled{H3} $\rightarrow$ \Circled{H4} : \wline{$\text{HUpd}_{\text{IdP}}(uid, ppid, ppid^\star, ppaid, ppaid^\star, \\
				\text{\hspace{6.cm}}\mathcal{M}_{\text{User}}, \mathcal{M}_{\text{UserPP}})$}}}{%
				\pcassert (uid, \cdot) \in \mathcal{M}_{\text{User}} \text{ (denoted $(uid, puid)$)}\\
				\pcassert (puid, \cdot) \in \mathcal{M}_{\text{UserPP}} \text{ (denoted $(puid, \mathcal{M}_{\text{UserPP}}(puid))$)}\\
				\pcassert (ppid, \cdot, \cdot, \cdot) \in \mathcal{M}_{\text{UserPP}}(puid) \\
				\hspace{0.25cm}\text{ (denoted $(ppid, \text{ctr}(ppid), \tau(ppid), \mathcal{M}_{\text{UserAcc}}(ppid), $}\\
				\hspace{5cm}\text{ $\mathcal{M}_{\text{UserCon}}(ppid))$)}\\	
				\pcassert (ppaid, \cdot, \cdot, \cdot) \in \mathcal{M}_{\text{UserAcc}}(ppid) \\				
				\pcif (ppid^\star, \cdot, \cdot) \notin \mathcal{M}_{\text{UserPP}}(puid) \pcthen \\
				\hspace{0.25cm} \text{ctr}'(ppid^\star):= 1; \tau'(ppid^\star) :=  \tau(ppid)\\
				\hspace{0.25cm} \mathcal{M}'_{\text{UserAcc}}(ppid^\star):= \{(ppaid^\star, \perp, \perp, \perp)\}  \\
				\hspace{0.25cm} \mathcal{M}_{\text{UserCon}}'(ppid^\star) := \mathcal{M}_{\text{UserCon}}(ppid)\cup \{ppid\} \\
				\hspace{0.25cm} \mathcal{M}_{\text{UserCon}}'(ppid) :=  \mathcal{M}_{\text{UserCon}}(ppid)\cup \{ppid^\star\} \\
				\pcelse \text{ (denoted $(ppid^\star, \text{ctr}(ppid^\star), \tau(ppid^\star), $}\\
				\hspace{4cm} \mathcal{M}_{\text{UserAcc}}(ppid^\star), \mathcal{M}_{\text{UserCon}}(ppid^\star))\text{)} \\
				\hspace{0.25cm} \pcassert \text{ctr}(ppid^\star) < \tau(ppid^\star); \pcassert \tau(ppid) =  \tau(ppid^\star) \\
				\hspace{0.25cm} \text{ctr}'(ppid^\star) := \text{ctr}(ppid^\star) + 1; \tau'(ppid^\star) :=  \tau(ppid^\star) \\
				\hspace{0.25cm} \pcassert \text{$ppid^\star$} \in \mathcal{M}_{\text{UserCon}}(ppid); \pcassert ppid \in \mathcal{M}_{\text{UserCon}}(ppid^\star) \\
				\hspace{0.25cm} \mathcal{M}'_{\text{UserCon}}(ppid^\star) := \mathcal{M}_{\text{UserCon}}(ppid^\star)  \\
				\hspace{0.25cm} \mathcal{M}'_{\text{UserAcc}}(ppid^\star):= \mathcal{M}_{\text{UserAcc}}(ppid^\star) \cup \{(ppaid^\star, \perp, \perp, \perp)\}  \\
				\hspace{0.25cm}\mathcal{M}'_{\text{UserPP}}(puid) := \mathcal{M}_{\text{UserPP}}(puid) \setminus \{(ppid^\star, \text{ctr}(ppid^\star), \tau(ppid^\star), \\
				\hspace{4cm} \mathcal{M}_{\text{UserAcc}}(ppid^\star), \mathcal{M}_{\text{UserCon}}(ppid^\star))\} \\
				\mathcal{M}'_{\text{UserAcc}}(ppid):= \mathcal{M}_{\text{UserAcc}}(ppid) \setminus \{(ppaid, \cdot, \cdot, \cdot)\}  \\
				\mathcal{M}'_{\text{UserPP}}(puid) := \mathcal{M}_{\text{UserPP}}(puid) \setminus \{(ppid, \text{ctr}(ppid), \tau(ppid), \\
				\hspace{4cm} \mathcal{M}_{\text{UserAcc}}(ppid), \mathcal{M}_{\text{UserCon}}(ppid))\} \\
				\text{ctr}'(ppid) := \text{ctr}(ppid) - 1 \\
				\pcif \mathcal{M}'_{\text{UserAcc}}(ppid) = \emptyset \pcthen \\
                \hspace{0.25cm} \pcfor ppid' \in \mathcal{M}_{\text{UserCon}}(ppid) \\
                \hspace{0.5cm} \pcassert (ppid', \cdot, \cdot, \cdot, \cdot) \in \mathcal{M}'_{\text{UserPP}}(puid) \\
                \hspace{0.75cm}\text{ (denoted $(ppid', \text{ctr}(ppid'), \tau(ppid'), \mathcal{M}_{\text{UserAcc}}(ppid'), $}\\
				\hspace{5cm}\text{ $\mathcal{M}_{\text{UserCon}}(ppid'))$)}\\	
                \hspace{0.5cm} \mathcal{M}'_{\text{UserCon}}(ppid') := \mathcal{M}_{\text{UserCon}}(ppid') \setminus \{ppid\} \\
                \hspace{0.5cm}\mathcal{M}'_{\text{UserPP}}(puid) := \mathcal{M}'_{\text{UserPP}}(puid) \setminus \{(ppid', \text{ctr}(ppid'), \tau(ppid'), \\
				\hspace{4cm} \mathcal{M}_{\text{UserAcc}}(ppid'), \mathcal{M}_{\text{UserCon}}(ppid'))\} \\
                \hspace{3.5cm} \cup \{(ppid', \text{ctr}(ppid'), \tau(ppid'), \\
				\hspace{4cm} \mathcal{M}_{\text{UserAcc}}(ppid'), \mathcal{M}'_{\text{UserCon}}(ppid'))\} \\
                \pcelse \\
				\hspace{0.25cm}\mathcal{M}'_{\text{UserPP}}(puid) := \mathcal{M}'_{\text{UserPP}}(puid) \cup \{(ppid, \text{ctr}'(ppid), \tau'(ppid), \\
				\hspace{4cm} \mathcal{M}'_{\text{UserAcc}}(ppid), \mathcal{M}'_{\text{UserCon}}(ppid))\}\\	
				\mathcal{M}'_{\text{UserPP}}(puid) := \mathcal{M}'_{\text{UserPP}}(puid) \cup \{(ppid^\star, \text{ctr}'(ppid^\star), \tau'(ppid^\star), \\
				\hspace{4cm} \mathcal{M}'_{\text{UserAcc}}(ppid^\star)), \mathcal{M}'_{\text{UserCon}}(ppid^\star)\} \\
				\mathcal{M}'_{\text{UserPP}}:=\mathcal{M}_{\text{UserPP}} \setminus \{(puid, \mathcal{M}_{\text{UserPP}}(puid))\} \\
                \hspace{4cm} \cup \{(puid, \mathcal{M}'_{\text{UserPP}}(puid))\} \\					
				\pcreturn \mathcal{M}'_{\text{UserPP}}}

        \end{pcvstack}
	\end{pchstack}
\end{minipage}%
}
\caption{\centering Detailed protocol construction of UPPIT, covering migration and migration handling. \Circled{X} $\rightarrow$ \Circled{Y} denotes the execution of the corresponding algorithm between sending message \Circled{X} and sending message \Circled{Y}.}
\label{fig:detailedprotocol_deletion_2}
\end{figure*}
\begin{figure*}
	\resizebox{0.95725\textwidth}{!}{%
		\begin{minipage}[c]{\textwidth}
			\begin{pchstack}[center,boxed,space=1.5em] %
            \pcsetargs{bodylinesep=1ex,width=0.25\textwidth,nodraft,codesize=\cdsize}%
            \begin{pcvstack}[space=0.5em]
            \procedure {\hdsize{\Circled{H4} $\rightarrow$ \Circled{H5} : \wline{$\text{HRes}_{\text{User}}(aid_1^\star, k^\star_{a,2})$}}}{%
                \pcreturn (aid_1^\star, k^\star_{a,2})}

		\end{pcvstack}
        \begin{pcvstack}[space=0.5em]	 
			
			\procedure {\hdsize{\Circled{H5} $\rightarrow$ \Circled{H6} : \wline{$\text{HUpd}_{\text{RP}}(aid_1^\star, k_{a,2}^\star, \mathcal{M}'_{\text{Acc}})$}}}{%
                \pcassert (aid_1^\star, \cdot) \in \mathcal{M}'_{\text{tmpAcc}} \text{ (denoted $(aid_1^\star, k_{a,1}^\star)$)}\\
		        \pcassert k_{a,2}^* \in \mathbb{Z}_{p}^*;
				aid^\star := (aid_1^\star)^{k_{a,2}^\star} ;
                k_a^\star := k_{a,1}^\star \cdot k_{a,2}^\star \\
				\mathcal{M}''_{\text{Acc}}:=\mathcal{M}'_{\text{Acc}} \setminus \{(aid_1^\star, k_{a,1}^\star, \perp)\} \cup \{(aid^\star, k_a^\star, \perp)\}; \pcreturn \mathcal{M}''_{\text{Acc}}}	
        \end{pcvstack}
	\end{pchstack}
\end{minipage}%
}
\caption{\centering Detailed protocol construction of UPPIT, covering migration handling. \Circled{X} $\rightarrow$ \Circled{Y} denotes the execution of the corresponding algorithm between sending message \Circled{X} and sending message \Circled{Y}.}
\label{fig:detailedprotocol_deletion_3}
\end{figure*}
\begin{figure*}
	\resizebox{0.95725\textwidth}{!}{%
		\begin{minipage}[c]{\textwidth}
			\begin{pchstack}[center,boxed,space=1.5em] %
            \pcsetargs{bodylinesep=1ex,width=0.25\textwidth,nodraft,codesize=\cdsize}%
            \begin{pcvstack}[space=0.5em]

				\procedure {\hdsize{\textit{Oracle} : \wline{$\mathcal{O}\text{JInit}_{\text{HRP}}(rid, \tau_r, ctx_r)$}}}{%
					\textit{The RP is honest, the IdP not necessarily} \\
					\pcassert rid \in \text{HRP} \\ 
                    \pcassert \neg\text{HIdP} \lor (\text{HIdP} \land \text{\Oracle has been called by } \mathcal{O}\text{J}_{\text{HRPIdP}}) \\
					(k_r, prid, zk(prid), \tau_r, ctx_r) \sample \text{JInit}_{\text{RP}}(\tau_r, ctx_r) \\
					\text{HRP}_{\text{Data}} := \text{HRP}_{\text{Data}} \cup \{(rid, k_r, prid, \perp, \perp, (zk(prid), \tau_r, ctx_r))\} \\
					\pcreturn (prid, zk(prid), \tau_r, ctx_r)}	

				\procedure {\hdsize{\textit{Oracle} : \wline{$\mathcal{O}\text{JUpd}_{\text{HIdPfRP}}(rid, prid, zk(prid), \tau_r, ctx_r)$}}}{%
					\textit{The IdP is honest, the RP not necessarily} \\			
					\pcassert rid \in \text{CRP} \\
                    \hspace{1.75cm} \lor (rid \in \text{HRP} \land \text{Oracle has been called by } \mathcal{O}\text{J}_{\text{HRPIdP}}) \\ 
                    \pcassert \text{HIdP};	
					\mathcal{M}_{\text{RP}} \sample \text{JUpd}_{\text{IdPfRP}}(rid, prid, zk(prid), \mathcal{M}_{\text{RP}}) \\
					\sigma_i(rid, prid, zk(prid), \tau_r, ctx_r) \\
                    \hspace{2cm} \sample \text{JRes}_{\text{IdP}}(rid,prid, zk(prid), \tau_r, ctx_r, \mathcal{M}_{\text{RP}}) \\
					\pcreturn \sigma_i(rid, prid, zk(prid), \tau_r, ctx_r)}		

				\procedure {\hdsize{\textit{Oracle} : \wline{$\mathcal{O}\text{JUpd}_{\text{HRP}}(rid, \sigma_i)$}}}{%
					\textit{The RP is honest, the IdP not necessarily} \\
					\pcassert rid \in \text{HRP} \\ 
                    \pcassert \neg\text{HIdP} \lor (\text{HIdP} \land \text{\Oracle has been called by } \mathcal{O}\text{J}_{\text{HRPIdP}}) \\
					\pcassert \exists cert_r \in \text{RP}_{\text{Cert}} \colon  rid \in cert_r;
					\mathcal{M}_{\text{tmpAcc}}, \mathcal{M}_{\text{Acc}} := \emptyset \\
					\pcassert (rid, \cdot, \cdot, \perp, \perp, \cdot) \in \text{HRP}_{\text{Data}} \\ \hspace{2cm}(\text{denoted } (rid, k_r, prid, \perp, \perp, (zk(prid), \tau_r, ctx_r))) \\
					cert_r' \sample \text{JUpd}_{\text{RP}}(prid, zk(prid), \tau_r, ctx_r, \sigma_i, cert_r) \\
					\text{HRP}_{\text{Data}} := \text{HRP}_{\text{Data}} \setminus \{(rid, k_r, prid, \perp, \perp, (zk(prid), \tau_r, ctx_r))\} \\
					\hspace{2cm} \cup \{(rid, k_r, prid, \mathcal{M}_{\text{tmpAcc}}, \mathcal{M}_{\text{Acc}}, cert_r')\} \\
					\pcreturn}	
				
				\procedure {\hdsize{\textit{Oracle} : \wline{$\mathcal{O}\text{J}_{\text{HRPIdP}}(rid, \tau_r, ctx_r)$}}}{%
					\textit{Both the RP and the IdP are honest} \\
					\pcassert rid \in \text{HRP}; \pcassert \text{HIdP} \\
					(prid, zk(prid), \tau_r, ctx_r) \sample \mathcal{O}\text{JInit}_{\text{HRP}}(rid, \tau_r, ctx_r) \\
					\sigma_i \sample \mathcal{O}\text{JUpd}_{\text{HIdPfRP}}(rid, prid, zk(prid), \tau_r, ctx_r) \\ 
                    cert_r' \sample \mathcal{O}\text{JUpd}_{\text{HRP}}(rid, \sigma_i)\\ 
                    \pcreturn}	
			\end{pcvstack}
				\pcsetargs{bodylinesep=1ex,width=0.25\textwidth,nodraft,codesize=\cdsize}%
			\begin{pcvstack}[space=0.5em]
				\procedure {\hdsize{\textit{Oracle} : \wline{$\mathcal{O}\text{JInit}_{\text{HUser}}(uid)$}}}{%
					\textit{The User is honest, the IdP not necessarily} \\
					\pcassert uid \in \text{HUser} \\ 
                    \pcassert \neg\text{HIdP} \lor (\text{HIdP} \land \text{\Oracle has been called by } \mathcal{O}\text{J}_{\text{HUserIdP}}) \\
					(k_u, puid) \sample \text{JInit}_{\text{User}}(); \mathcal{O}\text{JUpd}_{\text{HIdPfCUser}}(uid, puid) \\	
					\text{HUser}_{\text{Data}} := \text{HUser}_{\text{Data}} \cup \{(uid, k_u, puid, \perp)\}\\ 
                    \pcreturn puid}	

				\procedure {\hdsize{\textit{Oracle} : \wline{$\mathcal{O}\text{JUpd}_{\text{HIdPfUser}}(uid, puid)$}}}{%
					\textit{IdP is honest, the User not necessarily} \\										
					\pcassert uid \in \text{CUser} \\
                    \hspace{1.75cm} \lor (\text{HIdP} \land \text{Oracle has been called by } \mathcal{O}\text{JInit}_{\text{HUser}}) \\ 
                    \pcassert \text{HIdP}) \\
					\mathcal{M}_{\text{User}}, \mathcal{M}_{\text{UserPP}} \sample \text{JUpd}_{\text{IdPfUser}}(uid, puid, \mathcal{M}_{\text{User}}, \mathcal{M}_{\text{UserPP}}) \\ 
                    \pcreturn}		
				
				\procedure {\hdsize{\textit{Oracle} : \wline{$\mathcal{O}\text{JFin}_{\text{HUser}}(uid)$}}}{%
					\textit{Both User and IdP are honest} \\
					\pcassert uid \in \text{HUser} \\ 
                    \pcassert \neg\text{HIdP} \lor (\text{HIdP} \land \text{\Oracle has been called by } \mathcal{O}\text{J}_{\text{HUserIdP}}) \\
					\pcassert (uid, \cdot, \cdot, \perp) \in \text{HUser}_{\text{Data}} (\text{denoted } (uid, k_u, puid, \perp)) \\
					\mathcal{M}_{\text{UserAcc}} := (\emptyset, (0,\dots, 0)) (\text{empty multiset}) \\
					\text{HUser}_{\text{Data}} := \text{HUser}_{\text{Data}} \setminus \{(uid, k_u, puid, \perp)\} \\
					\hspace{2cm}\cup \{(uid, k_u, puid, \mathcal{M}_{\text{UserAcc}}\} \\ 
                    \pcreturn}			
				
				\procedure {\hdsize{\textit{Oracle} : \wline{$\mathcal{O}\text{J}_{\text{HUserIdP}}(uid)$}}}{%
					\textit{Both User and IdP are honest} \\	
					\pcassert uid \in \text{HUser}; \pcassert \text{HIdP} \\
					puid \sample \mathcal{O}\text{JInit}_{\text{HUser}}(uid) \\ \mathcal{O}\text{JUpd}_{\text{HIdPfUser}}(uid, puid) ; \mathcal{O}\text{JFin}_{\text{HUser}}(uid) \\
                    \pcreturn}

			\end{pcvstack}
		\end{pchstack}
	\end{minipage}%
}
\caption{\centering Detailed oracle construction of UPPIT covering joining.}
\label{fig:oracle_joining}
\end{figure*}
\begin{figure*}
	\resizebox{0.95725\textwidth}{!}{%
		\begin{minipage}[c]{\textwidth}
			\begin{pchstack}[center,boxed,space=1.5em] %
            \pcsetargs{bodylinesep=1ex,width=0.25\textwidth,nodraft,codesize=\cdsize}%
            \begin{pcvstack}[space=0.5em]

				\procedure {\hdsize{\textit{Oracle} : \wline{$\mathcal{O}\text{RInit}_{\text{HUser}}(uid, rid)$}}}{%
					\textit{The User is honest, the RP and the IdP not necessarily} \\
					\pcassert uid \in \text{HUser} \\
					\pcassert rid \in \text{CRP} \lor (rid \in \text{HRP} \\
					\hspace{1.75cm} \land \text{\Oracle has been called by } \mathcal{O}\text{RInit}_{\text{HUserRP}} \text{ or }\mathcal{O}\text{R}_{\text{HUserRPIdP}}) \\
					\pcassert (uid, \cdot, \cdot, \cdot) \in \text{HUser}_{\text{Data}} \\
					\hspace{1.75cm} (\text{denoted } (uid, k_u, puid, \mathcal{M}_{\text{UserAcc}})) \\
					\pcassert \mathcal{M}_{\text{UserAcc}} \neq \perp; 
					\text{RInit}_{\text{User}}() \\
					flag := \text{RInitDone};
					\mathcal{M}'_{\text{UserAcc}} := \mathcal{M}_{\text{UserAcc}} \cup \{(rid, \perp, \perp, flag)\} \\
					\text{HUser}_{\text{Data}} := \text{HUser}_{\text{Data}} \setminus \{(uid, k_u, puid, \mathcal{M}_{\text{UserAcc}})\} \\
                    \hspace{1.75cm} \cup \{(uid, k_u, puid, \mathcal{M}'_{\text{UserAcc}})\} \\ 
					\pcreturn
				}
            
                \procedure {\hdsize{\textit{Oracle} : \wline{$\mathcal{O}\text{RtmpUpd{\&}Req}_{\text{HRP}}(rid)$}}}{%
					\textit{The RP is honest, the User and the IdP not necessarily} \\
					\pcassert rid \in \text{HRP} \\
					\pcassert (rid, \cdot, \cdot, \cdot, \cdot, \cdot) \in \text{HRP}_{\text{Data}} \\
                    \hspace{1.75cm}(\text{denoted } (rid, k_r, prid, \mathcal{M}_{\text{tmpAcc}}, \mathcal{M}_{\text{Acc}}, cert_r')) \\
					\pcassert \mathcal{M}_{\text{tmpAcc}} \neq \perp; \pcassert \mathcal{M}_{\text{Acc}} \neq \perp \\
					(\mathcal{M}'_{\text{tmpAcc}}, aid_1, zk(aid_1)) \sample \text{RtmpUpd{\&}Req}_{\text{RP}}(prid, \mathcal{M}_{\text{tmpAcc}}) \\
					\text{HRP}_{\text{Data}} := \text{HRP}_{\text{Data}} \setminus \{(rid, k_r, prid, \mathcal{M}_{\text{tmpAcc}}, \mathcal{M}_{\text{Acc}}, cert_r'))\}  \\
					\hspace{1.75cm} {\cup} \{(rid, k_r, prid, \mathcal{M}'_{\text{tmpAcc}}, \mathcal{M}_{\text{Acc}}, cert_r'))\} \\
					\pcreturn (aid_1, zk(aid_1))
				}

				\procedure {\hdsize{\textit{Oracle} : \wline{$\mathcal{O}\text{RReq}_{\text{HUser}}(uid, rid, aid_1, zk(aid_1), cert'_r)$}}}{%
					\textit{The User is honest, the RP and the IdP not necessarily} \\							
					\pcassert uid \in \text{HUser} \\ 
					\pcassert rid \in \text{CRP} \lor (rid \in \text{HRP} \land \text{Oracle has been called} \\ 
                    \hspace{4cm} \text{by } \mathcal{O}\text{RInit}_{\text{HUserRP}} \text{ or }\mathcal{O}\text{R}_{\text{HUserRPIdP}}) \\
					\pcassert \neg \text{HIdP} \lor (\text{HIdP} \land \text{Oracle has been called} \\
                    \hspace{4cm} \text{by } \mathcal{O}\text{RReq}_{\text{HUserIdP}} \text{ or }\mathcal{O}\text{R}_{\text{HUserRPIdP}}) \\
					\pcassert (uid, \cdot, \cdot, \cdot) \in \text{HUser}_{\text{Data}} \\
					\hspace{1.75cm} (\text{denoted } (uid, k_u, puid, \mathcal{M}_{\text{UserAcc}})) \\
					\pcassert (rid, \perp, \perp, \cdot) \in \mathcal{M}_{\text{UserAcc}} (\text{denoted } (rid, \perp, \perp, flag)) \\ %
					\pcassert flag =\text{RInitDone} \\ 
					\text{Denote } cert'_r = (cert_r, prid,zk(prid),\tau,ctx, \sigma_i) \\ 
                    \pcassert \text{Vf}(prid, zk(prid)) \\
					\pcassert \text{Vf}(pk_i, [(rid, prid,zk(prid),\tau,ctx), \sigma_i]) \\
					k_{a,2},(\tau, ctx, ppid, ppaid) \\
                    \hspace{1.75cm} \sample \text{RReq}_{\text{User}}(\tau, ctx, k_u, prid, aid_1, zk(aid_1)) \\
					flag' := \text{RReqDone with } k_{a,2} \\ 
                    \mathcal{M}'_{\text{UserAcc}} := \mathcal{M}_{\text{UserAcc}} \setminus \{(rid, \perp, \perp, flag)\} \\
                    \hspace{1.75cm} \cup \{(rid, prid, aid_1, flag')\} \\
					\text{HUser}_{\text{Data}} := \text{HUser}_{\text{Data}} \setminus \{(uid, k_u, puid, \mathcal{M}_{\text{UserAcc}})\} \\
                    \hspace{1.75cm} \cup \{(uid, k_u, puid, \mathcal{M}'_{\text{UserAcc}})\} \\
					\pcreturn (\tau, ctx, ppid, ppaid)
				}

				\procedure {\hdsize{\textit{Oracle} : \wline{$\mathcal{O}\text{RUpd}_{\text{HIdP}}(uid, \tau, ctx, ppid, ppaid)$}}}{%
					\textit{The IdP is honest, the User and the RP not necessarily} \\										
					\pcassert uid \in \text{CUser} \lor (uid \in \text{HUser} \land \text{Oracle has been called} \\
                    \hspace{4cm} \text{by } \mathcal{O}\text{RReq}_{\text{HUserIdP}} \text{ or } \mathcal{O}\text{R}_{\text{HUserRPIdP}}) \\
					\pcassert \text{HIdP} \\
					\mathcal{M}_{\text{UserPP}} \sample \text{RUpd}_{\text{IdP}}(\tau, ctx, uid, ppid, ppaid, \\
                    \hspace{4cm} \mathcal{M}_{\text{UserCtx}}, \mathcal{M}_{\text{User}}, \mathcal{M}_{\text{UserPP}}) \\
					\text{$[\tau, ctx, \widebar{puid},\widebar{ppid}, \widebar{ppaid}]_{i}$} \\
                    \hspace{1.75cm}\text{$\sample \text{RRes}_{\text{IdP}}(\tau, ctx, uid, ppid, ppaid, \mathcal{M}_{\text{User}})$} \\
					\pcreturn \text{$[\tau, ctx, \widebar{puid},\widebar{ppid}, \widebar{ppaid}]_{i}$}
				}

			\end{pcvstack}
				\pcsetargs{bodylinesep=1ex,width=0.25\textwidth,nodraft,codesize=\cdsize}%
			\begin{pcvstack}[space=0.5em]
				\procedure {\hdsize{\textit{Oracle} : \wline{$\mathcal{O}\text{RRes}_{\text{HUser}}(uid, rid, aid_1, [\tau, ctx, \widebar{puid},\widebar{ppid}, \widebar{ppaid}]_{i})$}}}{%
					\textit{The User is honest, the RP and the IdP not necessarily} \\							
					\pcassert uid \in \text{HUser};		
					\pcassert rid \in \text{CRP} \lor (rid \in \text{HRP} \\
					\hspace{1.75cm} \land \text{\Oracle has been called by } \mathcal{O}\text{RReq}_{\text{HUserRP}} \text{ or }\mathcal{O}\text{R}_{\text{HUserRPIdP}}) \\
					\pcassert (uid, \cdot, \cdot, \cdot) \in \text{HUser}_{\text{Data}} \\
					\hspace{1.75cm} (\text{denoted } (uid, k_u, puid, \mathcal{M}_{\text{UserAcc}})) \\
					\pcassert (rid, \cdot, aid_1, \cdot) \in \mathcal{M}_{\text{UserAcc}} (\text{denoted } (rid, prid, aid_1, flag)) \\
					\pcassert flag =\text{RReqDone with } \cdot (\text{denoted RReqDone with } k_{a,2})\\ 
					\text{$(aid_1, k_{a,2}, [\tau, ctx, \widebar{puid},\widebar{ppid}, \widebar{ppaid}]_{i})$} \\
                    \hspace{1.75cm}\text{$\sample \text{RRes}_{\text{User}}(aid_1, k_{a,2}, [\tau, ctx, \widebar{puid},\widebar{ppid}, \widebar{ppaid}]_{i})$} \\	
					flag' := \text{RResDone with } k_{a,2} \\ 
					\mathcal{M}'_{\text{UserAcc}} := \mathcal{M}_{\text{UserAcc}} \setminus \{(rid, prid, aid_1, flag)\} \\
                    \hspace{1.75cm} \cup \{(rid, prid, aid_1, flag')\} \\
					\text{HUser}_{\text{Data}} := \text{HUser}_{\text{Data}} \setminus \{(uid, k_u, puid, \mathcal{M}_{\text{UserAcc}})\} \\
                    \hspace{1.75cm} \cup \{(uid, k_u, puid, \mathcal{M}'_{\text{UserAcc}})\} \\
					\pcreturn (aid_1, k_{a,2} \text{$[\tau, ctx, \widebar{puid},\widebar{ppid}, \widebar{ppaid}]_{i}$})
				}

				\procedure {\hdsize{\textit{Oracle} : \wline{$\mathcal{O}\text{RUpd}_{\text{HRP}}(rid, aid_1, k_{a,2}, \text{$[\tau, ctx, \widebar{puid},\widebar{ppid}, \widebar{ppaid}]_{i}$})$}}}{%
					\textit{The RP is honest, the User and the IdP not necessarily} \\	
					\pcassert rid \in \text{HRP} \\
					\pcassert (rid, \cdot, \cdot, \cdot, \cdot, \cdot) \in \text{HRP}_{\text{Data}} \\
                    \hspace{1.75cm} (\text{denoted } (rid, k_r, prid, \mathcal{M}_{\text{tmpAcc}}, \mathcal{M}_{\text{Acc}}, cert_r')) \\
					\pcassert (aid_1, \cdot) \in \mathcal{M}_{\text{tmpAcc}} \\ 
					\mathcal{M}'_{\text{tmpAcc}}, \mathcal{M}'_{\text{Acc}} \sample \text{RUpd}_{\text{RP}} (\tau_r, ctx_r, k_r, aid_1, k_{a,2}, \\
                    \hspace{1.75cm}[\tau, ctx, \widebar{puid}, \widebar{ppid}, \widebar{ppaid}]_{i}, \mathcal{M}_{\text{tmpAcc}}, \mathcal{M}_{\text{Acc}}) \\			
					\text{HRP}_{\text{Data}} := \text{HRP}_{\text{Data}} \setminus \{(rid, k_r, prid, \mathcal{M}_{\text{tmpAcc}}, \mathcal{M}_{\text{Acc}}, cert_r'))\}  \\
					\hspace{1.75cm} \cup \{(rid, k_r, prid, \mathcal{M}'_{\text{tmpAcc}}, \mathcal{M}'_{\text{Acc}}, cert_r'))\} \\
					\pcreturn \text{OK}
				}

				\procedure {\hdsize{\textit{Oracle} : \wline{$\mathcal{O}\text{RFin}_{\text{HUser}}(uid, rid, aid_1)$}}}{%
					\textit{The User is honest, the RP and the IdP not necessarily} \\							
					\pcassert uid \in \text{HUser} \\	
					\pcassert rid \in \text{CRP} \lor (rid \in \text{HRP} \land \text{Oracle has been called } \\
                    \hspace{1.75cm} \text{ by } \mathcal{O}\text{RRes}_{\text{HUserRP}} \text{ or }\mathcal{O}\text{R}_{\text{HUserRPIdP}}) \\
					\pcassert (uid, \cdot, \cdot, \cdot) \in \text{HUser}_{\text{Data}} (\text{denoted } (uid, k_u, puid, \mathcal{M}_{\text{UserAcc}})) \\
					\pcassert (rid, \cdot, aid_1, \cdot) \in \mathcal{M}_{\text{UserAcc}} (\text{denoted } (rid, prid, aid_1, flag)) \\
					\pcassert flag =\text{RResDone with } \cdot (\text{denoted RResDone with } k_{a,2})\\ 
					flag' := \text{RFinDone} \\ 
					\mathcal{M}'_{\text{UserAcc}} := \mathcal{M}_{\text{UserAcc}} \setminus \{(rid, prid, aid_1, flag)\} \\
                    \hspace{1.75cm} \cup \{(rid, prid, aid, flag')\} \\
					\text{HUser}_{\text{Data}} := \text{HUser}_{\text{Data}} \setminus \{(uid, k_u, puid, \mathcal{M}_{\text{UserAcc}})\} \\
                    \hspace{1.75cm} \cup \{(uid, k_u, puid, \mathcal{M}'_{\text{UserAcc}})\} \\
					\pcreturn 
				}

				\procedure {\hdsize{\textit{Oracle} : \wline{$\mathcal{O}\text{RRem}_{\text{HUser}}(uid)$}}}{%
					\textit{The User is honest, the RP and the IdP not necessarily} \\							
					\pcassert uid \in \text{HUser} \\	
					\pcassert (uid, \cdot, \cdot, \cdot) \in \text{HUser}_{\text{Data}} (\text{denoted } (uid, k_u, puid, \mathcal{M}_{\text{UserAcc}})) \\
					\mathcal{M}'_{\text{UserAcc}} := \mathcal{M}_{\text{UserAcc}} \\
					\pcfor (\cdot, \cdot, \cdot) \in \mathcal{M}_{\text{UserAcc}} (\text{denoted } (rid, prid, aid, flag)) \colon \\
					\hspace{0.5cm} \pcif flag = \text{RInitDone} \lor flag = \text{RReqDone} \lor flag = \text{RResDone}\colon \\
					\hspace{1cm} \mathcal{M}'_{\text{UserAcc}} := \mathcal{M}'_{\text{UserAcc}} \setminus \{(rid, prid, aid, flag)\} \\
					\text{HUser}_{\text{Data}} := \text{HUser}_{\text{Data}} \setminus \{(uid, k_u, puid, \mathcal{M}_{\text{UserAcc}})\} \\
                    \hspace{1.75cm} \cup \{(uid, k_u, puid, \mathcal{M}'_{\text{UserAcc}})\} \\
					\pcreturn
				}
			\end{pcvstack}
		\end{pchstack}
	\end{minipage}%
}
\caption{\centering Detailed single-party oracle construction of UPPIT covering registration.}
\label{fig:oracle_registration_single_party}
\end{figure*}
\begin{figure*}
	\resizebox{0.95725\textwidth}{!}{%
		\begin{minipage}[c]{\textwidth}
			\begin{pchstack}[center,boxed,space=1.5em] %
            \pcsetargs{bodylinesep=1ex,width=0.25\textwidth,nodraft,codesize=\cdsize}%
            \begin{pcvstack}[space=0.5em]

                \procedure {\hdsize{\textit{Oracle} : \wline{$\mathcal{O}\text{RRem}_{\text{HRP}}(rid)$}}}{%
					\textit{The RP is honest, the User and the IdP not necessarily} \\				
					\pcassert rid \in \text{HRP} \\
					\pcassert (rid, \cdot, \cdot, \cdot, \cdot, \cdot) \in \text{HRP}_{\text{Data}} \\
                    \hspace{1.75cm}(\text{denoted } (rid, k_r, prid, \mathcal{M}_{\text{tmpAcc}}, \mathcal{M}_{\text{Acc}}, cert_r')) \\
					\pcassert \mathcal{M}_{\text{tmpAcc}} \neq \perp; \pcassert \mathcal{M}_{\text{Acc}} \neq \perp ;
					\mathcal{M}'_{\text{tmpAcc}} := \emptyset \\
					\text{HRP}_{\text{Data}} := \text{HRP}_{\text{Data}} \setminus \{(rid, k_r, prid, \mathcal{M}_{\text{tmpAcc}}, \mathcal{M}_{\text{Acc}}, cert_r'))\}  \\
					\hspace{1.75cm} \cup \{(rid, k_r, prid, \mathcal{M}'_{\text{tmpAcc}}, \mathcal{M}_{\text{Acc}}, cert_r'))\} \\
					\pcreturn 
				}

				\procedure {\hdsize{\textit{Oracle} : \wline{$\mathcal{O}\text{RInit}_{\text{HUserRP}}(uid, rid)$}}}{%
					\textit{Both the User and the RP are honest, the IdP not necessarily} \\							
					\pcassert uid \in \text{HUser}; \pcassert rid \in \text{HRP} \\
					\pcassert \neg \text{HIdP} \lor (\text{HIdP} \\
					\hspace{1.75cm} \land\text{Oracle has been called by } \mathcal{O}\text{R}_{\text{HUserRPIdP}})\\
					\pcassert (rid, \cdot, \cdot, \cdot, \cdot, \cdot) \in \text{HRP}_{\text{Data}} \\ 
                    \hspace{1.75cm}(\text{denoted } (rid, k_r, prid, \mathcal{M}_{\text{tmpAcc}}, \mathcal{M}_{\text{Acc}}, cert_r')) \\	
					\mathcal{O}\text{RInit}_{\text{HUser}}(uid, rid); (aid_1, zk(aid_1)) \sample \mathcal{O}\text{RtmpUpd}_{\text{HRP}}(uid, rid) \\				
					(\tau, ctx, ppid, ppaid) \sample \mathcal{O}\text{RReq}_{\text{HUser}}(uid, rid, aid_1, zk(aid_1), cert'_r) \\
					\pcreturn (\tau, ctx, ppid, ppaid)
				}

				\procedure {\hdsize{\textit{Oracle} : \wline{$\mathcal{O}\text{RReq}_{\text{HUserIdP}}(uid, rid, aid_1, zk(aid_1), cert'_r)$}}}{%
					\textit{Both the User and the IdP are honest, the RP not necessarily} \\							
					\pcassert uid \in \text{HUser}; \pcassert \text{HIdP} \\
					\pcassert rid \in \text{CRP} \lor (rid \in \text{HRP} \\
					\hspace{1.75cm} \land \text{Oracle has been called by } \mathcal{O}\text{R}_{\text{HUserRPIdP}}) \\	
					(k_{a,2},(\tau, ctx, ppid, ppaid)) \sample \mathcal{O}\text{RReq}_{\text{HUser}}(uid, rid, aid_1, cert'_r) \\
					\text{$[\tau, ctx, \widebar{puid},\widebar{ppid}, \widebar{ppaid}]_{i}$} \\
                    \hspace{1.75cm} \sample \mathcal{O}\text{RUpd}_{\text{HIdP}}(uid, rid, \tau, ctx, ppid, ppaid) \\
					(aid_1, k_{a,2}, [\tau, ctx, \widebar{puid},\widebar{ppid}, \widebar{ppaid}]_{i}) \sample \mathcal{O}\text{RRes}_{\text{HUser}}(uid, rid,  \\
					\hspace{3.75cm} aid_1, k_{a,2},[\tau, ctx, \widebar{puid},\widebar{ppid}, \widebar{ppaid}]_{i}) \\
					\pcreturn (aid_1, k_{a,2}, [\tau, ctx, \widebar{puid},\widebar{ppid}, \widebar{ppaid}]_{i})
				}

                \end{pcvstack}
				\pcsetargs{bodylinesep=1ex,width=0.25\textwidth,nodraft,codesize=\cdsize}%
                \begin{pcvstack}[space=0.5em]

				\procedure {\hdsize{\textit{Oracle} : \wline{$\mathcal{O}\text{RRes}_{\text{HUserRP}}(uid, rid, aid_1, \\
                \text{ \hspace{4cm} $[\tau, ctx, \widebar{puid},\widebar{ppid}, \widebar{ppaid}]_{i})$}$}}}{%
					\textit{Both User and RP are honest, the IdP not necessarily} \\							
					\pcassert uid \in \text{HUser}; \pcassert rid \in \text{HRP} \\
					\pcassert \neg \text{HIdP} \lor (\text{HIdP} \\
					\hspace{1.75cm} \land\text{Oracle has been called by } \mathcal{O}\text{R}_{\text{HUserRPIdP}})\\
					(aid_1, k_{a,2}, \text{$[\tau, ctx, \widebar{puid},\widebar{ppid}, \widebar{ppaid}]_{i}$}) \sample \mathcal{O}\text{RRes}_{\text{HUser}}(uid, rid, \\
					\hspace{4cm}  aid_1, [\tau, ctx, \widebar{puid},\widebar{ppid}, \widebar{ppaid}]_{i}) \\
					\mathcal{O}\text{RUpd}_{\text{HRP}}(uid, rid, aid_1, k_{a,2}, \text{$[\tau, ctx, \widebar{puid},\widebar{ppid}, \widebar{ppaid}]_{i}$}) \\
					\mathcal{O}\text{RFin}_{\text{HUser}}(uid, rid, aid_1) \\
					\pcreturn
				}

				\procedure {\hdsize{\textit{Oracle} : \wline{$\mathcal{O}\text{R}_{\text{HUserRPIdP}}(uid, rid)$}}}{%
					\textit{All the User, the RP and the IdP are honest} \\					
					\pcassert uid \in \text{HUser}; \pcassert rid \in \text{HRP}; \pcassert \text{HIdP} \\
					\mathcal{O}\text{RInit}_{\text{HUser}}(uid, rid); (aid_1,zk(aid_1)) \\
                    \hspace{1.75cm} \sample \mathcal{O}\text{RtmpUpd{\&}Req}_{\text{HUserRP}}(rid)\\
					\pcassert (rid, \cdot, \cdot, \cdot, \cdot, \cdot) \in \text{HRP}_{\text{Data}} \\
                    \hspace{1.75cm} (\text{denoted } (rid, k_r, prid, \mathcal{M}_{\text{tmpAcc}}, \mathcal{M}_{\text{Acc}}, cert_r')) \\	
                    (aid_1, k_{a,2}, [\tau, ctx, \widebar{puid},\widebar{ppid}, \widebar{ppaid}]_{i}) \\
                    \hspace{1.75cm} \sample \mathcal{O}\text{RReq}_{\text{HUserIdP}}(uid, rid, aid_1, cert'_r)  \\
					\mathcal{O}\text{RUpd}_{\text{HRP}}(rid, aid_1, k_{a,2}, \text{$[\tau, ctx, \widebar{puid},\widebar{ppid}, \widebar{ppaid}]_{i}$}) \\
					\mathcal{O}\text{RFin}_{\text{HUser}}(uid, rid, aid_1) \\
					\pcreturn
				}

			\end{pcvstack}
		\end{pchstack}
	\end{minipage}%
}
\caption{\centering Detailed single oracle construction of UPPIT covering removal of incompletly registered accounts and multi-party oracle construction\newline of UPPIT covering registration.}
\label{fig:oracle_registration_deletion}
\end{figure*}
\begin{figure*}
	\resizebox{0.95725\textwidth}{!}{%
		\begin{minipage}[c]{\textwidth}
			\begin{pchstack}[center,boxed,space=1.5em] %
            \pcsetargs{bodylinesep=1ex,width=0.25\textwidth,nodraft,codesize=\cdsize}%
            \begin{pcvstack}[space=0.5em]

				\procedure {\hdsize{\textit{Oracle} : \wline{$\mathcal{O}\text{SInit}_{\text{HUser}}(uid, rid, aid)$}}}{%
					\textit{The User is honest, the RP and the IdP not necessarily} \\
					\pcassert uid \in \text{HUser} \\
					\pcassert rid \in \text{CRP} \lor (rid \in \text{HRP} \\
					\hspace{2cm} \land \text{\Oracle has been called by } \mathcal{O}\text{SInit}_{\text{HUserRP}} \text{ or }\mathcal{O}\text{S}_{\text{HUserRPIdP}}) \\
					\pcassert (uid, \cdot, \cdot, \cdot) \in \text{HUser}_{\text{Data}} \\
					\hspace{2cm} (\text{denoted } (uid, k_u, puid, \mathcal{M}_{\text{UserAcc}})) \\
					\pcassert (rid, \cdot, aid, \cdot) \in \mathcal{M}_{\text{UserAcc}} (\text{denoted } (rid, prid, aid, flag)) \\ %
					\pcassert flag \neq \text{RInitDone}; \pcassert flag \neq \text{RReqDone} \\
                    \pcassert flag \neq \text{RResDone} \\ 
                    flag \neq \text{HInitDone}; flag \neq \text{HReqDone} \\
					aid \sample \text{SInit}_{\text{User}}(aid) \\
					flag':= \text{SInitDone} \\
					\mathcal{M}'_{\text{UserAcc}} := \mathcal{M}_{\text{UserAcc}} \setminus \{(rid, prid, aid, flag)\} \\
                    \hspace{2cm} \cup \{(rid, prid, aid, flag')\} \\
					\text{HUser}_{\text{Data}} := \text{HUser}_{\text{Data}} \setminus \{(uid, k_u, puid, \mathcal{M}_{\text{UserAcc}})\} \\
                    \hspace{2cm} \cup \{(uid, k_u, puid, \mathcal{M}'_{\text{UserAcc}})\} \\
					\pcreturn aid
				}

				\procedure {\hdsize{\textit{Oracle} : \wline{$\mathcal{O}\text{SUpd}_{\text{HRP}}(rid, aid)$}}}{%
					\textit{The RP is honest, the User and the IdP not necessarily} \\
					\pcassert rid \in \text{HRP} \\
					\pcassert (rid, \cdot, \cdot, \cdot, \cdot, \cdot) \in \text{HRP}_{\text{Data}} \cup \text{HRP}_{\text{Data}}^{\text{Grace period}} \\
                    \hspace{2cm} (\text{denoted } (rid, k_r, prid, \mathcal{M}_{\text{tmpAcc}}, \mathcal{M}_{\text{Acc}}, cert_r')) \\
					\pcassert \mathcal{M}_{\text{tmpAcc}} \neq \perp; \pcassert \mathcal{M}_{\text{Acc}} \neq \perp \\ %
					\mathcal{M}'_{\text{Acc}} \sample \text{SUpd}_{\text{RP}}(aid, \mathcal{M}_{\text{Acc}}) \\
					\text{HRP}_{\text{Data}} := \text{HRP}_{\text{Data}} \setminus \{(rid, k_r, prid, \mathcal{M}_{\text{tmpAcc}}, \mathcal{M}_{\text{Acc}}, cert_r'))\}  \\
					\hspace{2cm} \cup \{(rid, k_r, prid, \mathcal{M}_{\text{tmpAcc}}, \mathcal{M}'_{\text{Acc}}, cert_r'))\} \\
					(sid, zk(sid)) \sample \text{SReq}_{\text{RP}}(aid, \mathcal{M}'_{\text{Acc}}) \\ \pcreturn (sid, zk(sid))
				}

				\procedure {\hdsize{\textit{Oracle} : \wline{$\mathcal{O}\text{SReq}_{\text{HUser}}(uid, rid, aid, sid, zk(sid))$}}}{%
					\textit{The User is honest, the RP and the IdP not necessarily} \\						
					\pcassert uid \in \text{HUser} \\
					\pcassert rid \in \text{CRP} \lor (rid \in \text{HRP} \\
					\hspace{2cm} \land \text{\Oracle has been called by } \mathcal{O}\text{SInit}_{\text{HUserRP}} \text{ or }\mathcal{O}\text{S}_{\text{HUserRPIdP}}) \\
					\pcassert (uid, \cdot, \cdot, \cdot) \in \text{HUser}_{\text{Data}} \\
					\hspace{2cm} (\text{denoted } (uid, k_u, puid, \mathcal{M}_{\text{UserAcc}})) \\
					\pcassert (rid, \cdot, aid, \cdot) \in \mathcal{M}_{\text{UserAcc}} (\text{denoted } (rid, prid, aid, flag)) \\ %
					\pcassert flag = \text{SInitDone} \\
					ppid, ppaid, ppsid \sample \text{SReq}_{\text{User}}(k_u, prid, aid, sid, zk(sid)) \\		
					flag':= (\text{SReqDone}, sid) \\
					\mathcal{M}'_{\text{UserAcc}} := \mathcal{M}_{\text{UserAcc}} \setminus \{(rid, prid, aid, flag)\} \\
                    \hspace{2cm} \cup \{(rid, prid, aid, flag')\} \\
					\text{HUser}_{\text{Data}} := \text{HUser}_{\text{Data}} \setminus \{(uid, k_u, puid, \mathcal{M}_{\text{UserAcc}})\} \\
                    \hspace{2cm} \cup \{(uid, k_u, puid, \mathcal{M}'_{\text{UserAcc}})\} \\
					\pcreturn (ppid, ppaid, ppsid)
				}

			\end{pcvstack}
				\pcsetargs{bodylinesep=1ex,width=0.25\textwidth,nodraft,codesize=\cdsize}%
			\begin{pcvstack}[space=0.5em]

				\procedure {\hdsize{\textit{Oracle} : \wline{$\mathcal{O}\text{SRes}_{\text{HIdP}}(uid, ppid, ppaid, ppsid)$}}}{%
					\textit{The IdP is honest, the User and the RP not necessarily} \\							
					\pcassert uid \in \text{CUser} \lor (uid \in \text{HUser} \land \text{Oracle has been called} \\
                    \hspace{4cm} \text{by } \mathcal{O}\text{SReq}_{\text{HUserIdP}} \text{ or } \mathcal{O}\text{S}_{\text{HUserRPIdP}})  \\
					\pcassert \text{HIdP} \\
					\text{$[\widebar{puid},\widebar{ppid}, \widebar{ppaid}, \widebar{ppsid}]_{i}$} \\
                    \hspace{2cm} \text{$\sample \text{SRes}_{\text{IdP}}(uid, ppid, ppaid, ppsid, \mathcal{M}_{\text{User}}, \mathcal{M}_{\text{UserPP}})$} \\
					\pcreturn \text{$[\widebar{puid},\widebar{ppid}, \widebar{ppaid}, \widebar{ppsid}]_{i}$}
				}

				\procedure {\hdsize{\textit{Oracle} : \wline{$\mathcal{O}\text{SRes}_{\text{HUser}}(uid, rid, aid, \text{$[\widebar{puid},\widebar{ppid}, \widebar{ppaid}, \widebar{ppsid}]_{i}$})$}}}{%
					\textit{The User is honest, the RP and the IdP not necessarily} \\						
					\pcassert uid \in \text{HUser};		
					\pcassert rid \in \text{CRP} \lor (rid \in \text{HRP} \\
					\hspace{2cm} \land \text{\Oracle has been called by } \mathcal{O}\text{SRes}_{\text{HUserRP}} \text{ or }\mathcal{O}\text{S}_{\text{HUserRPIdP}}) \\
					\pcassert \neg \text{HIdP} \lor (\text{HIdP} \\
					\hspace{2cm} \land \text{\Oracle has been called by } \mathcal{O}\text{SRes}_{\text{HUserIdP}} \text{ or }\mathcal{O}\text{S}_{\text{HUserRPIdP}}) \\
					\pcassert (uid, \cdot, \cdot, \cdot) \in \text{HUser}_{\text{Data}} \\
					\hspace{2cm} (\text{denoted } (uid, k_u, puid, \mathcal{M}_{\text{UserAcc}})) \\
					\pcassert (rid, \cdot, aid, \cdot) \in \mathcal{M}_{\text{UserAcc}} (\text{denoted } (rid, prid, aid, flag)) \\
					\pcassert flag =(\text{SReqDone}, \cdot) \\ 
					\text{$(aid, [\widebar{puid},\widebar{ppid}, \widebar{ppaid}, \widebar{ppsid}]_{i})$} \\
                    \text{$\hspace{2cm} \sample \text{SRes}_{\text{User}}(aid, [\widebar{puid},\widebar{ppid}, \widebar{ppaid}, \widebar{ppsid}]_{i})$} \\
					flag' := \text{SResDone} \\ 
					\mathcal{M}'_{\text{UserAcc}} := \mathcal{M}_{\text{UserAcc}} \setminus \{(rid, prid, aid, flag)\} \\
                    \hspace{2cm} \cup \{(rid, prid, aid, flag')\} \\
					\text{HUser}_{\text{Data}} := \text{HUser}_{\text{Data}} \setminus \{(uid, k_u, puid, \mathcal{M}_{\text{UserAcc}})\} \\
                    \hspace{2cm} \cup \{(uid, k_u, puid, \mathcal{M}'_{\text{UserAcc}})\} \\
					\pcreturn (aid, \text{$[\widebar{puid},\widebar{ppid}, \widebar{ppaid}, \widebar{ppsid}]_{i}$})
				}
		
				\procedure {\hdsize{\textit{Oracle} : \wline{$\mathcal{O}\text{SVf}_{\text{HRP}}(rid, aid, \text{$[\widebar{puid},\widebar{ppid}, \widebar{ppaid}, \widebar{ppsid}]_{i}$})$}}}{%
					\textit{The RP is honest, the User and the IdP not necessarily} \\	
					\pcassert rid \in \text{HRP} \\
					\pcassert (rid, \cdot, \cdot, \cdot, \cdot, \cdot) \in \text{HRP}_{\text{Data}}\cup \text{HRP}_{\text{Data}}^{\text{Grace period}} \\
                    \hspace{2cm}(\text{denoted } (rid, k_r, prid, \mathcal{M}_{\text{tmpAcc}}, \mathcal{M}_{\text{Acc}}, cert_r')) \\
					0/1 \sample \text{SVf}_{\text{RP}} (k_r, aid, [\widebar{puid}, \widebar{ppid}, \widebar{ppaid}, \widebar{ppsid}]_{i}, \mathcal{M}_{\text{Acc}}) \\
					\pcreturn \text{OK?}
				}

				\procedure {\hdsize{\textit{Oracle} : \wline{$\mathcal{O}\text{SFin}_{\text{HUser}}(uid, rid, aid)$}}}{%
					\textit{Both User and IdP are honest, the RP not necessarily} \\						
					\pcassert uid \in \text{HUser} \\ 
					\pcassert rid \in \text{CRP} \lor (rid \in \text{HRP} \land \text{Oracle has been called} \\
                    \hspace{2cm} \text{by } \mathcal{O}\text{SRes}_{\text{HUserRP}} \text{ or }\mathcal{O}\text{S}_{\text{HUserRPIdP}}) \\	
					\pcassert \exists(uid, \cdot, \cdot, \cdot) \in \text{HUser}_{\text{Data}} (\text{denoted } (uid, k_u, puid, \mathcal{M}_{\text{UserAcc}}) \colon \\
					\hspace{2cm} (aid, \cdot) \in \mathcal{M}_{\text{UserAcc}} \\
					\pcassert flag =\text{SResDone} \\ 
					flag' := \text{RFinDone} \\ 
					\mathcal{M}'_{\text{UserAcc}} := \mathcal{M}_{\text{UserAcc}} \setminus \{(rid, prid, aid, flag)\} \\
                    \hspace{2cm} \cup \{(rid, prid, aid, flag')\} \\
					\text{HUser}_{\text{Data}} := \text{HUser}_{\text{Data}} \setminus \{(uid, k_u, puid, \mathcal{M}_{\text{UserAcc}})\} \\
                    \hspace{2cm} \cup \{(uid, k_u, puid, \mathcal{M}'_{\text{UserAcc}})\} \\
					\pcreturn
				}
				
			\end{pcvstack}
		\end{pchstack}
	\end{minipage}%
}
\caption{\centering Detailed single-party oracle construction of UPPIT covering SSO.}
\label{fig:oracle_SSO}
\end{figure*}
\begin{figure*}
	\resizebox{0.95725\textwidth}{!}{%
		\begin{minipage}[c]{\textwidth}
			\begin{pchstack}[center,boxed,space=1.5em] %
            \pcsetargs{bodylinesep=1ex,width=0.25\textwidth,nodraft,codesize=\cdsize}%
            \begin{pcvstack}[space=0.5em]

            	\procedure {\hdsize{\textit{Oracle} : \wline{$\mathcal{O}\text{SInit}_{\text{HUserRP}}(uid, rid, aid)$}}}{%
					\textit{Both the User and the RP are honest, the IdP not necessarily} \\							
					\pcassert uid \in \text{HUser}; \pcassert rid \in \text{HRP} \\
					\pcassert \neg \text{HIdP} \lor (\text{HIdP} \\
					\hspace{1.75cm} \land\text{Oracle has been called by } \mathcal{O}\text{S}_{\text{HUserRPIdP}})\\
					\pcassert (rid, \cdot, \cdot, \cdot, \cdot, \cdot) \in \text{HRP}_{\text{Data}} \\
                    \hspace{1.75cm} (\text{denoted } (rid, k_r, prid, \mathcal{M}_{\text{tmpAcc}}, \mathcal{M}_{\text{Acc}}, cert_r')) \\	
					aid \sample \mathcal{O}\text{SInit}_{\text{HUser}}(uid, rid, aid) \\ 
                    sid, zk(sid) \sample \mathcal{O}\text{SUpd}_{\text{HRP}}(uid, rid, aid) \\		
					(ppid, ppaid, ppsid) \sample \mathcal{O}\text{SReq}_{\text{HUser}}(uid, rid, aid, sid, zk(sid)) \\
					\pcreturn (ppid, ppaid, ppsid)
				}

				\procedure {\hdsize{\textit{Oracle} : \wline{$\mathcal{O}\text{SReq}_{\text{HUserIdP}}(uid, rid, aid, sid, zk(sid))$}}}{%
					\textit{Both the User and the IdP are honest, the RP not necessarily} \\							
					\pcassert uid \in \text{HUser}; \pcassert \text{HIdP} \\
					\pcassert rid \in \text{CRP} \lor (rid \in \text{HRP} \\
					\hspace{1.75cm} \land \text{Oracle has been called by } \mathcal{O}\text{S}_{\text{HUserRPIdP}}) \\	
					(ppid, ppaid, ppsid) \sample \mathcal{O}\text{SReq}_{\text{HUser}}(uid, rid, aid, sid, zk(sid)) \\
					\text{$[\widebar{puid},\widebar{ppid}, \widebar{ppaid}, \widebar{ppsid}]_{i}$} \\
                    \text{$\hspace{1.75cm} \sample \mathcal{O}\text{SRes}_{\text{HIdP}}(uid, rid, ppid, ppaid, ppsid)$} \\
					\text{$(aid, [\widebar{puid},\widebar{ppid}, \widebar{ppaid}, \widebar{ppsid}]_{i})$} \\
					\hspace{1.75cm} \sample \mathcal{O}\text{SRes}_{\text{User}}(uid, rid, aid,\\
                    \hspace{4.5cm}[\widebar{puid},\widebar{ppid}, \widebar{ppaid}, \widebar{ppsid}]_{i}) \\
					\pcreturn (aid, \text{$[\widebar{puid},\widebar{ppid}, \widebar{ppaid}, \widebar{ppsid}]_{i}$})
				}

			\end{pcvstack}
				\pcsetargs{bodylinesep=1ex,width=0.25\textwidth,nodraft,codesize=\cdsize}%
			\begin{pcvstack}[space=0.5em]
				\procedure {\hdsize{\textit{Oracle} : \wline{$\mathcal{O}\text{SRes}_{\text{HUserRP}}(uid, rid, aid, \text{$[\widebar{puid},\widebar{ppid}, \widebar{ppaid}, \widebar{ppsid}]_{i})$}$}}}{%
					\textit{Both User and RP are honest, the IdP not necessarily} \\							
					\pcassert uid \in \text{HUser}; \pcassert rid \in \text{HRP} \\
					\pcassert \neg \text{HIdP} \lor (\text{HIdP} \\
					\hspace{1.75cm} \land\text{Oracle has been called by } \mathcal{O}\text{S}_{\text{HUserRPIdP}})\\
					(aid, \text{$[\widebar{puid},\widebar{ppid}, \widebar{ppaid}, \widebar{ppsid}]_{i}$}) \\
					\hspace{1.75cm} \sample \mathcal{O}\text{SRes}_{\text{HUser}}(uid, rid, aid, \\
                    \hspace{4.5cm}[\widebar{puid},\widebar{ppid}, \widebar{ppaid}, \widebar{ppsid}]_{i}) \\
					\mathcal{O}\text{SVf}_{\text{HRP}}(uid, rid, aid, \text{$[\widebar{puid},\widebar{ppid}, \widebar{ppaid}, \widebar{ppsid}]_{i}$}) \\
					\mathcal{O}\text{SFin}_{\text{HUser}}(uid, rid, aid);
					\pcreturn
				}

				\procedure {\hdsize{\textit{Oracle} : \wline{$\mathcal{O}\text{S}_{\text{HUserRPIdP}}(uid, rid, aid)$}}}{%
					\textit{All the User, the RP and the IdP are honest} \\					
					\pcassert uid \in \text{HUser}; \pcassert rid \in \text{HRP}; \pcassert \text{HIdP} \\
					(ppid, ppaid, ppsid) \sample \mathcal{O}\text{SInit}_{\text{HUserRP}}(uid, rid, aid) \\
					\text{$[\widebar{puid},\widebar{ppid}, \widebar{ppaid}, \widebar{ppsid}]_{i}$} \\
                    \hspace{1.75cm}\sample \mathcal{O}\text{SRes}_{\text{HIdP}}(uid, rid, ppid, ppaid, ppsid) \\
					\mathcal{O}\text{SRes}_{\text{HUserRP}}(uid, rid, aid, \text{$[\widebar{puid},\widebar{ppid}, \widebar{ppaid}, \widebar{ppsid}]_{i})$} \\
					\pcreturn
				}
			\end{pcvstack}
		\end{pchstack}
	\end{minipage}%
}
\caption{\centering Detailed multi-party oracle construction of UPPIT covering SSO.}
\label{fig:oracle_SSO2}
\end{figure*}
\begin{figure*}  
	\resizebox{0.95725\textwidth}{!}{%
		\begin{minipage}[c]{\textwidth}
			\begin{pchstack}[center, boxed, space=1.5em] %
				\pcsetargs{bodylinesep=1ex,width=0.25\textwidth,nodraft,codesize=\cdsize}%
			\begin{pcvstack}[space=0.5em]

				\procedure {\hdsize{\textit{Oracle} : \wline{$\mathcal{O}\text{DUpd}_{\text{HIdP}}(uid, ppid, ppaid, ppsid)$}}}{%
					\textit{The IdP is honest, the User and the RP not necessarily} \\					
					\pcassert uid \in \text{CUser} \lor (uid \in \text{HUser} \land \text{Oracle has been called} \\
                    \hspace{4cm} \text{by } \mathcal{O}\text{DReq}_{\text{HUserIdP}} \text{ or } \mathcal{O}\text{D}_{\text{HUserRPIdP}})  \\
					\pcassert \text{HIdP} \\
					\mathcal{M}_{\text{UserPP}} \sample \text{DUpd}_{\text{IdP}}(uid, rid, ppid, ppaid, ppsid, \mathcal{M}_{\text{User}}, \mathcal{M}_{\text{UserPP}}) \\
					\text{$[\widebar{puid},\widebar{ppid}, \widebar{ppaid}, \widebar{ppsid}, \widetilde{puid}]_{i}$} \\
					\hspace{1.75cm}\sample \text{$\text{DRes}_{\text{IdP}}(uid, rid, ppid, ppaid, ppsid,$} \\
                    \hspace{6.cm} \mathcal{M}_{\text{User}}, \mathcal{M}_{\text{UserPP}}) \\
					\pcreturn \text{$[\widebar{puid},\widebar{ppid}, \widebar{ppaid}, \widebar{ppsid}, \widetilde{puid}]_{i}$}
				}

				\procedure {\hdsize{\textit{Oracle} : \wline{$\mathcal{O}\text{DRes}_{\text{HUser}}(uid, rid, aid, \\
                \text{\hspace{3.5cm} $[\widebar{puid},\widebar{ppid}, \widebar{ppaid}, \widebar{ppsid}, \widetilde{puid}]_{i}$})$}}}{%
					\textit{The User is honest, the RP and the IdP not necessarily} \\						
					\pcassert uid \in \text{HUser};		
					\pcassert rid \in \text{CRP} \lor (rid \in \text{HRP} \\
					\hspace{1.75cm} \land \text{\Oracle has been called by } \mathcal{O}\text{DRes}_{\text{HUserRP}} \text{ or }\mathcal{O}\text{D}_{\text{HUserRPIdP}}) \\
					\pcassert \neg \text{HIdP} \lor (\text{HIdP} \\
					\hspace{1.75cm} \land \text{\Oracle has been called by } \mathcal{O}\text{DRes}_{\text{HUserIdP}} \text{ or }\mathcal{O}\text{D}_{\text{HUserRPIdP}}) \\
					\pcassert (uid, \cdot, \cdot, \cdot) \in \text{HUser}_{\text{Data}} \\
					\hspace{1.75cm} (\text{denoted } (uid, k_u, puid, \mathcal{M}_{\text{UserAcc}})) \\
					\pcassert (rid, \cdot, aid, \cdot) \in \mathcal{M}_{\text{UserAcc}} (\text{denoted } (rid, prid, aid, flag)) \\
					\pcassert flag =(\text{SReqDone},\cdot) (\text{denoted } (\text{SReqDone},sid))  \\ 
					\text{$(aid, [\widebar{puid},\widebar{ppid}, \widebar{ppaid}, \widebar{ppsid}, \widetilde{puid}]_{i})$} \\
					\hspace{1.75cm}\sample \text{$\text{DRes}_{\text{User}}(aid, [\widebar{puid},\widebar{ppid}, \widebar{ppaid}, \widebar{ppsid}, \widetilde{puid}]_{i})$} \\
					flag' := (\text{DResDone},sid) \\
					\mathcal{M}'_{\text{UserAcc}} := \mathcal{M}_{\text{UserAcc}} \setminus \{(rid, prid, aid, flag)\} \\
                    \hspace{1.75cm} \cup \{(rid, prid, aid, flag')\} \\
					\text{HUser}_{\text{Data}} := \text{HUser}_{\text{Data}} \setminus \{(uid, k_u, puid, \mathcal{M}_{\text{UserAcc}})\} \\
                    \hspace{1.75cm} \cup \{(uid, k_u, puid, \mathcal{M}'_{\text{UserAcc}})\} \\
					\pcreturn \text{$(aid, [\widebar{puid},\widebar{ppid}, \widebar{ppaid}, \widebar{ppsid}, \widetilde{puid}]_{i})$}
				}

				\procedure {\hdsize{\textit{Oracle} : \wline{$\mathcal{O}\text{DUpd}_{\text{HRP}}(rid, aid, [\widebar{puid},\widebar{ppid}, \widebar{ppaid}, \widebar{ppsid}, \widetilde{puid}]_{i})$}}}{%
					\textit{The RP is honest, the User and the IdP not necessarily} \\
					\pcassert rid \in \text{HRP} \\
					\pcassert (rid, \cdot, \cdot, \cdot, \cdot, \cdot) \in \text{HRP}_{\text{Data}} \\
                    \hspace{1.75cm} (\text{denoted } (rid, k_r, prid, \mathcal{M}_{\text{tmpAcc}}, \mathcal{M}_{\text{Acc}}, cert_r')) \\
					\mathcal{M}'_{\text{Acc}} \sample \text{DUpd}_{\text{RP}}(aid, [\widebar{puid},\widebar{ppid}, \widebar{ppaid}, \widebar{ppsid}, \widetilde{puid}]_{i}) \\
					\text{HRP}_{\text{Data}} := \text{HRP}_{\text{Data}} \setminus \{(rid, k_r, prid, \mathcal{M}_{\text{tmpAcc}}, \mathcal{M}_{\text{Acc}}, cert_r'))\}  \\
					\hspace{1.75cm} \cup \{(rid, k_r, prid, \mathcal{M}_{\text{tmpAcc}}, \mathcal{M}'_{\text{Acc}}, cert_r'))\} \\
					\text{$[h]_{ri}$} \sample \text{DReq}_{\text{RP}}(aid, [\widebar{puid},\widebar{ppid}, \widebar{ppaid}, \widebar{ppsid}, \widetilde{puid}]_{i}) \\
                    \pcreturn [h]_{ri}
				}
			\end{pcvstack}
				\pcsetargs{bodylinesep=1ex,width=0.25\textwidth,nodraft,codesize=\cdsize}%
			\begin{pcvstack}[space=0.5em]	

				\procedure {\hdsize{\textit{Oracle} : \wline{$\mathcal{O}\text{DRes2}_{\text{HUser}}(uid, rid, aid, [h]_{ri})$}}}{%
					\textit{The User is honest, the RP and the IdP not necessarily} \\
					\pcassert uid \in \text{HUser} \\
					\pcassert rid \in \text{CRP} \lor (rid \in \text{HRP} \\
					\hspace{1.75cm} \land \text{\Oracle has been called by } \mathcal{O}\text{DRes}_{\text{HUserRP}} \text{ or }\mathcal{O}\text{D}_{\text{HUserRPIdP}}) \\
					\pcassert (uid, \cdot, \cdot, \cdot) \in \text{HUser}_{\text{Data}} \\
					\hspace{0.25cm} (\text{denoted } (uid, k_u, puid, \mathcal{M}_{\text{UserAcc}})) \\
					\pcassert (rid, \cdot, aid, \cdot) \in \mathcal{M}_{\text{UserAcc}} (\text{denoted } (rid, prid, aid, flag)) \\ %
					\pcassert flag = (\text{DResDone}, \cdot); (\text{denoted } (\text{DResDone},sid)) \\		
					ppid, ppaid, ppsid \sample \text{SReq}_{\text{User}}(k_u, prid, aid, sid) \\
					\text{$(ppid, ppaid, ppsid, [h]_{ri})$} \sample \text{$\text{DRes2}_{\text{User}}(ppid, ppaid, ppsid, [h]_{ri})$} \\
					flag' := \text{DRes2Done} \\
					\mathcal{M}'_{\text{UserAcc}} := \mathcal{M}_{\text{UserAcc}} \setminus \{(rid, prid, aid, flag)\} \\
                    \hspace{1.75cm} \cup \{(rid, prid, aid, flag')\} \\
					\text{HUser}_{\text{Data}} := \text{HUser}_{\text{Data}} \setminus \{(uid, k_u, puid, \mathcal{M}_{\text{UserAcc}})\} \\
                    \hspace{1.75cm} \cup \{(uid, k_u, puid, \mathcal{M}'_{\text{UserAcc}})\} \\
					\pcreturn (ppid, ppaid, ppsid, [h]_{ri})
				}	
				\procedure {\hdsize{\textit{Oracle} : \wline{$\mathcal{O}\text{DUpd2}_{\text{HIdP}}(uid, ppid, ppaid, ppsid, [h]_{ri})$}}}{%
					\textit{The IdP is honest, the User and the RP not necessarily} \\					
					\pcassert uid \in \text{CUser} \lor (uid \in \text{HUser} \land \text{Oracle has been called} \\
                    \hspace{4cm}\text{by } \mathcal{O}\text{SReq}_{\text{HUserIdP}} \text{ or } \mathcal{O}\text{S}_{\text{HUserRPIdP}})  \\
					\pcassert \text{HIdP} \\
					\mathcal{M}_{\text{UserPP}} \sample \text{DUpd2}_{\text{IdP}}(uid, ppid, ppaid, ppsid, \mathcal{M}_{\text{User}}, \mathcal{M}_{\text{UserPP}}) \\ 
                    \pcreturn \text{OK}
				}

				\procedure {\hdsize{\textit{Oracle} : \wline{$\mathcal{O}\text{DFin}_{\text{HUser}}(uid, rid, aid, \\
                \text{\hspace{3.5cm}$[\widebar{puid},\widebar{ppid}, \widebar{ppaid}, \widebar{ppsid}, \widetilde{puid}]_{i}$})$}}}{%
					\textit{The User is honest, the RP and the IdP not necessarily} \\						
					\pcassert uid \in \text{HUser};		
					\pcassert \neg \text{HIdP} \lor (\text{HIdP} \\
					\hspace{3.5cm} \land \text{\Oracle has been called by } \mathcal{O}\text{DRes2}_{\text{HUserIdP}} \\
                    \hspace{6.25cm}\text{ or }\mathcal{O}\text{D}_{\text{HUserRPIdP}}) \\
					\pcassert (uid, \cdot, \cdot, \cdot) \in \text{HUser}_{\text{Data}} \\
					\hspace{0.25cm} (\text{denoted } (uid, k_u, puid, \mathcal{M}_{\text{UserAcc}})) \\
					\pcassert (rid, \cdot, aid, \cdot) \in \mathcal{M}_{\text{UserAcc}} (\text{denoted } (rid, prid, aid, flag)) \\
					\pcassert flag =\text{DRes2Done}\\ 
                    \mathcal{M}'_{\text{UserAcc}} := \mathcal{M}_{\text{UserAcc}} \setminus \{(rid, prid, aid, flag)\} \\
					\text{HUser}_{\text{Data}} := \text{HUser}_{\text{Data}} \setminus \{(uid, k_u, puid, \mathcal{M}_{\text{UserAcc}})\} \\
                    \hspace{1.75cm} \cup \{(uid, k_u, puid, \mathcal{M}'_{\text{UserAcc}})\} \\
					\pcreturn 
				}
				
			\end{pcvstack}
		\end{pchstack}
	\end{minipage}%
}
\caption{\centering Detailed single-party oracle construction of UPPIT covering deletion.}
\label{fig:oracle_deletion}
\end{figure*}
\begin{figure*}  
	\resizebox{0.95725\textwidth}{!}{%
		\begin{minipage}[c]{\textwidth}
			\begin{pchstack}[center, boxed, space=1.5em] %
				\pcsetargs{bodylinesep=1ex,width=0.25\textwidth,nodraft,codesize=\cdsize}%
			\begin{pcvstack}[space=0.5em]	

				\procedure {\hdsize{\textit{Oracle} : \wline{$\mathcal{O}\text{DReq}_{\text{HUserIdP}}(uid, rid, aid, sid, zk(sid))$}}}{%
					\textit{Both the User and the IdP are honest, the RP not necessarily} \\							
					\pcassert uid \in \text{HUser}; \pcassert \text{HIdP} \\
					\pcassert rid \in \text{CRP} \lor (rid \in \text{HRP} \\
					\hspace{1.75cm} \land \text{Oracle has been called by } \mathcal{O}\text{D}_{\text{HUserRPIdP}}) \\	
					(ppid, ppaid, ppsid) \sample \mathcal{O}\text{SReq}_{\text{HUser}}(uid, rid, aid, sid, zk(sid)) \\
					\text{$[\widebar{puid},\widebar{ppid}, \widebar{ppaid}, \widebar{ppsid}, \widetilde{puid}]_{i}$} \\
                    \hspace{1.75cm} \sample \mathcal{O}\text{DUpd}_{\text{HIdP}}(uid, rid, ppid, ppaid, ppsid) \\
					\text{$(aid, [\widebar{puid},\widebar{ppid}, \widebar{ppaid}, \widebar{ppsid}, \widetilde{puid}]_{i})$} \\
                    \hspace{1.75cm} \sample \mathcal{O}\text{DRes}_{\text{User}}(uid, rid, aid, \\
					\hspace{4cm}  [\widebar{puid},\widebar{ppid}, \widebar{ppaid}, \widebar{ppsid}, \widetilde{puid}]_{i}) \\
					\pcreturn (aid, \text{$[\widebar{puid},\widebar{ppid}, \widebar{ppaid}, \widebar{ppsid}, \widetilde{puid}]_{i}$})
				}

				\procedure {\hdsize{\textit{Oracle} : \wline{$\mathcal{O}\text{DRes}_{\text{HUserRP}}(uid, rid, aid, \\
                \text{\hspace{3.5cm}$[\widebar{puid},\widebar{ppid}, \widebar{ppaid}, \widebar{ppsid}, \widetilde{puid}]_{i})$}$}}}{%
					\textit{Both User and RP are honest, the IdP not necessarily} \\							
					\pcassert uid \in \text{HUser}; \pcassert rid \in \text{HRP} \\
					\pcassert \neg \text{HIdP} \lor (\text{HIdP} \\
					\hspace{1.75cm} \land\text{Oracle has been called by } \mathcal{O}\text{S}_{\text{HUserRPIdP}})\\
					(aid, \text{$[\widebar{puid},\widebar{ppid}, \widebar{ppaid}, \widebar{ppsid}, \widetilde{puid}]_{i}$}) \\
                    \hspace{1.75cm} \sample \mathcal{O}\text{SRes}_{\text{HUser}}(uid, rid, aid, \\
                    \hspace{4cm} [\widebar{puid},\widebar{ppid}, \widebar{ppaid}, \widebar{ppsid}, \widetilde{puid}]_{i}) \\
					\text{$[h]_{ri}$} \sample \mathcal{O}\text{DUpd}_{\text{HRP}}(rid, aid, \text{$[\widebar{puid},\widebar{ppid}, \widebar{ppaid}, \widebar{ppsid}, \widetilde{puid}]_{i}$}) \\
					(ppid, ppaid, ppsid, [h]_{ri}) \sample \mathcal{O}\text{DRes2}_{\text{HUser}}(uid, rid, aid, [h]_{ri}) \\
					\pcreturn (ppid, ppaid, ppsid, [h]_{ri})
				}

			\end{pcvstack}
				\pcsetargs{bodylinesep=1ex,width=0.25\textwidth,nodraft,codesize=\cdsize}%
			\begin{pcvstack}[space=0.5em]	
				\procedure {\hdsize{\textit{Oracle} : \wline{$\mathcal{O}\text{DRes2}_{\text{HUserIdP}}(uid, rid, aid, [h]_{ri})$}}}{%
					\textit{Both the User and the IdP are honest, the RP not necessarily} \\							
					\pcassert uid \in \text{HUser}; \pcassert \text{HIdP} \\
					\pcassert rid \in \text{CRP} \lor (rid \in \text{HRP} \\
					\hspace{1.75cm} \land \text{Oracle has been called by } \mathcal{O}\text{D}_{\text{HUserRPIdP}}) \\
					(ppid, ppaid, ppsid, [h]_{ri}) \sample \mathcal{O}\text{DRes2}_{\text{HUser}}(uid, rid, aid, [h]_{ri}) \\
					\mathcal{O}\text{DUpd2}_{\text{HIdP}}(uid, rid, ppid, ppaid, ppsid, [h]_{ri}) \\
					\mathcal{O}\text{DFin}_{\text{HUser}}(uid, rid, aid, \text{$[\widebar{puid},\widebar{ppid}, \widebar{ppaid}, \widebar{ppsid}, \widetilde{puid}]_{i}$}) \\
					\pcreturn
				}

				\procedure {\hdsize{\textit{Oracle} : \wline{$\mathcal{O}\text{D}_{\text{HUserRPIdP}}(uid, rid, aid)$}}}{%
					\textit{All RP, User and IdP are honest} \\
					\pcassert uid \in \text{HUser}; \pcassert rid \in \text{HRP}; \pcassert \text{HIdP} \\
					(ppid, ppaid, ppsid) \sample \mathcal{O}\text{SInit}_{\text{HUserRP}}(uid, rid, aid) \\
					\text{$[\widebar{puid},\widebar{ppid}, \widebar{ppaid}, \widebar{ppsid}, \widetilde{puid}]_{i}$} \\
                    \hspace{1.75cm} \sample \mathcal{O}\text{DUpd}_{\text{HIdP}}(uid, rid, ppid, ppaid, ppsid) \\
					(ppid, ppaid, ppsid, [h]_{ri}) \sample \mathcal{O}\text{DRes}_{\text{HUserRP}}(uid, rid, aid, \\
                    \hspace{4cm} [\widebar{puid},\widebar{ppid}, \widebar{ppaid}, \widebar{ppsid}, \widetilde{puid}]_{i}) \\
					\mathcal{M}_{\text{UserPP}} \sample \mathcal{O}\text{DUpd2}_{\text{HIdP}}(uid, rid, ppid, ppaid, ppsid, [h]_{ri}) \\
					\mathcal{O}\text{DFin}_{\text{HUser}}(uid, rid, aid, \text{$[\widebar{puid},\widebar{ppid}, \widebar{ppaid}, \widebar{ppsid}, \widetilde{puid}]_{i}$})\\ 
                    \pcreturn
				}
			\end{pcvstack}
		\end{pchstack}
	\end{minipage}%
 }
\caption{\centering Detailed multi-party oracle construction of UPPIT covering deletion.}
\label{fig:oracle_deletion2}
\end{figure*}
\begin{figure*}  
	\resizebox{0.95725\textwidth}{!}{%
		\begin{minipage}[c]{\textwidth}
			\begin{pchstack}[center, boxed, space=1.5em] %
				\pcsetargs{bodylinesep=1ex,width=0.25\textwidth,nodraft,codesize=\cdsize}%
			\begin{pcvstack}[space=0.5em]

				\procedure {\hdsize{\textit{Oracle} : \wline{$\mathcal{O}\text{MInit}_{\text{HUser}}(uid)$}}}{%
					\textit{The User is honest, the IdP not necessarily} \\	
					\pcassert uid \in \text{HUser} \\ 
                    \pcassert \neg\text{HIdP} \lor (\text{HIdP} \land \text{\Oracle has been called by } \mathcal{O}\text{M}_{\text{HUserIdP}}) \\
					\pcassert (uid, \cdot, \cdot, \cdot) \in \text{HUser}_{\text{Data}} (\text{denoted } (uid, k_u, puid, \mathcal{M}_{\text{UserAcc}})) \\	
					\mathcal{M}_{\text{Acc}^\star} := \{(rid, aid) \mid (rid, prid, aid, flag) \in \mathcal{M}_{\text{UserAcc}}\} \\
					\pcfor acc:=(rid, aid) \in \mathcal{M}_{\text{Acc}^\star} \colon \\
					\hspace{0.5cm} \text{Denote } prid_{acc} \text{ such that } (rid, prid_{acc}, aid, \cdot) \in \mathcal{\text{UserAcc}} \\ 
                    \hspace{0.5cm} aid_{acc} := aid \\
					(k^\star_u, puid^\star) \sample \text{JInit}_{\text{User}}() \\
					(\text{$puid^\star$}, \{(ppid_{acc}, ppid^\star_{acc}, ppaid_{acc}, ppaid^\star_{acc}) \mid acc \in \mathcal{M}_{\text{Acc}^\star} \}) \\
					\hspace{1.75cm} \sample \text{MReq}_{\text{User}}(k_u, k^\star_u, puid^\star, \{(prid_{acc}, aid_{acc}) \\
                    \hspace{6.25cm} \mid acc \in \mathcal{M}_{\text{Acc}^\star} \}) \\
					\pcreturn (\text{$puid^\star$}, \{(ppid_{acc}, ppid^\star_{acc}, ppaid_{acc}, ppaid^\star_{acc}) \\
                    \hspace{6.25cm}\mid acc \in \mathcal{M}_{\text{Acc}^\star} \})
				}

				\procedure {\hdsize{\textit{Oracle} : \wline{$\mathcal{O}\text{MUpd}_{\text{HIdP}}(uid, puid^\star, \{(ppid_{acc}, ppid^\star_{acc}, \\
                \text{\hspace{3.5cm}} ppaid_{acc}, ppaid^\star_{acc} \mid acc \in \mathcal{M}_{\text{Acc}^\star})\})$}}}{%
					\textit{The IdP is honest, the User and the RP not necessarily} \\									
					\pcassert uid \in \text{CUser} \lor (uid \in \text{HUser} \land \\
                    \hspace{1.75cm} \text{Oracle has been called by } \mathcal{O}\text{MInit}_{\text{HUserIdP}}) \\ 
					\pcassert \text{HIdP} \\
					\mathcal{M}_{\text{User}}, \mathcal{M}_{\text{UserPP}} \sample \text{MUpd}_{\text{IdP}}(uid, puid^\star,\{(ppid_{acc}, ppid^\star_{acc}, \\
					\hspace{1.75cm}  ppaid_{acc}, ppaid^\star_{acc}) \mid {acc} \in \mathcal{M}_{\text{RP}^\star} \}, \mathcal{M}_{\text{User}}, \mathcal{M}_{\text{UserPP}}) \\
					\pcreturn \text{OK}
				}

				\procedure {\hdsize{\textit{Oracle} : \wline{$\mathcal{O}\text{M}_{\text{HUserIdP}}(uid)$}}}{%
					\textit{Both User and IdP are honest} \\	
					\pcassert uid \in \text{HUser}; \pcassert \text{HIdP} \\
					\pcassert (uid, \cdot, \cdot, \cdot) \in \text{HUser}_{\text{Data}} (\text{denoted } (uid, k_u, puid, \mathcal{M}_{\text{UserAcc}})) \\		
					(\text{$puid^\star$}, \{(ppid_{acc}, ppid^\star_{acc}, ppaid_{acc}, ppaid^\star_{acc}) \mid acc \in \mathcal{M}_{\text{Acc}^\star} \}) \\
					\hspace{1.75cm} \sample \mathcal{O}\text{MInit}_{\text{HUser}}(uid) \\
					\text{OK} \sample \mathcal{O}\text{MUpd}_{\text{HIdP}}(uid, puid^\star, \\
					\hspace{1.5cm}\{(ppid_{acc}, ppid^\star_{acc}, ppaid_{acc}, ppaid^\star_{acc} \mid {acc} \in \mathcal{M}_{\text{Acc}^\star})\}) \\
					\pcreturn
				}

                \procedure {\hdsize{\textit{Oracle} : \wline{$\mathcal{O}\text{NInit}_{\text{HRP}}(rid, \tau^\star_r, ctx^\star_r)$}}}{%
					\textit{The RP is honest, the IdP not necessarily} \\	
					\pcassert rid \in \text{HRP} \\ 
                    \pcassert \neg\text{HIdP} \lor (\text{HIdP} \land \text{\Oracle has been called by } \mathcal{O}\text{N}_{\text{HRPIdP}}) \\
					\pcassert (rid, \cdot, \cdot, \cdot, \cdot, \cdot) \in \text{HRP}_{\text{Data}} \\
                    \hspace{1.75cm} (\text{denoted } (rid, k_r, prid, \mathcal{M}_{\text{tmpAcc}}, \mathcal{M}_{\text{Acc}}, cert_r')) \\		
					(k^\star_r, prid^\star, zk(prid^\star), \tau^\star_r, ctx^\star_r) \sample \text{JInit}_{\text{RP}}(\tau^\star_r, ctx^\star_r)\\%
					\text{HRP}_{\text{Data}}^{\text{Grace period}} := \text{HRP}_{\text{Data}}^{\text{Grace period}}  \cup \{(rid, k_r, prid, \perp, \mathcal{M}_{\text{Acc}}, cert_r')\} \\
					\text{HRP}_{\text{Data}} := \text{HRP}_{\text{Data}} \setminus \{(rid, k_r, prid, \mathcal{M}_{\text{tmpAcc}}, \mathcal{M}_{\text{Acc}}, cert_r'))\} \\
					\hspace{1.75cm}\cup(rid, k_r^\star, prid^\star, \perp, \mathcal{M}_{\text{Acc}}, (zk(prid^\star),\tau^\star_r, ctx^\star_r))) \\%
					\pcreturn (prid^\star, zk(prid^\star),\tau^\star, ctx^\star)
				}
			\end{pcvstack}
				\pcsetargs{bodylinesep=1ex,width=0.25\textwidth,nodraft,codesize=\cdsize}%
			\begin{pcvstack}[space=0.5em]

				\procedure {\hdsize{\textit{Oracle} : \wline{$\mathcal{O}\text{NUpd}_{\text{HIdP}}(rid, prid^\star, zk(prid^\star),\tau^\star_r, ctx^\star_r)$}}}{%
					\textit{The IdP is honest, the RP not necessarily} \\							
					\pcassert rid \in \text{CRP} \lor \text{Oracle has been called by } \mathcal{O}\text{R}_{\text{HRPIdP}} \\ 
                    \pcassert \text{HIdP} \\	
					\mathcal{M}_{\text{RP}} \sample \text{NUpd}_{\text{IdP}}(rid, prid^\star, zk(prid^\star), \mathcal{M}_{\text{RP}}) \\
					\sigma_i(rid,prid^\star,zk(prid^\star),\tau^\star_r,ctx^\star_r) \\
                    \hspace{1.75cm} \sample \text{NRes}_{\text{IdP}}(rid, prid^\star, zk(prid^\star),\tau^\star_r, ctx^\star_r) \\
					\pcreturn \sigma_i(rid,prid^\star,zk(prid^\star),\tau^\star_r,ctx^\star_r)
				}

				\procedure {\hdsize{\textit{Oracle} : \wline{$\mathcal{O}\text{NUpd}_{\text{HRP}}(rid, \sigma_i)$}}}{%
					\textit{The RP is honest, the IdP not necessarily} \\	
					\pcassert rid \in \text{HRP}\\ 
                    \pcassert \neg\text{HIdP} \lor (\text{HIdP} \land \text{\Oracle has been called by } \mathcal{O}\text{N}_{\text{HRPIdP}}) \\
					\pcassert (rid, \cdot, \cdot, \perp, \cdot, \cdot) \in \text{HRP}_{\text{Data}}^{\text{Grace period}} \\
					\pcassert (rid, \cdot, \cdot, \perp, \cdot, \cdot) \in \text{HRP}_{\text{Data}} \\
                    \text{\hspace{1.75cm}}(\text{denoted } (rid, k^\star_r, prid^\star, \perp, \mathcal{M}_{\text{Acc}}, \\
                    \hspace{5.5cm}(zk(prid^\star),\tau^\star_r, ctx^\star_r))) \\	
					\text{$cert_r'^\star$} \sample \text{NUpd}_{\text{RP}}(prid^\star,zk(prid^\star),\tau^\star_r,ctx^\star_r, \sigma_i, cert_r') \\
					\text{HRP}_{\text{Data}} := \text{HRP}_{\text{Data}} \\
                    \hspace{1.75cm} \setminus \{(rid, k^\star_r, prid^\star, \perp, \mathcal{M}_{\text{Acc}}, (zk(prid^\star),\tau^\star_r, ctx^\star_r)))\} \\
					\hspace{1.75cm} \cup \{(rid, k^\star_r, prid^\star, \emptyset, \mathcal{M}_{\text{Acc}}, cert_r'^\star)\} \\
					\pcreturn
				}

				\procedure {\hdsize{\textit{Oracle} : \wline{$\mathcal{O}\text{N}_{\text{HRPIdP}}(rid, \tau^\star_r, ctx^\star_r)$}}}{%
					\textit{Both RP and IdP are honest} \\	
					\pcassert rid \in \text{HRP}; \pcassert \text{HIdP} \\
					(prid^\star, \tau^\star, ctx^\star) \sample \mathcal{O}\text{NInit}_{\text{HRPIdP}}(rid, \tau^\star_r, ctx^\star_r) \\
					\sigma_i \sample \mathcal{O}\text{NUpd}_{\text{HIdP}}(rid, prid^\star, \tau^\star_r, ctx^\star_r);
					\mathcal{O}\text{NUpd}_{\text{HRP}}(rid, \sigma_i) \\ 
                    \pcreturn
				}

				\procedure {\hdsize{\textit{Oracle} : \wline{$\mathcal{O}\text{NRem}_{\text{HRP}}(rid)$}}}{%
					\textit{The RP is honest, the IdP not necessarily} \\				
					\pcassert rid \in \text{HRP} \\
					\pcassert (rid, \cdot, \cdot, \cdot, \cdot, \cdot) \in \text{HRP}_{\text{Data}} \\
					\pcassert (rid, \cdot, \cdot, \perp, \cdot, \cdot) \in \text{HRP}_{\text{Data}}^{\text{Grace period}} \\
                    \text{\hspace{1.75cm}}(\text{denoted } (rid, k_r, prid, \mathcal{M}_{\text{tmpAcc}}, \mathcal{M}_{\text{Acc}}, cert_r')) \\
					\text{HRP}_{\text{Data}}^{\text{Grace period}} := \text{HRP}_{\text{Data}}^{\text{Grace period}} \\
                    \hspace{2.5cm} \setminus \{(rid, k_r, prid, \mathcal{M}_{\text{tmpAcc}}, \mathcal{M}_{\text{Acc}}, cert_r'))\} \\
					\pcreturn 
				}
			\end{pcvstack}
		\end{pchstack}
	\end{minipage}%
}
\caption{\centering Detailed oracle construction of UPPIT covering migration.}
\label{fig:oracle_migration}
\end{figure*}
\begin{figure*}  
	\resizebox{0.95725\textwidth}{!}{%
		\begin{minipage}[c]{\textwidth}
			\begin{pchstack}[center, boxed, space=1.5em] %
				\pcsetargs{bodylinesep=1ex,width=0.25\textwidth,nodraft,codesize=\cdsize}%
			\begin{pcvstack}[space=0.5em]

				\procedure {\hdsize{\textit{Oracle} : \wline{$\mathcal{O}\text{HInit}_{\text{HUser}}(uid, rid, aid)$}}}{%
					\textit{The User is honest, the RP and the IdP not necessarily} \\
					\pcassert uid \in \text{HUser} \\
					\pcassert rid \in \text{CRP} \lor (rid \in \text{HRP} \land \text{Oracle has been called by }\\
					\hspace{4.5cm}  \mathcal{O}\text{HInit}_{\text{HUserRP}} \text{ or }\mathcal{O}\text{H}_{\text{HUserRPIdP}}) \\
					\pcassert (uid, \cdot, \cdot, \cdot) \in \text{HUser}_{\text{Data}} \\
					\hspace{0.25cm} (\text{denoted } (uid, k_u, puid, \mathcal{M}_{\text{UserAcc}})) \\
					\pcassert (rid, \cdot, aid, \cdot) \in \mathcal{M}_{\text{UserAcc}} (\text{denoted } (rid, prid, aid, flag)) \\ %
					\pcassert flag \neq \text{RInitDone}; \pcassert flag \neq \text{RReqDone} \\
                    \pcassert flag \neq \text{RResDone} \\ %
					aid \sample \text{HInit}_{\text{User}}(aid)	\\			
					flag':= \text{HInitDone} \\
					\mathcal{M}'_{\text{UserAcc}} := \mathcal{M}_{\text{UserAcc}} \setminus \{(rid, prid, aid, flag)\} \\
                    \hspace{1.75cm} \cup \{(rid, prid, aid, flag')\} \\
					\text{HUser}_{\text{Data}} := \text{HUser}_{\text{Data}} \setminus \{(uid, k_u, puid, \mathcal{M}_{\text{UserAcc}})\} \\
                    \hspace{1.75cm} \cup \{(uid, k_u, puid, \mathcal{M}'_{\text{UserAcc}})\} \\
					\pcreturn aid
				}

				\procedure {\hdsize{\textit{Oracle} : \wline{$\mathcal{O}\text{HUpd\&Res}_{\text{HRP}}(rid, aid)$}}}{%
					\pcassert rid \in \text{HRP} \\
					\pcassert (rid, \cdot, \cdot, \cdot, \cdot, \cdot) \in \text{HRP}_{\text{Data}} \\
                    \hspace{1.75cm} (\text{denoted } (rid, k_r, prid, \mathcal{M}_{\text{tmpAcc}}, \mathcal{M}_{\text{Acc}}, cert_r')) \\
					\pcassert \mathcal{M}_{\text{tmpAcc}} \neq \perp; \pcassert \mathcal{M}_{\text{Acc}} \neq \perp \\
					\pcassert (rid, \cdot, \cdot, \cdot, \cdot, \cdot) \in \text{HRP}_{\text{Data}} \\
                    \hspace{1.75cm} (\text{denoted } (rid, k_r, prid, \mathcal{M}_{\text{tmpAcc}}, \mathcal{M}_{\text{Acc}}, cert_r')) \\
					(\mathcal{M}_{\text{Acc}}',aid^\star_1, zk(aid^\star_1)) \sample \text{HUpd\&Res}_{\text{HRP}}(\mathcal{M}_{\text{Acc}}, aid) \\
					\text{HRP}_{\text{Data}} := \text{HRP}_{\text{Data}} \setminus \{(rid, k_r, prid, \mathcal{M}_{\text{tmpAcc}}, \mathcal{M}_{\text{Acc}}, cert_r'))\}  \\
					\hspace{1.75cm} \cup \{(rid, k_r, prid, \mathcal{M}_{\text{tmpAcc}}, \mathcal{M}'_{\text{Acc}}, cert_r'))\} \\ 
                    \pcreturn {(aid_1^\star, zk(aid_1^\star))}
				}

				\procedure {\hdsize{\textit{Oracle} : \wline{$\mathcal{O}\text{HReq}_{\text{HUser}}(uid, rid, aid, aid^\star_1, zk(aid^\star_1), cert'^\star_r)$}}}{%
					\textit{The User is honest, the RP and the IdP not necessarily} \\						
					\pcassert uid \in \text{HUser} \\
					\pcassert rid \in \text{CRP} \lor (rid \in \text{HRP} \land \text{\Oracle has been called by } \\
					\hspace{4.5cm}  \mathcal{O}\text{HInit}_{\text{HUserRP}} \text{ or }\mathcal{O}\text{H}_{\text{HUserRPIdP}}) \\
					\pcassert (uid, \cdot, \cdot, \cdot) \in \text{HUser}_{\text{Data}} \\
					\hspace{1.75cm} (\text{denoted } (uid, k_u, puid, \mathcal{M}_{\text{UserAcc}})) \\
					\pcassert (rid, \cdot, aid, \cdot) \in \mathcal{M}_{\text{UserAcc}} (\text{denoted } (rid, prid, aid, flag)) \\ %
					\pcassert flag = \text{HInitDone} \\
					\text{Denote } {cert'^\star_r} = (cert_r, prid^\star,zk(prid^\star),\tau^\star,ctx^\star, \sigma^\star_i) \\
                    \pcassert \text{Vf}(prid^\star, zk(prid^\star)) \\
					\pcassert \text{Vf}(pk_i, [(rid, prid^\star,zk(prid^\star),\tau^\star,ctx^\star), \sigma^\star_i]) \\
					(ppid, ppid^\star, ppaid, ppaid^\star) \\
                    \hspace{1.75cm} \sample \text{HReq}_{\text{UserfIdP}}(k_u, prid, prid^\star, aid, aid^\star, zk(aid^\star)) \\		
					flag':= \text{HReqDone with } k^\star_{a,2} \\
					\mathcal{M}'_{\text{UserAcc}} := \mathcal{M}_{\text{UserAcc}} \setminus \{(rid, prid, aid, flag)\} \\
                    \hspace{1.75cm}\cup \{(rid, prid^\star, aid_1^\star, flag')\}\\
					\text{HUser}_{\text{Data}} := \text{HUser}_{\text{Data}} \setminus \{(uid, k_u, puid, \mathcal{M}_{\text{UserAcc}})\} \\
                    \hspace{1.75cm} \cup \{(uid, k_u, puid, \mathcal{M}'_{\text{UserAcc}})\} \\
					\pcreturn (ppid, ppid^\star, ppaid, ppaid^\star)
				}

			\end{pcvstack}
				\pcsetargs{bodylinesep=1ex,width=0.25\textwidth,nodraft,codesize=\cdsize}%

			\begin{pcvstack}[space=0.5em]

				\procedure {\hdsize{\textit{Oracle} : \wline{$\mathcal{O}\text{HUpd}_{\text{HIdP}}(uid, ppid, ppid^\star, ppaid, ppaid^\star)$}}}{%
					\textit{The IdP is honest, the User and the RP not necessarily} \\					
					\pcassert uid \in \text{CUser} \lor \text{Oracle has been called by } \mathcal{O}\text{HReq}_{\text{HUserIdP}} \\ 
                    \pcassert \text{HIdP} \\
					\mathcal{M}_{\text{UserPP}} \sample \text{HUpd}_{\text{IdP}}(ppid, ppid^\star, ppaid, ppaid^\star, \mathcal{M}_{\text{User}}, \mathcal{M}_{\text{UserPP}}) \\ 
                    \pcreturn \text{OK}
				}

                \procedure {\hdsize{\textit{Oracle} : \wline{$\mathcal{O}\text{HRes}_{\text{HUser}}(uid, rid, aid_1^\star)$}}}{%
					\textit{The User is honest, the RP and the IdP not necessarily} \\						
					\pcassert uid \in \text{HUser} \\
					\pcassert rid \in \text{CRP} \lor (rid \in \text{HRP} \\
					\hspace{1.75cm} \land \text{\Oracle has been called by } \mathcal{O}\text{HInit}_{\text{HUserRP}} \text{ or }\mathcal{O}\text{H}_{\text{HUserRPIdP}}) \\
					\pcassert (uid, \cdot, \cdot, \cdot) \in \text{HUser}_{\text{Data}} \\
					\hspace{1.75cm} (\text{denoted } (uid, k_u, puid, \mathcal{M}_{\text{UserAcc}})) \\
					\pcassert (rid, \cdot, aid^\star_1, \cdot) \in \mathcal{M}_{\text{UserAcc}} (\text{denoted } (rid, prid, aid^\star_1, flag)) \\ %
					\pcassert flag = \text{HReqDone with } \cdot \text{(denoted $\text{HReqDone with } k^\star_{a,2})$} \\
                    aid^\star_1, k^\star_{a,2} \sample \text{HRes}_{\text{User}}(aid^\star_1, k^\star_{a,2}) \\		
					flag':= \text{HResDone with } k^\star_{a,2} \\
					\mathcal{M}'_{\text{UserAcc}} := \mathcal{M}_{\text{UserAcc}} \setminus \{(rid, prid, aid^\star_1, flag)\} \\
                    \hspace{1.75cm}\cup \{(rid, prid^\star, aid^\star_1, flag')\}\\
					\text{HUser}_{\text{Data}} := \text{HUser}_{\text{Data}} \setminus \{(uid, k_u, puid, \mathcal{M}_{\text{UserAcc}})\} \\
                    \hspace{1.75cm} \cup \{(uid, k_u, puid, \mathcal{M}'_{\text{UserAcc}})\} \\
					\pcreturn (aid^\star_1, k^\star_{a,2})
				}

                \procedure {\hdsize{\textit{Oracle} : \wline{$\mathcal{O}\text{HUpd}_{\text{HRP}}(rid, aid_1^\star, k^\star_{a,2})$}}}{%
					\pcassert rid \in \text{HRP} \\
					\pcassert (rid, \cdot, \cdot, \cdot, \cdot, \cdot) \in \text{HRP}_{\text{Data}} \\
                    \hspace{1.75cm} (\text{denoted } (rid, k_r, prid, \mathcal{M}_{\text{tmpAcc}}, \mathcal{M}_{\text{Acc}}', cert_r')) \\
					\pcassert (aid_1, \cdot) \in \mathcal{M}_{\text{Acc}}' \\ 
					\mathcal{M}''_{\text{Acc}} \sample \text{RUpd}_{\text{RP}} (aid_1, k_{a,2},\mathcal{M}'_{\text{Acc}}) \\			
					\text{HRP}_{\text{Data}} := \text{HRP}_{\text{Data}} \setminus \{(rid, k_r, prid, \mathcal{M}_{\text{tmpAcc}}, \mathcal{M}'_{\text{Acc}}, cert_r'))\}  \\
					\hspace{1.75cm} \cup \{(rid, k_r, prid, \mathcal{M}_{\text{tmpAcc}}, \mathcal{M}''_{\text{Acc}}, cert_r'))\} \\
					\pcreturn \text{OK}	
				}

				\procedure {\hdsize{\textit{Oracle} : \wline{$\mathcal{O}\text{HFin}_{\text{HUser}}(uid, rid, aid^\star_1)$}}}{%
					\textit{The User is honest, the RP and the IdP not necessarily} \\						
					\pcassert uid \in \text{HUser};		
					\pcassert \neg \text{HIdP} \lor (\text{HIdP} \\
					\hspace{1.75cm} \land \text{\Oracle has been called by } \mathcal{O}\text{HRes}_{\text{HUserIdP}} \text{ or }\mathcal{O}\text{H}_{\text{HUserRPIdP}}) \\
					\pcassert (uid, \cdot, \cdot, \cdot) \in \text{HUser}_{\text{Data}} (\text{denoted } (uid, k_u, puid, \mathcal{M}_{\text{UserAcc}})) \\
					\pcassert (rid, \cdot, aid^\star_1, \cdot) \in \mathcal{M}_{\text{UserAcc}} (\text{denoted } (rid, prid, aid^\star_1, flag)) \\
					\pcassert flag =\text{HResDone with } \cdot \text{(denoted $\text{HResDone with } k_{a,2}^\star$)} \\
                    flag':=\text{HFinDone}; aid^\star:=(aid^\star_1)^{k_{a,2}^\star} \in \mathbb{G} \\
					\mathcal{M}'_{\text{UserAcc}} := \mathcal{M}_{\text{UserAcc}} \setminus \{(rid, prid, aid^\star_1, flag)\} \\
                    \hspace{1.75cm}\cup \{(rid, prid, aid^\star, flag')\} \\
					\text{HUser}_{\text{Data}} := \text{HUser}_{\text{Data}} \setminus \{(uid, k_u, puid, \mathcal{M}_{\text{UserAcc}})\} \\
                    \hspace{1.75cm} \cup \{(uid, k_u, puid, \mathcal{M}'_{\text{UserAcc}})\} \\
					\pcreturn 
				}
				
			\end{pcvstack}
		\end{pchstack}
	\end{minipage}%
}
\caption{\centering Detailed oracle construction of UPPIT covering migration handling.}
\label{fig:oracle_migration2}
\end{figure*}
\begin{figure*}  
	\resizebox{0.95725\textwidth}{!}{%
		\begin{minipage}[c]{\textwidth}
			\begin{pchstack}[center, boxed, space=1.5em] %
				\pcsetargs{bodylinesep=1ex,width=0.25\textwidth,nodraft,codesize=\cdsize}%
			\begin{pcvstack}[space=0.5em]

				\procedure {\hdsize{\textit{Oracle} : \wline{$\mathcal{O}\text{HInit}_{\text{HUserRP}}(uid, rid, aid)$}}}{%
					\textit{Both the User and the RP are honest, the IdP not necessarily} \\							
					\pcassert uid \in \text{HUser}; \pcassert rid \in \text{HRP} \\
					\pcassert \neg \text{HIdP} \lor (\text{HIdP} \\
					\hspace{1.75cm} \land\text{Oracle has been called by } \mathcal{O}\text{H}_{\text{HUserRPIdP}})\\
					aid \sample \mathcal{O}\text{HInit}_{\text{HUser}}(uid, rid, aid) \\ 
                    (aid_1^\star, zk(aid_1^\star)) \sample \mathcal{O}\text{HUpd\&Res}_{\text{HRP}}(uid, rid, aid) \\
					(ppid, ppid^\star, ppaid, ppaid^\star) \\
                    \hspace{1.75cm} \sample \mathcal{O}\text{HReq}_{\text{HUser}}(uid, rid, aid, aid_1^\star, zk(aid_1^\star), cert'^\star_r) \\
                    \pcreturn (ppid, ppid^\star, ppaid, ppaid^\star)
				}
				
				\procedure {\hdsize{\textit{Oracle} : \wline{$\mathcal{O}\text{HReq}_{\text{HUserIdP}}(uid, rid, aid, aid_1^\star, cert'^\star_r)$}}}{%
					\textit{Both the User and the IdP are honest, the RP not necessarily} \\							
					\pcassert uid \in \text{HUser}; \pcassert \text{HIdP} \\
					\pcassert rid \in \text{CRP} \lor (rid \in \text{HRP} \\
					\hspace{1.75cm} \land \text{Oracle has been called by } \mathcal{O}\text{H}_{\text{HUserRPIdP}}) \\	
					(ppid, ppid^\star, ppaid, ppaid^\star) \\
                    \hspace{1.75cm} \sample \mathcal{O}\text{HReq}_{\text{HUser}}(uid, rid, aid, aid^\star, zk(aid^\star), cert'^\star_r) \\ 
					\mathcal{O}\text{HUpd}_{\text{HIdP}}(uid, rid, ppid, ppid^\star, ppaid, ppaid^\star) \\ 
					aid_1^\star, k^\star_{a,2} \sample \mathcal{O}\text{HRes}_{\text{HUser}}(uid, rid, aid_1^\star) \\
                    \pcreturn aid_1^\star, k^\star_{a,2}
				}

			\end{pcvstack}
				\pcsetargs{bodylinesep=1ex,width=0.25\textwidth,nodraft,codesize=\cdsize}%

			\begin{pcvstack}[space=0.5em]

                \procedure {\hdsize{\textit{Oracle} : \wline{$\mathcal{O}\text{HRes}_{\text{HUserRP}}(uid, rid, aid_1^\star)$}}}{%
					\textit{Both the User and the RP are honest, the IdP not necessarily} \\							
					\pcassert uid \in \text{HUser}; \pcassert rid \in \text{HRP} \\
					\pcassert \neg \text{HIdP} \lor (\text{HIdP} \\
					\hspace{1.75cm} \land\text{Oracle has been called by } \mathcal{O}\text{H}_{\text{HUserRPIdP}})\\
                    aid_1^\star, k^\star_{a,2} \sample \mathcal{O}\text{HRes}_{\text{HUser}}(uid, rid, aid_1^\star) \\
					\mathcal{O}\text{HUpd}_{\text{HRP}}(rid, aid^\star_1, k^\star_{a,2}) \\ 
					\mathcal{O}\text{HFin}_{\text{HUser}}(uid, rid, aid^\star_1) \\
                    \pcreturn
				}

				\procedure {\hdsize{\textit{Oracle} : \wline{$\mathcal{O}\text{H}_{\text{HUserRPIdP}}(uid, rid, aid)$}}}{%
					\textit{All the RP, the User, and IdP are honest} \\
					\pcassert uid \in \text{HUser}; \pcassert rid \in \text{HRP}; \pcassert \text{HIdP} \\
					(ppid, ppid^\star, ppaid, ppaid^\star) \sample \mathcal{O}\text{H}_{\text{HUserRP}}(uid, rid, aid) \\ 
					\mathcal{O}\text{HUpd}_{\text{HIdP}}(uid, rid, ppid, ppid^\star, ppaid, ppaid^\star) \\ 
					\mathcal{O}\text{HRes}_{\text{HUserRP}}(uid, rid, aid_1^\star) \\
                    \pcreturn
				}
				
			\end{pcvstack}
		\end{pchstack}
	\end{minipage}%
}
\caption{\centering Detailed oracle construction of UPPIT covering migration handling.}
\label{fig:oracle_migration3}
\end{figure*}
\begin{figure*}
	\resizebox{0.95725\textwidth}{!}{%
		\begin{minipage}[c]{\textwidth}
			\begin{pchstack}[center,boxed,space=1.5em] %
            \pcsetargs{bodylinesep=1ex,width=0.25\textwidth,nodraft,codesize=\cdsize}%
            \begin{pcvstack}[space=0.5em]

				\procedure {\hdsize{\textit{Oracle} : \wline{$\mathcal{O}\text{GetPuid}_{\text{HUser}}^{\text{UNLINK}}(uid)$}}}{%
					\textit{The User and the IdP are honest} \\
					\pcassert uid \in \text{HUser}; \pcassert \text{HIdP} \\ 
                    \pcassert (uid, \cdot) \in \mathcal{M}_{\text{User}} (\text{denoted } (uid, puid)) \\
					\pcreturn puid
				}	

				\procedure {\hdsize{\textit{Oracle} : \wline{$\mathcal{O}\text{GetPrid}_{\text{HUser}}^{\text{UNLINK}}(rid)$}}}{%
					\textit{The RP and the IdP are honest} \\
					\pcassert rid \in \text{HRP}; \pcassert \text{HIdP} \\ 
                    \pcassert (rid, \cdot) \in \mathcal{M}_{\text{RP}} (\text{denoted } (rid, prid)) \\
					\pcreturn prid
				}
				{
                
				\cdsize
                \phantom{Hello}\\

				$\mathcal{O}\text{s}^{\text{UNLINK}}:=\{\mathcal{O}\text{GetPuid}_{\text{HUser}}^{\text{UNLINK}}, \mathcal{O}\text{GetPrid}_{\text{HUser}}^{\text{UNLINK}}\}$ \\
				$\forall \mathcal{O} \in \{\mathcal{O}\text{JUpd}_{\text{HIdPfRP}}, \mathcal{O}\text{J}_{\text{HRPIdP}}, \mathcal{O}\text{JUpd}_{\text{HIdPfUser}}, \mathcal{O}\text{J}_{\text{HUserIdP}}\}$ \\
                $\text{\hspace{1.75cm}}\cup \{ \mathcal{O}\text{RtmpUpd{\&}Req}_{\text{HRP}}, \mathcal{O}\text{RUpd}_{\text{HIdP}},$ \\
                $\text{\hspace{2.5cm}}\mathcal{O}\text{RUpd}_{\text{HRP}}, \mathcal{O}\text{RRem}_{\text{HRP}}, \mathcal{O}\text{R}_{\text{HUserRPIdP}}\}$ \\
                $\text{\hspace{1.75cm}} \cup \{
                \mathcal{O}\text{SUpd}_{\text{HRP}}, \mathcal{O}\text{SRes}_{\text{HIdP}},
                \mathcal{O}\text{SVf}_{\text{HRP}}\}$ \\
                $\text{\hspace{1.75cm}} \cup \{
                \mathcal{O}\text{DUpd}_{\text{HIdP}}, \mathcal{O}\text{DUpd}_{\text{HRP}},
                \mathcal{O}\text{DUpd2}_{\text{HIdP}}\}$ \\
                $\text{\hspace{1.75cm}}\cup \{
                \mathcal{O}\text{MUpd}_{\text{HIdP}}\}$ \\
                $\text{\hspace{1.75cm}} \cup \{
                \mathcal{O}\text{NUpd}_{\text{HIdP}}, \mathcal{O}\text{N}_{\text{HRPIdP}}, \mathcal{O}\text{NRem}_{\text{HRP}}\}$ \\
                $\text{\hspace{1.75cm}}\cup \{
                \mathcal{O}\text{HUpd{\&}Res}_{\text{HRP}},
                \mathcal{O}\text{HUpd}_{\text{HIdP}}\}\colon$ \\
				$\text{\hspace{0.5cm}} \mathcal{O}^{\text{UNLINK}}:=\mathcal{O}$ \\ $\text{\hspace{0.5cm}}  \mathcal{O}\text{s}^{\text{UNLINK}}:=\mathcal{O}\text{s}^{\text{UNLINK}} \cup \{\mathcal{O}^{\text{UNLINK}}\}$
                } \\

				\procedure {\hdsize{\textit{Oracle} : \wline{$\mathcal{O}\text{RInit}^{\text{UNLINK}}_{\text{HUser}}(uid, rid)$}}}{%
					\textit{The User and the IdP are honest, the RP not} \\
					\pcassert uid \in \text{HUser}; \pcassert rid \in \text{CRP}; \pcassert \text{HIdP} \\
					\pcassert (uid, \cdot, \cdot, \cdot) \in \text{HUser}_{\text{Data}} \\
					\hspace{1.75cm} (\text{denoted } (uid, k_u, puid, \mathcal{M}_{\text{UserAcc}})) \\
					\pcassert \mathcal{M}_{\text{UserAcc}} \neq \perp \\
					\text{NotChallAccs}:=\text{NotChallAccs}\cup \{(uid, rid, \perp)\} \\
					\pcreturn \mathcal{O}\text{RInit}_{\text{HUser}}(uid_b, rid)
				} 

				\procedure {\hdsize{\textit{Oracle} : \wline{$\mathcal{O}\text{RInit}^{\text{UNLINK},b}_{\text{HUser}}(uid_0, uid_1, rid)$}}}{%
					\textit{The User and the IdP are honest, the RP not} \\
					\pcassert uid_0,uid_1 \in \text{HUser}; \pcassert rid \in \text{CRP}; \pcassert \text{HIdP} \\
					\textit{The following assertions are necessary to ensure that the adversary does } \\
					\textit{not just get b on input uid0 having joint and uid1 having not so far} \\	
					\pcassert (uid_0, \cdot, \cdot, \cdot) \in \text{HUser}_{\text{Data}} \\
					\hspace{1.75cm} (\text{denoted } (uid_0, k_{u,0}, puid_0, \mathcal{M}_{\text{UserAcc},0})) \\
					\pcassert (uid_1, \cdot, \cdot, \cdot) \in \text{HUser}_{\text{Data}} \\
					\hspace{1.75cm} (\text{denoted } (uid_1, k_{u,1}, puid_1, \mathcal{M}_{\text{UserAcc},1})) \\
					\pcassert \mathcal{M}_{\text{UserAcc},0} \neq \perp; \pcassert \mathcal{M}_{\text{UserAcc},1} \neq \perp \\
					\text{UnfinChallAccs}:=\text{UnfinChallAccs}\cup \{(uid_0, uid_1, rid, \perp)\} \\
					\pcreturn \mathcal{O}\text{RInit}_{\text{HUser}}(uid_b, rid)
				}

			\end{pcvstack}
				\pcsetargs{bodylinesep=1ex,width=0.25\textwidth,nodraft,codesize=\cdsize}%
			\begin{pcvstack}[space=0.5em]
				{ 
				\cdsize

				\textit{The following definition is necessary to prevent the adversary from} \\
				\textit{asking whether for a certain user the number of accounts at a certain} \\
				\textit{RP has increased by the challenge oracle through assertions connected} \\
                \textit{to the threshold}

				\procedure {\hdsize{\textit{Oracle} : \wline{$\mathcal{O}\text{RegPoss}_{\text{HUserIdP}}^{\text{UNLINK}}(uid, rid, aid_1, zk(aid_1), cert_r')$}}}{%
					\textit{The User and the IdP are honest, the RP not} \\
					\pcassert uid \in \text{HUser}; \pcassert rid \in \text{CRP}; \pcassert \text{HIdP} \\			
					\text{Denote } cert'_r = (cert_r, prid,zk(prid), \tau,ctx, \sigma_i) \\
                    \pcif ctx \not\subseteq ctx_i \\
                    \hspace{0.5cm} \pcreturn \text{false} \\ 
                    \pcassert \text{Vf}(prid, zk(prid)) \\
					\pcassert \text{Vf}(pk_i, [(rid, prid,zk(prid),\tau,ctx), \sigma_i]) \\
                    \pcassert(\text{Vf}(aid_1, zk(aid_1))) \\
					\pcassert (uid, \cdot, \cdot, \cdot) \in \text{HUser}_{\text{Data}} (\text{denoted } (uid, k_u, puid, \mathcal{M}_{\text{UserAcc}}) \\	
					ppid:= prid^{k_u} \in \mathbb{G} \\
					\pcassert (uid, \cdot) \in \mathcal{M}_{\text{User}} \text{ (denoted $(uid, puid)$)} \\
					\pcassert (puid, \cdot) \in \mathcal{M}_{\text{UserPP}} \text{ (denoted $(puid, \mathcal{M}_{\text{UserPP}}(puid))$)} \\
					\pcassert (uid, \cdot) \in \mathcal{M}_{\text{UserCtx}} \text{ (denoted $(uid, ctx_i)$)} \\
					\pcif (ppid, \cdot, \cdot, \cdot, \cdot) \in \mathcal{M}_{\text{UserPP}}(puid) \text{ (denoted $(ppid, \text{ctr}(ppid), \tau(ppid),$} \\
					\hspace{3.5cm}\mathcal{M}_{\text{UserAcc}}(ppid), \mathcal{M}_{\text{UserCon}}(ppid))\text{)} \pcthen\\	
					\hspace{0.5cm}\pcreturn \sum_{ppid' \in \mathcal{M}_{\text{UserCon}}(ppid) \cup \{ppid\}}\text{ctr}(ppid') < \tau \\
					\pcelse \\
					\hspace{0.5cm} \pcreturn 1 \leq \tau
				}

				\procedure {\hdsize{\textit{Oracle} : \wline{$\mathcal{O}\text{RReq}_{\text{HUserIdP}}^{\text{UNLINK}}(uid, rid, aid_1, zk(aid_1), cert_r')$}}}{%
					\textit{The User and the IdP are honest, the RP not} \\
					\pcassert uid \in \text{HUser}; \pcassert rid \in \text{CRP}; \pcassert \text{HIdP} \\	
					\pcif (uid, \cdot, rid, \cdot) \in \text{ChallAccs} \lor (\cdot, uid, rid, \cdot) \in \text{ChallAccs}\colon \\
					\hspace{0.5cm} regposs \sample regposs \\
                    \hspace{2.cm} \land \mathcal{O}\text{RegPoss}_{\text{HUserIdP}}^{\text{UNLINK}}(uid, rid, aid_1, zk(aid_1), cert_r') \\
					regposs := regposs \\
                    \hspace{1.75cm}\land ((uid, rid, \perp) \in \text{UnfinNotChallAccs}) \\
					\text{UnfinNotChallAccs}:=\text{UnfinNotChallAccs} \setminus \{(uid, rid, \perp)\} \\
                    \hspace{5.75cm}\cup \{(uid, rid, aid_1)\} \\
					\pcreturn \mathcal{O}\text{RReq}_{\text{HUserIdP}}(uid, rid, aid_1, zk(aid_1), cert_r')
				}
                
                \phantom{Hello}\\
				$\mathcal{O}\text{s}^{\text{UNLINK}}:=\mathcal{O}\text{s}^{\text{UNLINK}} \cup \{\mathcal{O}\text{RReq}_{\text{HUserIdP}}^{\text{UNLINK}}\}$ \\

				\procedure {\hdsize{\textit{Oracle} : \wline{$\mathcal{O}\text{RReq}_{\text{HUserIdP}}^{\text{UNLINK}, b}(uid_0, uid_1, rid, aid_1, zk(aid_1), cert_r')$}}}{%
					\textit{The User and the IdP are honest, the RP not} \\
					\pcassert uid_0,uid_1 \in \text{HUser}; \pcassert rid \in \text{CRP}; \pcassert \text{HIdP} \\	
					regposs := regposs \\
                    \hspace{1.75cm} \land \mathcal{O}\text{RegPoss}_{\text{HUserIdP}}^{\text{UNLINK}}(uid_0, rid, aid_1, zk(aid_1), cert_r') \\
					\hspace{1.75cm} \land \mathcal{O}\text{RegPoss}_{\text{HUserIdP}}^{\text{UNLINK}}(uid_1, rid, aid_1, zk(aid_1), cert_r') \\
					regposs := regposs \land ((uid_0, uid_1, rid, \perp) \in \text{UnfinChallAccs}) \\
					\text{UnfinChallAccs}:=\text{UnfinChallAccs} \setminus \{(uid_0, uid_1, rid, \perp)\} \\
                    \hspace{5cm} \cup \{(uid_0, uid_1, rid, aid_1)\} \\
					\text{ChallAccs}:=\text{ChallAccs} \cup \{(uid_0, uid_1, rid, aid_1)\} \\
					\pcreturn \mathcal{O}\text{RReq}_{\text{HUserIdP}}(uid_b, rid, aid_1, zk(aid_1), cert_r')
				} 
                
                \phantom{Hello}\\
				$\mathcal{O}\text{s}^{\text{UNLINK}}:=\mathcal{O}\text{s}^{\text{UNLINK}} \cup \{\mathcal{O}\text{RReq}_{\text{HUserIdP}}^{\text{UNLINK, b}}\}$ 
				}
			\end{pcvstack}
		\end{pchstack}
	\end{minipage}%
}
\caption{\centering Detailed oracle construction of UPPIT, covering the unlinkability experiment and its reduction.}
\label{fig:oracle_unlinkability}
\end{figure*}
\begin{figure*}
	\resizebox{0.95725\textwidth}{!}{%
		\begin{minipage}[c]{\textwidth}
			\begin{pchstack}[center,boxed,space=1.5em] %
            \pcsetargs{bodylinesep=1ex,width=0.25\textwidth,nodraft,codesize=\cdsize}%
            \begin{pcvstack}[space=0.5em]

				{ 
				\cdsize

                \procedure {\hdsize{\textit{Oracle} : \wline{$\mathcal{O}\text{RFin}_{\text{HUser}}^{\text{UNLINK}}(rid, aid_1)$}}}{%
					\textit{The User and the IdP are honest, the RP not} \\					
                    \pcassert \exists (uid, \cdot, \cdot, \mathcal{M}_\text{UserAcc}) \text{ with } aid_1 \in \mathcal{M}_\text{UserAcc} \\	
					\pcassert uid \in \text{HUser}; \pcassert rid \in \text{CRP}; \pcassert \text{HIdP} \\
					\text{UnfinNotChallAccs} := \text{UnfinNotChallAccs} \setminus \{(uid, rid, aid_1)\} \\
					\text{UnfinChallAccs} := \text{UnfinChallAccs} \setminus (\{(uid, \cdot, rid, aid_1)\} \\
                    \hspace{4.75cm} \cup \{(\cdot, uid, rid, aid_1)\})\\
					\pcreturn \mathcal{O}\text{RFin}_{\text{HUser}}^{\text{UNLINK}}(uid, rid, aid_1)
				} 
                
                \phantom{Hello}\\ 
				$\mathcal{O}\text{s}^{\text{UNLINK}}:=\mathcal{O}\text{s}^{\text{UNLINK}} \cup \{\mathcal{O}\text{RFin}_{\text{HUserIdP}}^{\text{UNLINK}}\}$ \\

                \textit{The following definition is necessary to ensure that the adversary does} \\
				\textit{not just check whether removing a challenge account with unfinished} \\
				\textit{registration for one of the challenge users is possible and therefore} \\
                \textit{identifying this user} \\
				\procedure {\hdsize{\textit{Oracle} : \wline{$\mathcal{O}\text{RRem}_{\text{HUser}}^{\text{UNLINK}}(uid)$}}}{%
					\textit{The User and the IdP are honest, the RP not necessarily} \\
					\pcassert uid \in \text{HUser}; \pcassert \text{HIdP} \\
					\pcassert (uid, \cdot, \cdot) \in \text{UnfinNotChallAccs} \lor (uid, \cdot, \cdot, \cdot) \in \text{UnfinChallAccs} \\
					\hspace{4.25cm} \lor (\cdot, uid, \cdot, \cdot) \in \text{UnfinChallAccs} \\
					\forall (uid, \cdot, \cdot) \in \text{UnfinNotChallAccs} (\text{denoted } (uid, rid, aid_1)) \colon \\
					\text{UnfinNotChallAccs} := \text{UnfinNotChallAccs} \setminus \{(uid, rid, aid_1)\} \\
					\forall uid' \text{ with } (uid, uid', \cdot, \cdot) \in \text{UnfinChallAccs} \\
                    \hspace{1.75cm} \lor (uid', uid, \cdot, \cdot) \in \text{UnfinChallAccs} \colon \\
					\hspace{0.5cm} \text{UnfinChallAccs} := \text{UnfinChallAccs} \setminus (\{(uid, uid', \cdot, \cdot)\} \\
                    \hspace{5.75cm} \cup \{(uid', uid, \cdot, \cdot)\}) \\
					\hspace{0.5cm} \mathcal{O}\text{RRem}_{\text{User}}^{\text{UNLINK}}(uid') \\
					\pcreturn \mathcal{O}\text{RRem}_{\text{User}}(uid)
				} 
                \phantom{Hello}\\
				$\mathcal{O}\text{s}^{\text{UNLINK}}:=\mathcal{O}\text{s}^{\text{UNLINK}} \cup \{\mathcal{O}\text{RRem}_{\text{HUser}}^{\text{UNLINK}}\}$ \\
				
				\textit{The following definitions are necessary as the adversary only link uid} \\
				\textit{and aid directly for accounts not generated with the challenge oracles;} \\
                \textit{but in this case the user is honest and uid can be found in }\text{HUser} \\
				\procedure {\hdsize{\textit{Oracle} : \wline{$\mathcal{O}\text{M}_{\text{HUserIdP}}^{\text{UNLINK}}(aid)$}}}{%
					\textit{The User is honest} \\
					\pcassert \exists (\cdot, \cdot, \cdot, \cdot) \in \text{HUser}_{\text{Data}} \\
					\hspace{1.75cm} (\text{denoted } (uid, k_u, puid, \mathcal{M}_{\text{UserAcc}})) \text{ with } aid \in \mathcal{M}_\text{UserAcc} \\
					\pcassert uid \in \text{HUser}; \pcassert \text{HIdP} \\
					\pcreturn \mathcal{O}\text{M}_{\text{HUserIdP}}(uid)
				}
                
                \phantom{Hello}\\ \pcsetargs{bodylinesep=1ex,width=0.2\textwidth,nodraft,codesize=\cdsize}%
				$\forall \mathcal{O}X_Y \in \{\mathcal{O}\text{SInit}_{\text{HUser}}, \mathcal{O}\text{SFin}_{\text{HUser}}, \mathcal{O}\text{SReq}_{\text{HUserIdP}}, \mathcal{O}\text{S}_{\text{HUserRPIdP}}\}$ \\
                $\text{\hspace{1.75cm}} \cup \{
                \mathcal{O}\text{DReq}_{\text{HUserIdP}},  \mathcal{O}\text{DRes2}_{\text{HUserIdP}},
                \mathcal{O}\text{D}_{\text{HUserRPIdP}}\}$ \\
                $\text{\hspace{1.75cm}}\cup \{\mathcal{O}\text{HInit}_{\text{HUser}}, \mathcal{O}\text{HReq}_{\text{HUserIdP}}, \mathcal{O}\text{H}_{\text{HUserRPIdP}}\}\colon$ \\
				$\text{\hspace{0.5cm}}$ \procedure {\hdsize{\textit{Oracle} : \wline{$\mathcal{O}X_{Y}^{\text{UNLINK}}(rid, aid, \dots)$}}}{%
					\textit{The User and the IdP honest, the RP not necessarily} \\
					\pcassert \exists (\cdot, \cdot, \cdot, \cdot)\in \text{HUser}_{\text{Data}} \\ 
					\hspace{1.5cm} (\text{denoted } (uid, k_u, puid, \mathcal{M}_{\text{UserAcc}})) \\ 
                    \hspace{4.cm} \text{ with } aid \in \mathcal{M}_\text{UserAcc} \\
					\pcassert uid \in \text{HUser}; \pcassert \text{HIdP} \\
					\pcreturn \mathcal{O}X_{Y}(uid, rid, aid, \dots)
				}
                \phantom{Hello}\\ 
				\text{\hspace{0.5cm}} $\mathcal{O}\text{s}^{\text{UNLINK}}:=\mathcal{O}\text{s}^{\text{UNLINK}} \cup \{\mathcal{O}X_Y^{\text{UNLINK}}\}$ \\ \\

				$\mathcal{O}\text{s}^{\text{REDUNLINK}}:= \mathcal{O}\text{s}^{\text{UNLINK}} \setminus \{\mathcal{O}\text{JUpd}_{\text{HIdP}}^{\text{REDUNLINK}}, \mathcal{O}\text{SInit}_{\text{HUser}}^{\text{UNLINK}},$ \\
				$\text{\hspace{4cm}} \mathcal{O}\text{RReq}_{\text{HUserIdP}}^{\text{UNLINK}}, \mathcal{O}\text{RReq}_{\text{HUserIdP}}^{\text{UNLINK}, b},$ \\
                $\text{\hspace{4cm}} \mathcal{O}\text{SReq}_{\text{HUserIdP}}^{\text{UNLINK}}, \mathcal{O}\text{DReq}_{\text{HUserIdP}}^{\text{UNLINK}},$ \\
                $\text{\hspace{6cm}}\mathcal{O}\text{HReq}_{\text{HUser}}^{\text{UNLINK}}\}$
				}

			\end{pcvstack}
				\pcsetargs{bodylinesep=1ex,width=0.2\textwidth,nodraft,codesize=\cdsize}%
			\begin{pcvstack}[space=0.5em]
                { 
				\cdsize
				\pcsetargs{bodylinesep=1ex,width=0.25\textwidth,nodraft,codesize=\cdsize}%

				\procedure {\hdsize{\textit{Unlinkability} : \wline{$\text{Exp}_{\mathcal{A}, \text{UPPIT}}^{\text{UNLINK}}(\kappa)$}}}{%
					\text{HRP, CRP, HUser, CUser},\mathcal{M}_{\text{UserCtx}} \sample \mathcal{A}(1^{\kappa}) \\
					\textit{At least one RP is malicious, at least one User is honest,} \\
                    \textit{the IdP is honest} \\
					\pcassert \text{CRP} \neq \emptyset; \pcassert \text{HUser} \neq \emptyset; \text{HIdP} := true \\
					\pcassert \text{HUser } \cup \text{ CUser} = \{uid \mid (uid, \cdot) \in \mathcal{M}_{\text{UserCtx}}\} \\ 
					\text{RP}_{\text{Cert}}, \mathbb{G}, p, g, sk_i, pk_i \sample \text{Setup}(1^{\kappa}) \text{ such that } \forall rid \in \text{HRP } \cup \text{ CRP}\colon \\
					\hspace{0.5cm} \exists cert_r \in \text{RP}_{\text{Cert}} \colon rid \in cert_r\\ 
					b \sample \{0,1\}; regposs = \text{true};
					\mathcal{M}_{\text{RP}}, \mathcal{M}_{\text{User}}, \mathcal{M}_{\text{UserPP}}:= \emptyset \\
					\textit{The following two are multisets to count the number of RInit per pair} \\
                    \textit{of uid and rid} \\
					\text{multisets }\text{UnfinNotChallAccs}, \text{UnfinChallAccs}:= (\emptyset, (0, \dots , 0)) \\ %
					b^* \sample \mathcal{A}^{\mathcal{O}\text{s}^{\text{UNLINK}}}(1^{\kappa}, \text{RP}_{\text{Cert}}, \mathbb{G}, g, pk_i); \pcassert regposs \\ 
					\pcreturn b^*=b %
                    }
            
                \procedure {\hdsize{\textit{Oracle} : \wline{$\mathcal{O}\text{JUpd}_{\text{HIdP}}^{\text{REDUNLINK}}(rid, prid, zk(prid), \tau_r, ctx_r)$}}}{%
					\textit{As in this experiment the adversary has the IdP's signature key,} \\
                    \textit{the adversary could forge certificates without additional definitions} \\
					\sigma_i \sample \mathcal{O}\text{JUpd}_{\text{HIdPfRP}}(rid, prid, zk(prid), \tau_r, ctx_r) \\
                    \pcassert \exists cert_r \in \text{RP}_{\text{Cert}} \colon rid \in cert_r \\
                    cert_r':=(cert_r, prid, zk(prid), \tau_r, ctx_r, \sigma_i) \\
                    \text{CRP}'_{\text{Cert}}:= \text{CRP}'_{\text{Cert}} \cup \{cert_r'\};
					\pcreturn}	
                }    
                {
				\cdsize
                \phantom{Hello}\\ $\mathcal{O}\text{s}^{\text{REDUNLINK}}:=\mathcal{O}\text{s}^{\text{REDUNLINK}} \cup \{\mathcal{O}\text{JUpd}_{\text{HIdP}}^{\text{REDUNLINK}}\}$ \\

				$\forall \mathcal{O}X_Y \in \{\mathcal{O}\text{SInit}_{\text{HUser}}^{\text{UNLINK}}, \mathcal{O}\text{SReq}_{\text{HUserIdP}}^{\text{UNLINK}}, \mathcal{O}\text{DReq}_{\text{HUserIdP}}^{\text{UNLINK}}\}\colon$ \\
				$\text{\hspace{0.5cm}}$ \procedure {\hdsize{\textit{Oracle} : \wline{$\mathcal{O}^{\text{REDUNLINK}}_Y(x)$}}}{%
					y \sample \mathcal{O}X_Y^{\text{UNLINK}}(x) \\
					\pcreturn
				}
                \phantom{Hello}\\ 
                \text{\hspace{0.5cm}} $\mathcal{O}\text{s}^{\text{REDUNLINK}}:=\mathcal{O}\text{s}^{\text{REDUNLINK}} \cup \{\mathcal{O}X_Y^{\text{REDUNLINK}}\}$ \\\\

				$\forall \mathcal{O}X_Y \in \{\mathcal{O}\text{RReq}_{\text{HUserIdP}}^{\text{UNLINK}}, \mathcal{O}\text{RReq}_{\text{HUserIdP}}^{\text{UNLINK}, b}, \mathcal{O}\text{HReq}_{\text{HUserIdP}}^{\text{UNLINK}}\}\colon$ \\
				$\text{\hspace{0.5cm}}$ \procedure {\hdsize{\textit{Oracle} : \wline{$\mathcal{O}^{\text{REDUNLINK}}_Y(\dots, rid, aid_1, zk(aid_1), cert_r')$}}}{%
                    \textit{The following line prevents that, although the signature} \\
                    \textit{can be forged, the adversary may use the certificate of} \\
                    \textit{an honest RP}
                    \pcassert cert_r' \in \text{CRP}'_{\text{Cert}} \\
					aid_1, k_{a,2}, \dots \sample \mathcal{O}X_Y^{\text{UNLINK}}(\dots, rid, aid_1, \\
                    \hspace{4.5cm} zk(aid_1), cert_r') \\
					\pcreturn k_{a,2}
				}
                \phantom{Hello}\\ 
                \text{\hspace{0.5cm}} $\mathcal{O}\text{s}^{\text{REDUNLINK}}:=\mathcal{O}\text{s}^{\text{REDUNLINK}} \cup \{\mathcal{O}X_Y^{\text{REDUNLINK}}\}$ \\\\

				\pcsetargs{bodylinesep=1ex,width=0.25\textwidth,nodraft,codesize=\cdsize}%
				\procedure {\hdsize{\textit{Reduction for Unlinkability} : \wline{$\text{Exp}_{\mathcal{A}, \text{UPPIT}}^{\text{REDUNLINK}}(\kappa)$}}}{%
					\text{HRP, CRP, HUser, CUser},\mathcal{M}_{\text{UserCtx}} \sample \mathcal{A}(1^{\kappa}) \\
					\textit{At least one RP is malicious, at least one User is honest,} \\
                    \textit{the IdP is honest} \\
					\pcassert \text{CRP} \neq \emptyset; \pcassert \text{HUser} \neq \emptyset; \text{HIdP} := true \\
					\pcassert \text{HUser } \cup \text{ CUser} = \{uid \mid (uid, \cdot) \in \mathcal{M}_{\text{UserCtx}}\}; \text{CRP}'_{\text{Cert}}:=\emptyset \\ 
					\text{RP}_{\text{Cert}}, \mathbb{G}, p, g, sk_i, pk_i \sample \text{Setup}(1^{\kappa}) \text{ such that } \forall rid \in \text{HRP } \cup \text{ CRP}\colon \\
					\hspace{0.5cm} \exists cert_r \in \text{RP}_{\text{Cert}} \colon rid \in cert_r\\ 
					b \sample \{0,1\}; regposs = \text{true};
					\mathcal{M}_{\text{RP}}, \mathcal{M}_{\text{User}}, \mathcal{M}_{\text{UserPP}}, \text{ChallAccs}:= \emptyset \\
					\textit{The following two are multisets to count the number of RInit per pair} \\
                    \textit{of uid and rid} \\
					\text{multisets }\text{UnfinNotChallAccs}, \text{UnfinChallAccs}:= (\emptyset, (0, \dots , 0)) \\ %
					b^* \sample \mathcal{A}^{\mathcal{O}\text{s}^{\text{REDUNLINK}}}(1^{\kappa}, \text{RP}_{\text{Cert}}, \mathbb{G}, g, pk_i, sk_i); \pcassert regposs \\ 
					\pcreturn b^*=b %
                    }

				}
			\end{pcvstack}
		\end{pchstack}
	\end{minipage}%
}
\caption{\centering Detailed oracle construction of UPPIT, covering the unlinkability experiment and its reduction.}
\label{fig:oracle_unlinkability2}
\end{figure*}
\begin{figure*}
	\resizebox{0.95725\textwidth}{!}{%
		\begin{minipage}[c]{\textwidth}
			\begin{pchstack}[center,boxed,space=1.5em] %
            \pcsetargs{bodylinesep=1ex,width=0.25\textwidth,nodraft,codesize=\cdsize}%
            \begin{pcvstack}[space=0.5em]

				{ 
				\cdsize

				$\mathcal{O}\text{s}^{\text{PARTUNOBS}}:=\emptyset $\\ 
				$\forall \mathcal{O} \in \{\mathcal{O}\text{JInit}_{\text{HRP}}, \mathcal{O}\text{JInit}_{\text{HUser}}, \mathcal{O}\text{JFin}_{\text{HUser}}\} $\\
				$\text{\hspace{1.75cm}} \cup \{\mathcal{O}\text{RInit}_{\text{HUser}}, \mathcal{O}\text{RtmpUpd{\&}Req}_{\text{HRP}}, \mathcal{O}\text{RReq}_{\text{HUser}}, $\\
				$\text{\hspace{2.25cm}}\mathcal{O}\text{RRes}_{\text{HUser}}, \mathcal{O}\text{RUpd}_{\text{HRP}}, \mathcal{O}\text{RFin}_{\text{HUser}}, \mathcal{O}\text{RRem}_{\text{HUser}}\} $\\
				$\text{\hspace{1.75cm}} \cup \{\mathcal{O}\text{SInit}_{\text{HUser}}, \mathcal{O}\text{SUpd}_{\text{HRP}}, \mathcal{O}\text{SReq}_{\text{HUser}}, $\\
                $\text{\hspace{2.25cm}} \mathcal{O}\text{SRes}_{\text{HUser}}, \mathcal{O}\text{SVf}_{\text{HRP}}, \mathcal{O}\text{SFin}_{\text{HUser}}\} $\\
				$\text{\hspace{1.75cm}} \cup \{\mathcal{O}\text{DRes}_{\text{HUser}}, \mathcal{O}\text{DUpd}_{\text{HRP}}, \mathcal{O}\text{DRes2}_{\text{HUser}}, \mathcal{O}\text{DFin}_{\text{HUser}}\} $\\
				$\text{\hspace{1.75cm}} \cup \{\mathcal{O}\text{MInit}_{\text{HUser}}\} $\\
                $\text{\hspace{1.75cm}} \cup \{\mathcal{O}\text{HInit}_{\text{HRP}}, \mathcal{O}\text{HUpd{\&}Res}_{\text{HRP}}, \mathcal{O}\text{HReq}_{\text{HRP}}\} \colon $\\
				$\text{\hspace{0.5cm}} \mathcal{O}^{\text{PARTUNOBS}}:=\mathcal{O}; \mathcal{O}\text{s}^{\text{PARTUNOBS}}:=\mathcal{O}\text{s}^{\text{PARTUNOBS}} \cup \{\mathcal{O}^{\text{PARTUNOBS}}\} $\\

				\procedure {\hdsize{\textit{Oracle} : \wline{$\mathcal{O}\text{JUpd}^{\text{PARTUNOBS}}_{\text{HRP}}(\mathcal{M}_{\text{JRP}})$}}}{%
					\textit{The RP is honest, the IdP not} \\	
					\forall (rid, \sigma_i) \in \mathcal{M}_{\text{JRP}} \colon \pcassert rid \in \text{HRP}; \pcassert \neg\text{HIdP} \\
					\forall \mathcal{M} \in \text{HRP}_{\text{Joined}} \colon \pcassert \mathcal{M} \cap \{rid \mid (rid, \tau_r, ctx_r) \in \mathcal{M}_{\text{JRP}}\} = \emptyset \\
					\mathcal{M} := \{rid \mid (rid, \sigma_i) \in \mathcal{M}_{\text{JRP}}\}; \text{HRP}_{\text{Joined}}:=\text{HRP}_{\text{Joined}} \cup \{\mathcal{M}\} \\
					\forall (rid, \sigma_i) \in \mathcal{M}_{\text{JRP}} \colon \\
					\hspace{0.5cm} \mathcal{O}\text{JUpd}_{\text{RP}}(rid, \sigma_i) \\
					\pcreturn 
				}
                \phantom{Hello}\\ 
				$\mathcal{O}\text{s}^{\text{PARTUNOBS}}:=\mathcal{O}\text{s}^{\text{PARTUNOBS}} \cup \{\mathcal{O}\text{JUpd}^{\text{PARTUNOBS}}_{\text{HRP}}\}$ \\

				\procedure {\hdsize{\textit{Oracle} : \wline{$\mathcal{O}\text{RInit}^{\text{PARTUNOBS},b}_{\text{HUser}}(uid, rid_0, rid_1)$}}}{%
					\textit{The User and the RP are honest, the IdP not} \\	
					\pcassert onetime; onetime := \text{false} \\
					\pcassert uid \in \text{HUser}; \pcassert rid_0,rid_1 \in \text{HRP}; \pcassert \neg\text{HIdP} \\
					\textit{The following assertions are necessary to ensure that the adversary} \\
					\textit{does not just get b having joined rid0, registered, joined uid1 and} \\	
                    \textit{then calling this oracle} \\
					\pcassert \exists \mathcal{M} \in \text{HRP}_{\text{Joined}} \colon rid_0, rid_1 \in \mathcal{M} \\
					\pcassert (rid_0, \cdot, \cdot, \cdot,  \cdot, \cdot) \in \text{HRP}_{\text{Data}} \\
					\hspace{1.75cm} (\text{denoted } (rid_0, k_{r,0}, prid_0, \mathcal{M}_{\text{tmpAcc},0}, \\
                    \hspace{6.cm} \mathcal{M}_{\text{Acc},0}, cert_{r,0}')) \\
					\text{Denote } cert_{r,0}'=(cert_{r,0}, prid_0,zk(prid_0), \tau_{r,0}, ctx_{r,0}, \sigma_{i,0}) \\
					\pcassert (rid_1, \cdot, \cdot, \cdot, \cdot, \cdot) \in \text{HRP}_{\text{Data}} \\
					\hspace{1.75cm} (\text{denoted } (rid_1, k_{r,1}, prid_1, \mathcal{M}_{\text{tmpAcc},1}, \\
                    \hspace{6.cm} \mathcal{M}_{\text{Acc},1}, cert_{r,1}')) \\
					\text{Denote } cert_{r,1}'=(cert_{r,1}, prid_1,zk(prid_1), \tau_{r,1}, ctx_{r,1}, \sigma_{i,1}) \\
					\pcassert \tau_{r,0}=\tau_{r,1}; \pcassert ctx_{r,0}=ctx_{r,1}\\
					(\tau, ctx, ppid, ppaid) \sample \mathcal{O}\text{RInit}_{\text{HUserRP}}(uid, rid_b) \\				
					\pcassert (uid, \cdot, \cdot, \cdot) \in \text{HUser}_{\text{Data}} \\
					\hspace{1.75cm} (\text{denoted } (uid, k_u, puid, \mathcal{M}_{\text{UserAcc}})) \\
                    \pcassert challtriple = (\perp, \perp, \perp) \\
					challaid:=ppaid^{k_u^{-1}} \in \mathbb{G}; challtriple:=(rid_0,rid_1,challaid) \\
					\pcreturn (\tau, ctx, ppid, ppaid)
				} 
                
                \phantom{Hello}\\ 
				$\mathcal{O}\text{s}^{\text{PARTUNOBS}}:=\mathcal{O}\text{s}^{\text{PARTUNOBS}} \cup \{\mathcal{O}\text{RInit}^{\text{PARTUNOBS}}_{\text{HRP}}\}$ \\

				\procedure {\hdsize{\textit{Oracle} : \wline{$\mathcal{O}\text{RInit}_{\text{HUserRP}}^{\text{PARTUNOBS}}(uid, rid)$}}}{%
					\textit{The RPs is honest, the IdP not} \\	
					\pcassert uid \in \text{HUser};	\pcassert \pi(rid) \in \text{HRP};\pcassert \neg\text{HIdP} \\	
					\pcreturn \mathcal{O}\text{RInit}_{\text{HUserRP}}(uid, \pi(rid))
				}
				
                \phantom{Hello}\\ $\mathcal{O}\text{s}^{\text{PARTUNOBS}}:=\mathcal{O}\text{s}^{\text{PARTUNOBS}} \cup \{\mathcal{O}\text{RInit}_{\text{HUserRP}}^{\text{PARTUNOBS}}\}$ \\

				}
				
			\end{pcvstack}
				\pcsetargs{bodylinesep=1ex,width=0.25\textwidth,nodraft,codesize=\cdsize}%
			\begin{pcvstack}[space=0.5em]

				\procedure {\hdsize{\textit{Oracle} : \wline{$\mathcal{O}\text{RRem}_{\text{HRP}}^{\text{PARTUNOBS}}(rid, mode)$}}}{%
					\textit{The RP is honest, the IdP not; mode describes whether the temporary } \\
					\textit{accounts shall be removed that have been registered using rid or} \\
                    \textit{pi(rid)} \\
					\pcassert rid \in \text{HRP}; \neg\text{HIdP} \\		
					\pcassert challtriple \neq (\perp, \perp, \perp) \\
                    \hspace{2.0cm} (\text{denoted } challtriple=(rid_0,rid_1,challaid)) \\
					\pcif mode \colon \\
					\hspace{0.5cm} \pcassert (rid, \cdot, \cdot, \cdot, \cdot, \cdot) \in \text{HRP}_{\text{Data}} \\
                    \hspace{2.5cm} (\text{denoted } (rid, k_r, prid, \mathcal{M}_{\text{tmpAcc}}, \mathcal{M}_{\text{Acc}}, cert_r')) \\
					\hspace{0.5cm} \pcassert \mathcal{M}_{\text{tmpAcc}} \neq \perp; \pcassert \mathcal{M}_{\text{Acc}} \neq \perp \\		
					\hspace{0.5cm} \pcif rid =rid_1 \colon rid_1:=rid_0;rid_0:=rid \\
					\hspace{0.5cm} \pcif rid = rid_0 \colon \\
					\hspace{1cm} \pcassert (rid_1, \cdot, \cdot, \cdot, \cdot, \cdot) \in \text{HRP}_{\text{Data}} \\ 
					\hspace{3cm}(\text{denoted } (rid_1, k_{r,1}, prid_1, \mathcal{M}_{\text{tmpAcc},1}, \\
                    \hspace{6cm} \mathcal{M}_{\text{Acc},1}, cert_{r,1}')) \\
					\hspace{1cm} \pcassert \mathcal{M}_{\text{tmpAcc},1} \neq \perp; \pcassert \mathcal{M}_{\text{Acc},1} \neq \perp \\			
					\hspace{1cm} \mathcal{M}'_{\text{tmpAcc},1} := \mathcal{M}'_{\text{tmpAcc},1} \setminus \{(aid, \cdot, \cdot) \mid \exists (\cdot, \cdot, \cdot, \cdot) \in \text{HUser}_{\text{Data}} \\
					\hspace{3cm} (\text{denoted } (uid, k_u, puid, \mathcal{M}_{\text{UserAcc}})) \\
                    \hspace{3cm} \text{with } aid \in \mathcal{M}_{\text{UserAccs}} \land aid \neq challaid) \} \\
					\hspace{1cm} \text{HRP}_{\text{Data}} := \text{HRP}_{\text{Data}} \setminus \{(rid_1, k_{r,1}, prid_1, \mathcal{M}_{\text{tmpAcc},1}, \\
                    \hspace{6cm} \mathcal{M}_{\text{Acc},1}, cert_{r,1}'))\}  \\
					\hspace{3cm} \cup \{(rid_1, k_{r,1}, prid_1, \mathcal{M}'_{\text{tmpAcc},1}, \\
                    \hspace{6cm} \mathcal{M}_{\text{Acc},1}, cert_{r,1}')))\} \\
					\hspace{0.5cm} \mathcal{M}'_{\text{tmpAcc}} := \mathcal{M}'_{\text{tmpAcc}} \setminus \{(aid, \cdot, \cdot) \mid \exists (\cdot, \cdot, \cdot, \cdot) \in \text{HUser}_{\text{Data}} \\
					\hspace{3cm} (\text{denoted } (uid, k_u, puid, \mathcal{M}_{\text{UserAcc}})) \\
                    \hspace{3cm} \text{with } aid \in \mathcal{M}_{\text{UserAccs}} \land aid \neq challaid) \} \\
					\hspace{0.5cm} \text{HRP}_{\text{Data}} := \text{HRP}_{\text{Data}} \setminus \{(rid, k_r, prid, \mathcal{M}_{\text{tmpAcc}}, \mathcal{M}_{\text{Acc}}, cert_r'))\}  \\
					\hspace{3cm} \cup \{(rid, k_r, prid, \mathcal{M}'_{\text{tmpAcc}}, \mathcal{M}_{\text{Acc}}, cert_r'))\} \\
					\pcelse \colon \\
					\hspace{0.5cm} \pcassert (\pi(rid), \cdot, \cdot, \cdot, \cdot, \cdot) \in \text{HRP}_{\text{Data}} \\
					\hspace{2.5cm}(\text{denoted } (\pi(rid), k_r, prid, \mathcal{M}_{\text{tmpAcc}}, \\
                    \hspace{6.cm} \mathcal{M}_{\text{Acc}}, cert_r')) \\
					\hspace{0.5cm} \pcassert \mathcal{M}_{\text{tmpAcc}} \neq \perp; \pcassert \mathcal{M}_{\text{Acc}} \neq \perp \\		
					\hspace{0.5cm} \mathcal{M}'_{\text{tmpAcc}} := \mathcal{M}'_{\text{tmpAcc}} \setminus \{(aid, \cdot, \cdot) \mid \exists (\cdot, \cdot, \cdot, \cdot) \in \text{HUser}_{\text{Data}} \\
					\hspace{2.5cm} (\text{denoted } (uid, k_u, puid, \mathcal{M}_{\text{UserAcc}})) \\
                    \hspace{2.5cm} \text{with } aid \in \mathcal{M}_{\text{UserAccs}} \land aid \neq challaid) \} \\
					\hspace{0.5cm} \text{HRP}_{\text{Data}} := \text{HRP}_{\text{Data}} \setminus \{(\pi(rid), k_r, prid, \mathcal{M}_{\text{tmpAcc}}, \mathcal{M}_{\text{Acc}}, cert_r'))\}  \\
					\hspace{2.5cm} \cup \{(\pi(rid), k_r, prid, \mathcal{M}'_{\text{tmpAcc}}, \mathcal{M}_{\text{Acc}}, cert_r'))\} \\
					\pcreturn
				}

                { \pcsetargs{bodylinesep=1ex,width=0.25\textwidth,nodraft,codesize=\cdsize}%
				\cdsize
                \phantom{Hello}\\ 
				$\mathcal{O}\text{s}^{\text{PARTUNOBS}}:=\mathcal{O}\text{s}^{\text{PARTUNOBS}} \cup \{\mathcal{O}\text{RRem}_{\text{HUser}}^{\text{PARTUNOBS}}\}$ \\

				}
			\end{pcvstack}
		\end{pchstack}
	\end{minipage}%
}
\caption{\centering Detailed oracle construction of UPPIT, covering partial unobservability.}
\label{fig:oracle_partial_unobservability}
\end{figure*}
\begin{figure*}
	\resizebox{0.95725\textwidth}{!}{%
		\begin{minipage}[c]{\textwidth}
			\begin{pchstack}[center,boxed,space=1.5em] %

            \pcsetargs{bodylinesep=1ex,width=0.25\textwidth,nodraft,codesize=\cdsize}%
            \begin{pcvstack}[space=0.5em]

                {
                \cdsize
                \pcsetargs{bodylinesep=1ex,width=0.2\textwidth,nodraft,codesize=\cdsize}%

				$\forall \mathcal{O}X_Y \in \{\mathcal{O}\text{DFin}_{\text{HUser}}, \mathcal{O}\text{HFin}_{\text{HUser}}\} \colon$ \\
				\text{\hspace{0.5cm}} \procedure {\hdsize{\textit{Oracle} : \wline{$\mathcal{O}X_{Y}^{\text{UNOBS}, \text{CRP}}(uid, rid, aid, \cdots)$}}}{%
					\textit{The User is honest, the IdP not} \\	
					\pcassert uid \in \text{HUser};	\pcassert rid \in \text{CRP}; \pcassert \neg\text{HIdP} \\	
					\pcreturn \mathcal{O}X_{Y}(uid, rid, aid, \cdots)
				}\phantom{Hello}\\ 
				\text{\hspace{0.5cm}}
                $\mathcal{O}\text{s}^{\text{PARTUNOBS}}:=\mathcal{O}\text{s}^{\text{PARTUNOBS}} \cup \{\mathcal{O}X_Y^{\text{PARTUNOBS}, \text{CRP}}\}$ \\

				$\forall \mathcal{O}X_Y \in \{\mathcal{O}\text{NInit}_{\text{HRP}}, \mathcal{O}\text{NUpd}_{\text{HRP}}, \mathcal{O}\text{NRem}_{\text{HRP}}\} \colon$ \\
				\text{\hspace{0.5cm}} \procedure {\hdsize{\textit{Oracle} : \wline{$\mathcal{O}X_{Y}^{\text{UNOBS}}(\mathcal{M}_{\text{Input}})$}}}{%
					\textit{The RP is honest, the IdP not} \\	
					\pcassert \neg\text{HIdP} \\	
					\forall (\cdot, \cdot, \cdot, \cdot,  \cdot, \cdot) \in \text{HRP}_{\text{Data}} \\
					\hspace{0.5cm} (\text{denoted } (rid, k_{r}, prid, \mathcal{M}_{\text{tmpAcc}}, \mathcal{M}_{\text{Acc}}, cert_{r}')) \\
					\text{ with } \mathcal{M}_{\text{tmpAcc}} \neq \perp, \mathcal{M}_{\text{Acc}} \neq \perp  \colon\\
					\hspace{0.5cm} \pcassert (rid, input) \in \mathcal{M}_{\text{Input}}; \mathcal{O}X_{Y}(rid, input) \\
					\pcreturn
				}
                
                \phantom{Hello}\\ 
				\text{\hspace{0.5cm}}
                $\mathcal{O}\text{s}^{\text{PARTUNOBS}}:=\mathcal{O}\text{s}^{\text{PARTUNOBS}} \cup \{\mathcal{O}X_Y^{\text{PARTUNOBS}}\}$ \\

            }

				\procedure {\hdsize{\textit{Partial Unobservability} : \wline{$\text{Exp}_{\mathcal{A}, \text{UPPIT}}^{\text{PARTUNOBS}}(\kappa)$}}}{%
					\text{HRP, CRP, HUser, CUser},\mathcal{M}_{\text{UserCtx}} \sample \mathcal{A}(1^{\kappa}) \\
					\textit{At least one RP is honest, at least one User is honest,} \\ 
                    \textit{the IdP is malicious} \\
					\pcassert \text{HRP} \neq \emptyset; \pcassert \text{HUser} \neq \emptyset; \text{HIdP} := \text{false} \\
					\pcassert \text{HUser } \cup \text{ CUser} = \{uid \mid (uid, \cdot) \in \mathcal{M}_{\text{UserCtx}}\} \\ 
					\text{RP}_{\text{Cert}}, \mathbb{G}, g, sk_i, pk_i \sample \text{Setup}(1^{\kappa}) \text{ such that } \forall rid \in \text{HRP } \cup \text{ CRP}\colon \\
					\hspace{0.5cm} \exists cert_r \in \text{RP}_{\text{Cert}} \colon rid \in cert_r\\ 
					b \sample \{0,1\}; onetime = \text{true}; challtriple:=(\perp, \perp, \perp); \pi \sample S_{\#\text{HRP}} \\
					\mathcal{M}_{\text{RP}}, \mathcal{M}_{\text{User}}, \mathcal{M}_{\text{UserPP}}, \text{HRP}_{\text{Joined}}:= \emptyset \\
					b^* \sample \mathcal{A}^{\mathcal{O}\text{s}^{\text{PARTUNOBS}}}(1^{\kappa}, \text{RP}_{\text{Cert}}, \mathbb{G}, p, g, pk_i) \\ 
					\pcreturn b^*=b}

			\end{pcvstack}
				\pcsetargs{bodylinesep=1ex,width=0.25\textwidth,nodraft,codesize=\cdsize}%
			\begin{pcvstack}[space=0.5em]

					\procedure {\wline{$\text{Exp}^{\text{DDH}}_{\mathcal{A}, \text{UPPIT}}$}}{%
					b \sample \{0,1\}, x_0,x_1,y \sample \mathbb{Z}_p^* \\
					b^* \sample \mathcal{A}(\mathbb{G},p,g,g^{x_0}, g^{x_1},g^y,g^{x_by},g^{x_{1-b}y}) \\
					\pcreturn b=b^*}

                    \phantom{Hello}

                    \procedure {\wline{$\text{Exp}^{\text{DDH}}_{\mathcal{A}, \text{2}}$}}{%
					b \sample \{0,1\}, x,v,y \sample \mathbb{Z}_p\\z_1, w_1 \sample \mathbb{Z}_p, z_0:=xy, w_0:=vy \\
					b^* \sample \mathcal{A}(\mathbb{G},p,g,g^x,g^v,g^y,g^{z_b}, g^{w_b}) \\
					\pcreturn b=b^* }

                    \phantom{Hello}

					\procedure {\wline{$\text{Exp}^{\text{DDH}}_{\mathcal{A}, \text{orig}}$ \cite{katz-introduction-2007}}}{%
					b \sample \{0,1\}, x,y \sample \mathbb{Z}_p\\z_1 \sample \mathbb{Z}_p, z_0:=xy \\
					b^* \sample \mathcal{A}(\mathbb{G},p,g,g^x,g^y,g^{z_b}) \\
					\pcreturn b=b^* }

			\end{pcvstack}
		\end{pchstack}
	\end{minipage}%
}
\caption{\centering Detailed oracle construction of UPPIT, covering partial unobservability.}
\label{fig:oracle_partial_unobservability2}
\end{figure*}
\begin{figure*}
	\resizebox{0.95725\textwidth}{!}{%
		\begin{minipage}[c]{\textwidth}
			\begin{pchstack}[center,boxed,space=1.5em] %

            \pcsetargs{bodylinesep=1ex,width=0.25\textwidth,nodraft,codesize=\cdsize}%
            \begin{pcvstack}[space=0.5em]

				{
            	\cdsize

				$\text{Define } \mathcal{O}\text{s}^{\text{THRSOUND}} \text{ as the set of all oracles defined in } \cref{fig:oracle_joining},$ \\
            	$\cref{fig:oracle_registration_single_party}, \cref{fig:oracle_registration_deletion}, \cref{fig:oracle_SSO}, \cref{fig:oracle_SSO2}, \cref{fig:oracle_deletion},$ \\
                $\cref{fig:oracle_deletion2}, \cref{fig:oracle_migration}, \cref{fig:oracle_migration2}, \cref{fig:oracle_migration3}$
                
                \phantom{Hello}\\

				\procedure {\hdsize{\textit{Oracle} : \wline{$\mathcal{O}\text{S}^{\text{THRSOUND}}_{\text{MUserHRPIdP}}(\mathcal{M}_{\text{AAccs}}) $}}}{%
                    \textit{This interactive oracle tests whether the a set of users can} \\ \textit{authenticate w.r.t.\ a set of accounts} \\
					seq:=["\text{AccSSOTestStart}", \mathcal{M}_{\text{AAccs}}] \\
					\forall (uid_+, rid_+, aid_+) \in \mathcal{M}_{\text{AAccs}} \colon \\
					\hspace{0.5cm} \pcassert rid_+ \in \text{HRP} \\
					\hspace{0.5cm} (sid, zk(sid)) \sample \mathcal{O}{\text{SUpd}}_{\text{HRP}}(uid_+, rid_+, aid_+) \\
					\hspace{0.5cm} seq:=seq + [(sid, zk(sid))] \\
					\hspace{0.5cm} (uid_+, ppid, ppaid, ppsid) \\
					\hspace{2cm} \sample \mathcal{A}^{\mathcal{O}\text{s}^{\text{THRSOUND}}}(1^{\kappa}, \text{RP}_{\text{Cert}}, \mathbb{G}, p, g, pk_i, seq)\\
					\hspace{0.5cm} [\widebar{puid},\widebar{ppid}, \widebar{ppaid}, \widebar{ppsid}]_{i} \\
					\hspace{2cm} \sample \mathcal{O}\text{SRes}_{\text{HIdP}}(uid_+, ppid, ppaid, ppsid) \\
					\hspace{0.5cm} seq:=seq + [[\widebar{puid},\widebar{ppid}, \widebar{ppaid}, \widebar{ppsid}]_{i}] \\
					\hspace{0.5cm} (rid_+, aid_+, \text{$[\widebar{puid},\widebar{ppid}, \widebar{ppaid}, \widebar{ppsid}]_{i}$}) \\
					\hspace{2cm} \sample \mathcal{A}^{\mathcal{O}\text{s}^{\text{THRSOUND}}}(1^{\kappa}, \text{RP}_{\text{Cert}}, \mathbb{G}, p, g, pk_i, seq)\\
					\hspace{0.5cm} \text{OK?} \sample \mathcal{O}\text{SVf}_{\text{HRP}}(rid_+, aid_+, \text{$[\widebar{puid},\widebar{ppid}, \widebar{ppaid}, \widebar{ppsid}]_{i}$}) \\
					\hspace{0.5cm} \pcif \text{OK?}=\text{NOTOK} \pcthen \\
					\hspace{1cm} \pcreturn \text{false} \\
					\pcreturn \text{true}
				}

				\procedure {\hdsize{\textit{Oracle} : \wline{$\mathcal{O}\text{Thres}^{\text{THRSOUND}}_{\text{MUserHRPIdP}}(\mathcal{M}_{\text{AAccs}}) $}}}{%
                    \textit{This oracle tests whether the a set of users has more accounts at}\\ \textit{honest RPs than allowed w.r.t.\ the thresholds determined by the RPs}\\
					\mathcal{M}_{\text{ppid}}:=\{ppid := puid^{k_r} \mid (rid, k_r, \cdot, \cdot, \cdot, \cdot)\in \text{HRP}_{\text{Data}}  \\
					\text{\hspace{2cm}}\land (uid, rid, \cdot) \in \mathcal{M}_{\text{AAccs}} \land (uid, puid) \in \mathcal{M}_{\text{User}}\} \\
                    ctrs:=\sum_{ppid \in \mathcal{M}_{\text{ppid}}} \sum_{ppid' \in \mathcal{M}_{\text{UserCon}}(ppid) \cup \{ppid\}} \text{ctr}(ppid')  \\
					\pcreturn \#(\mathcal{M}_{\text{AAccs}}))> ctrs \lor  ctrs >\sum_{ppid \in \mathcal{M}_{\text{ppid}}}\tau(ppid)
				}

				\procedure {\hdsize{\textit{Threshold Soundness} : \wline{$\text{Exp}_{\mathcal{A}, \text{UPPIT}}^{\text{THRSOUND}}(\kappa)$}}}{%
					\text{HRP, CRP, HUser, CUser},\mathcal{M}_{\text{UserCtx}} \sample \mathcal{A}(1^{\kappa}) \\
					\textit{At least one RP is honest, at least one User is malicious,}\\
                    \textit{the IdP is honest} \\
					\pcassert \text{HRP} \neq \emptyset; \pcassert \text{CUser} \neq \emptyset; \text{HIdP} := \text{true} \\
					\pcassert \text{HUser } \cup \text{ CUser} = \{uid \mid (uid, \cdot) \in \mathcal{M}_{\text{UserCtx}}\} \\ 
					\text{RP}_{\text{Cert}}, \mathbb{G}, g, sk_i, pk_i \sample \text{Setup}(1^{\kappa}) \text{ such that } \forall rid \in \text{HRP } \cup \text{ CRP}\colon \\
					\hspace{0.5cm} \exists cert_r \in \text{RP}_{\text{Cert}} \colon rid \in cert_r\\ 
					\mathcal{M}_{\text{RP}}, \mathcal{M}_{\text{User}}, \mathcal{M}_{\text{UserPP}}:= \emptyset \\
					\mathcal{M}_{\text{AAccs}} \sample \mathcal{A}^{\mathcal{O}\text{s}^{\text{THRSOUND}}}(1^{\kappa}, \text{RP}_{\text{Cert}}, \mathbb{G}, p, g, pk_i) \\ 
					\pcreturn \mathcal{O}\text{S}^{\text{THRSOUND}}_{\text{MUserHRPIdP}}(\mathcal{M}_{\text{AAccs}}) \land \mathcal{O}\text{Thres}^{\text{THRSOUND}}_{\text{MUserHRPIdP}}(\mathcal{M}_{\text{AAccs}})
					}
				}
                \phantom{Hello}\\ 
                {
            	\cdsize

				$\mathcal{O}\text{s}^{\text{SESSIONBIND}}:= \mathcal{O}\text{s}^{\text{THRSOUND}} \setminus \{\mathcal{O}\text{SUpd}_{\text{HRP}}, \mathcal{O}\text{SRes}_{\text{HIdP}}\}$

				\pcsetargs{bodylinesep=1ex,width=0.2\textwidth,nodraft,codesize=\cdsize}%
				$\forall \mathcal{O}X_Y \in \{\mathcal{O}\text{SUpd}_{\text{HRP}}, \mathcal{O}\text{SRes}_{\text{HIdP}}\} \colon$ \\
				\text{\hspace{0.5cm}} \procedure {\hdsize{\textit{Oracle} : \wline{$\mathcal{O}X'_{Y}(x)$}}}{%
					\mathcal{M}_{\text{Replay?}} := \mathcal{M}_{\text{Replay?}} \cup \{x\} \\
					\pcreturn \mathcal{O}X_{Y}(x)
				}
                \phantom{Hello}\\ 
				\text{\hspace{0.5cm}} $\mathcal{O}\text{s}^{\text{SESSIONBIND}}:=\mathcal{O}\text{s}^{\text{SESSIONBIND}} \cup \{\mathcal{O}X'_Y\}$ \\
                }

			\end{pcvstack}
				\pcsetargs{bodylinesep=1ex,width=0.25\textwidth,nodraft,codesize=\cdsize}%
			\begin{pcvstack}[space=0.5em]

                {
                \cdsize

				\procedure {\hdsize{\textit{Oracle} : \wline{$\mathcal{O}\text{S}^{\text{SESSIONBIND}}_{\text{MUserHRPIdP}}(uid_+, rid_+, aid_+) $}}}{%
                    \textit{This interactive oracle tests whether a user can break the SSO} \\
                    \textit{for a specific account} \\
					\pcassert rid_+ \in \text{HRP} \\
					\pcassert (rid_+, \cdot, \cdot, \perp, \perp, \cdot) \in \text{HRP}_{\text{Data}} \\ \hspace{0.5cm}(\text{denoted } (rid_+, k_r, prid_+, \mathcal{M}_{\text{tmpAcc}}, \mathcal{M}_{Acc}, cert_r')) \\
					seq:=["\text{AccBTestStart}", (uid_+, rid_+, aid_+)] \\
					\hspace{0.5cm} (sid, zk(sid)) \sample \mathcal{O}\text{SUpd}_{\text{HRP}}(uid_+, rid_+, aid_+) \\
					\hspace{0.5cm} seq:=seq + [(sid, zk(sid))] \\
					\hspace{0.5cm} (uid_+', ppid_+', ppaid_+', ppsid_+') \\
					\hspace{2.5cm} \sample \mathcal{A}^{\mathcal{O}\text{s}^{\text{SESSIONBIND}}}(1^{\kappa}, \text{RP}_{\text{Cert}}, \mathbb{G}, p, g, pk_i, seq)\\
					\hspace{0.5cm} [\widebar{puid},\widebar{ppid}, \widebar{ppaid}, \widebar{ppsid}]_{i} \\
					\hspace{2.5cm} \sample \mathcal{O}\text{SRes}_{\text{HIdP}}(uid'_+, ppid'_+, ppaid'_+, ppsid'_+) \\
					\hspace{0.5cm} seq:=seq + [[\widebar{puid},\widebar{ppid}, \widebar{ppaid}, \widebar{ppsid}]_{i}] \\
					\hspace{0.5cm} (rid_+'', aid_+'', \text{$[(\widebar{puid}_+'',\widebar{ppid}_+'', \widebar{ppaid}_+'', \widebar{ppsid}_+''), \sigma_+'']$}) \\
					\hspace{2.5cm} \sample \mathcal{A}^{\mathcal{O}\text{s}^{\text{SESSIONBIND}}}(1^{\kappa}, \text{RP}_{\text{Cert}}, \mathbb{G}, p, g, pk_i, seq)\\
					\hspace{0.5cm} \text{OK?} \sample \mathcal{O}\text{SVf}_{\text{HRP}}(rid_+'', aid_+'', \\
                    \hspace{2.5cm} \text{$[(\widebar{puid}_+'',\widebar{ppid}_+'', \widebar{ppaid}_+'', \widebar{ppsid}_+''), \sigma_+'']$}) \\
					\textit{The first condition tests whether the adversary can authenticate,} \\ 
                    \textit{the second if so via replay, the third condition if so via deviation} \\
                    \textit{from the protocol and so possibly by deviating from the sid} \\
					\textit{set by the RP upon start of the authentication protocol} \\
					sbsucc := sbsucc \lor \\
                    \hspace{2cm}\Bigg(\text{OK?}=\text{OK} \\
                    \hspace{2.5cm}\land ((uid_+', ppid+', ppaid+', ppsid+') \in \mathcal{M}_{\text{Replay?}} \\
					\hspace{2cm} \lor [(\widebar{puid}_+'',\widebar{ppid}_+'', \widebar{ppaid}_+'', \widebar{ppsid}_+''), \sigma_+''] \in \mathcal{M}_{\text{Replay?}} \\
					\hspace{2cm} \lor \forall k_u \in \mathbb{Z}_p^* \colon (uid_+', ppid+', ppaid+', ppsid+') \\
					\hspace{2.5cm} \neq \text{SReq}_{\text{User}}(k_u, prid_+, aid_+, sid, zk(sid)) \\
					\hspace{2cm} \lor (aid_+'', [(\widebar{puid}_+'',\widebar{ppid}_+'', \widebar{ppaid}_+'', \widebar{ppsid}_+''), \sigma_+'']) \\
					\hspace{2.5cm}\neq \text{SRes}_{\text{User}}(aid_+'', [\widebar{puid},\widebar{ppid}, \widebar{ppaid}, \widebar{ppsid}]_{i}) \Bigg) \\
					\pcreturn 
				}  
                \phantom{Hello}\\ 
                $\mathcal{O}\text{s}^{\text{SESSIONBIND}}:=\mathcal{O}\text{s}^{\text{SESSIONBIND}} \cup \{\mathcal{O}\text{S}^{\text{SESSIONBIND}}_{\text{MUserHRPIdP}}\}$ \\

				\pcsetargs{bodylinesep=1ex,width=0.25\textwidth,nodraft,codesize=\cdsize}%
				\procedure {\hdsize{\textit{Session Binding} : \wline{$\text{Exp}_{\mathcal{A}, \text{UPPIT}}^{\text{SESSIONBIND}}(\kappa)$}}}{%
					\text{HRP, CRP, HUser, CUser},\mathcal{M}_{\text{UserCtx}} \sample \mathcal{A}(1^{\kappa}) \\
					\textit{At least one RP is honest, at least one User is malicious,} \\
                    \textit{the IdP is honest} \\
					\pcassert \text{HRP} \neq \emptyset; \pcassert \text{CUser} \neq \emptyset; \text{HIdP} := \text{true} \\
					\pcassert \text{HUser } \cup \text{ CUser} = \{uid \mid (uid, \cdot) \in \mathcal{M}_{\text{UserCtx}}\} \\ 
					\text{RP}_{\text{Cert}}, \mathbb{G}, g, sk_i, pk_i \sample \text{Setup}(1^{\kappa}) \text{ such that } \forall rid \in \text{HRP } \cup \text{ CRP}\colon \\
					\hspace{0.25cm} \exists cert_r \in \text{RP}_{\text{Cert}} \colon rid \in cert_r\\ 
					\mathcal{M}_{\text{RP}}, \mathcal{M}_{\text{User}}, \mathcal{M}_{\text{UserPP}}, \mathcal{M}_{\text{Replay?}}:= \emptyset; sbsucc:= \text{false} \\
					\mathcal{A}^{\mathcal{O}\text{s}^{\text{SESSIONBIND}}}(1^{\kappa}, \text{RP}_{\text{Cert}}, \mathbb{G}, p, g, pk_i) \\ 
                    \pcreturn sbsucc
					}
				}
			\end{pcvstack}
		\end{pchstack}
	\end{minipage}%
}
\caption{\centering Detailed oracle construction of UPPIT, covering session binding and threshold soundness.}
\label{fig:oracle_thresholdasession}
\end{figure*}

\end{document}